\documentclass{article}
\pdfoutput=1
\usepackage{arxiv}

\usepackage[utf8]{inputenc}
\usepackage[T1]{fontenc}
\usepackage[svgnames,dvipsnames]{xcolor}
\usepackage{amsmath,amsfonts,amssymb,amsthm}
\allowdisplaybreaks
\usepackage{graphicx}
\usepackage{epstopdf}
\usepackage{tikz}
\usepackage{calc}
\usepackage{etoolbox}
\usepackage{float}
\usepackage{placeins}
\usepackage{caption}
\usepackage{booktabs,array,xspace}
\usepackage{enumerate}
\usepackage{textcomp}
\usepackage{url}
\usepackage[numbers,sort&compress]{natbib}
\usepackage[colorlinks=true,linkcolor=DarkSlateGrey,citecolor=DarkSlateGrey,urlcolor=DarkSlateGrey]{hyperref}

\newtheorem{thm}{Theorem}

\newtheorem{lemma}{Lemma}
\newtheorem{example}{Example}

\newtheorem{proposition}{Proposition}
\newtheorem{corollary}{Corollary}

\DeclareMathOperator*{\argmin}{arg min}

\DeclareMathOperator*{\id}{Id}

\newcommand{\st}{\mathrm{s.t.}}
\newcommand{\dd}{\mathrm{d}}
\newcommand{\mcfun}{\mathcal{M}^{-}\mathcal{C}}

\newcommand{\bio}[1]{%
  \par\medskip\noindent
  \begin{minipage}[t]{1.15in}
    \vspace{0pt}\centering
    \includegraphics[width=1.05in,keepaspectratio]{#1}
  \end{minipage}\hfill
  \begin{minipage}[t]{\dimexpr\textwidth-1.3in\relax}
    \vspace{0pt}\small\setlength{\parskip}{4pt}\noindent\ignorespaces
}
\def\endbio{%
  \end{minipage}\par\medskip
}

\title{%
Three Decades of the Nonlinear ISS Small-Gain Theorem:
Theory, Methodologies and Applications\thanks{This document is the result of the research project funded by the National Science Foundation.}%
}

\renewcommand{\shorttitle}{Three Decades of the Nonlinear ISS Small-Gain Theorem}

\author{
  Zhong-Ping Jiang\thanks{Corresponding author.} \\
  Department of Electrical and Computer Engineering \\
  New York University \\
  Brooklyn, NY 11201, USA \\
  \texttt{zjiang@nyu.edu} \\
  \And
  Tengfei Liu \\
  State Key Laboratory of Synthetical Automation \\
  for Process Industries, Northeastern University \\
  Shenyang, China \\
  \texttt{tfliu@mail.neu.edu.cn} \\
}

\date{}

\begin{document}
\maketitle

\begin{abstract}
By providing a rigorous link between local subsystem properties and global system behavior, small-gain theory offers a natural reductionist framework for addressing system complexity. Building on the gain-function concept underlying input-to-state stability (ISS), the nonlinear ISS small-gain theorem, introduced in 1994, characterizes interactions among subsystems and establishes conditions--typically expressed through a loop gain that is smaller than the identity function--under which the ISS of individual subsystems implies the ISS of the interconnected system. Over the past three decades, ISS small-gain methods have substantially influenced stability analysis and controller synthesis for uncertain interconnected systems with nonlinear dynamics, including adaptive, robust, decentralized, distributed, optimization-based, and learning-enabled control schemes. Their applications span a broad range of domains, including complex industrial processes, robotics and autonomous vehicles, dynamic games, biological systems, transportation networks, and energy systems, as well as multiple levels of system operation, from feedback regulation to decision-making and optimization.
This survey reviews the principal developments and emerging directions of nonlinear small-gain theory over the past thirty years, with particular emphasis on its future prospects. We highlight theoretical advances and practical applications at the intersection of control, optimization, robotics, and artificial intelligence, and examine the potential of small-gain methods to deepen our understanding of dynamical networks and to support the development of increasingly capable engineered systems.
\end{abstract}


\section{Introduction}

Interconnections are fundamental to the constitution of complex systems. In systems and control theory, analyzing and constructing interconnections provide essential means for understanding the dynamic properties of complex systems and for generating new dynamic behaviors. Throughout the development of modern control theory, mathematically characterizing interconnections among dynamical systems and developing concise criteria that ensure desired system behavior have remained important and active research topics.

The development of the small-gain theorem marked a milestone in modern control theory. Early representative results include the works of I. W. Sandberg and G. Zames \cite{Sandberg-BSTJ-1964,Zames-TAC-1966}, with subsequent refinements reported in \cite{book-Desoer-Vidyasagar-1975}. The classical small-gain theorem was originally formulated for an interconnected system composed of two subsystems, each described in an input-output framework and possessing finite-gain stability
with {\it linear} input-output gain. 
The overall interconnected system remains to be finite-gain stable, provided that the product of the interconnection gains of the two subsystems is less than one.
Finite-gain stability can be propagated through subsystem interconnections provided that the static gains between the subsystems satisfy a contraction-mapping-type condition.
The small-gain theorem is widely recognized as an effective tool for the analysis and control of interconnected systems. For example, the small-gain theorem directly contributed to the development of linear robust control theory \cite{Zames-CSM-1996,book-Zhou-Doyle-Glover-1995}. This classical result is covered in numerous control textbooks, including \cite{book-khalil-2002,book-Brogliato-Maschke-Lozano-Egeland-2007,book-Haddad-Chellaboina-2008}. Related studies, such as \cite{Anderson-Franklin-1972,book-Astorm-Wittenmark-1995}, have also examined the equivalence, under suitable transformations, between the classical small-gain theorem and the passivity theorem. 
As a special class of interconnected systems consisting of a linear dynamical system and a nonlinear static subsystem, Lur'e systems \cite{Lurie-Postnikov-PrikladnayaMatematikaiMekhanika-44} have received considerable attention. The study of their global stability and absolute stability is closely related to the small-gain principle, as exemplified by the classical stability result of V. M. Popov \cite{Popov-Automation-1962,Popov-AutomationandRemoteControl-63}.
Following the input-output theory summarized in \cite{book-Willems-1971}, J. C. Willems developed Lyapunov-based versions of input-output stability results \cite{Willems-SIAMCON-1971}, which subsequently led to his seminal work on dissipative systems theory \cite{Willems-ARMA-1972}. In this framework, passivity and gain results were established for general dynamical systems in a state-space setting. Building on Willems's approach, the authors of \cite{Hill-Moylan-Automatica-1977,Moylan-Hill-TAC-1978,Hill-Moylan-TAC-1980b} developed gain criteria for nonlinear systems within a state-space framework. These small-gain results were subsequently extended to switched systems \cite{Zhao-Hill-TAC-2008,Zhao-Hill-Auto-2008} and large-scale systems  \cite{Siljak-IFACWC-72,Araki-Kondo-TAC-1972,Michel-Porter-TAC-1972,Porter-Michel-TAC-1974,Cook-IJC-74,Araki-TAC-1976,Moylan-Hill-TAC-1978}, where the analysis essentially relies on linear gains.


Beginning in the 1970s, nonlinear control entered a period of rapid development. Early nonlinear control methods, including relay (switching) control and sliding mode control, had emerged in the preceding decades \cite{book-Utkin-1992}. In the 1970s, differential geometry was introduced into nonlinear control \cite{book-Boothby-1975}, giving rise to geometric nonlinear control theory. Researchers including R. W. Brockett, V. Jurdjevic, R. Hermann, A. Krener, C. Lobry, and H. J. Sussmann established fundamental results on controllability, observability, and Lie-algebraic conditions \cite{Brockett-SIAMCON-1972,Brockett-ProcIEEE-1976,Haynes-Hermes-SIAMCON-1970,Hermann-Krener-TAC-1977,Krener-SIAMCON-1974,Lobry-SIAMCON-1974,Sussman-Jurdjevic-JDE-1972}, as well as feedback linearization methods \cite{Jurdjevic-Respondek-1980,Hunt-Su-Meyer-TAC-1983}. In the 1990s, A. Isidori and C. Byrnes introduced the internal model principle from linear servomechanism theory into nonlinear control design and developed a nonlinear servomechanism framework for solving output regulation problems in nonlinear systems \cite{Isidori-Christopher-TAC-1990}. Around the same period, backstepping, a term coined by P. V. Kokotović \cite{Kokotovic-CSM-1992}, emerged as a constructive nonlinear control methodology that exploits the pure-feedback or lower-triangular structure of a system to recursively design virtual controllers for its subsystems and ultimately construct a controller for the overall system 
\cite{Krstic-Kokotovic-Kanellakopoulos-Book-1995,book-Sepulchre-Jankovic-Kokotovic-1997}. Constructive control methods were also developed for systems with other structural forms, including forwarding for systems taking the feedforward or upper-triangular form \cite{Teel-NOLCOS-1992,Mazenc-Praly-TAC-1996,Jankovic-Sepulchre-Kokotovic-TAC-1996}, interlaced design for systems with interlaced structures \cite{book-Sepulchre-Jankovic-Kokotovic-1997}, and passivity-based control for systems with certain negative-feedback interconnection \cite{book-Romeo-Antonio-Johan-Hebertt-1998,book-van-der-Schaft-2017,Isidori-Astolfi-TAC23}.

These control methods and tools have provided systematic approaches to achieving high-performance control of a wide range of nonlinear plants. However, when such systems are interconnected to form large-scale systems, and when information constraints--such as network-induced delays and quantization, limited communication capacity, and restricted information-exchange topologies--must be taken into account to achieve high control performance, control methods based on accurate models of isolated systems become difficult to apply effectively. This challenge has renewed interest in how interfaces among subsystems can be established and analyzed from an interconnected-systems perspective, rather than through direct design of the overall system. To better address nonlinear interconnections, D. Hill and I. Mareels proposed monotone gain formulations within an input-output framework \cite{Hill-Auto-1991,Mareels-Hill-JMSEC-1992}, and sought to extend the classical small-gain theorem to more general interconnected nonlinear systems. E. Sontag's input-to-state stability (ISS) provides a rigorous framework for describing such interconnections: internal stability can be characterized by $\mathcal{KL}$ functions that capture the dependence on initial conditions, while external inputs, including the effects of interconnections with other subsystems, can be characterized by gain functions of class $\mathcal{K}$ \cite{Sontag-TAC-1989,Sontag-TAC-1990}. Within this framework, developing a nonlinear counterpart of the classical small-gain theorem that addresses both internal and external stability properties became both theoretically significant and practically important.

The first generalized nonlinear ISS small-gain theorem for interconnected systems taking the state-space form was proposed in \cite{Jiang-Teel-Praly-MCSS-1994}. Variants based on input-to-state practical stability (ISpS), input-to-output practical stability (IOpS) and input-to-output stability (IOS) were also established in \cite{Jiang-Teel-Praly-MCSS-1994}. A fundamental difference from earlier small-gain theorems is that, within the ISpS and IOpS frameworks, the role of initial conditions is made explicit, thereby distinguishing internal stability, such as asymptotic stability in the Lyapunov sense, from external stability, such as bounded-input bounded-output (BIBO) stability. A small-gain control method was first presented in 
\cite{Jiang-Teel-Praly-MCSS-1994,Jiang-Mareels-TAC-1997} for the robust global stabilization of a class of nonlinear systems with dynamic uncertainties. In parallel, Teel developed a small-gain tool for the analysis and synthesis of control systems with input saturation in \cite{Teel-TAC-1996}. A Lyapunov reformulation of the ISS small-gain theorem was subsequently given in \cite{Jiang-Mareels-Wang-Auto-1996}.
Further extensions of the small-gain theorem to general nonlinear systems, including systems with time delays, were developed using vector Lyapunov functions in \cite{Karafyllis-Jiang-IMA-2011}, Lyapunov-Krasovskii functionals in \cite{Ito-Pepe-Jiang-Auto-2010,Pepe-Karafyllis-Jiang-SCL-2017}, and the Razumikhin technique in \cite{Jiang-Lin-Wang-2016}, as well as for situations where even ISS of the components may not hold 
\cite{Angeli-Astolfi-SCL07,Karafyllis-Krstic-2026}.  
As a powerful analytical tool, the ISS small-gain theorem has been incorporated into standard textbooks on nonlinear systems; see, e.g., \cite{book-Isidori-1999,book-khalil-2002}. See also \cite{book-Karafyllis-Jiang-2011} and the references therein for other developments in ISS small-gain theory.

With the renewed interest in large-scale nonlinear systems, reference \cite{T03} presented an extension of the nonlinear small-gain theorem to networks of discrete-time ISS systems. Shortly thereafter, the authors of \cite{DRW07,DRW10} developed a matrix-small-gain criterion for networks with plus-type interconnections. In \cite{JW08,JLW08}, a more general cyclic-small-gain theorem was developed for networks of IOS systems, with corresponding Lyapunov formulations subsequently established in \cite{LHJ11cyclicCT,LHJ12cyclicDT,Chen-Astolfi-TAC23}. It should be noted that the matrix-small-gain condition is formulated in terms of matrix inequalities involving nonlinear functions and is therefore generally not easy to verify. In contrast, as shown in this paper, the cyclic-small-gain condition can be readily verified by directly testing the loop gains, that is, the compositions of the ISS or IOS gains of the subsystems along simple cycles.
ISS small-gain methods have also been extended to hybrid systems, which combine continuous-time and discrete-time dynamics; see, e.g., \cite{LN06,LN07,KJ07,HLT08,NT08,CT09,DK09,Karafyllis-Jiang-IMA-2011}. In \cite{HLT08}, the impulses are time-triggered, and a converse dwell-time-based strategy is developed to characterize the ISS property of impulsive systems. In \cite{CT09}, the discrete evolution is state-triggered, and both the continuous and discrete dynamics are required to possess appropriate stability properties to guarantee the ISS of the hybrid system. ISS small-gain criteria for hybrid feedback systems and their corresponding Lyapunov formulations were also developed in \cite{LN06,KJ07,NT08}. These results have found applications in quantized control, impulsive control, and networked control; see, e.g., \cite{HLT08,LN07}.
In \cite{HW08}, nonlinear systems with discontinuous right-hand sides were considered. 
Recent results on robust global stabilization of nonlinear systems based on vector control Lyapunov functions can be found in \cite{KJ09a,KJ13}. It should be noted that, in \cite{LN06,NT08,DK09}, the impulses of the subsystems are assumed to be triggered simultaneously. A cyclic-small-gain theorem for hybrid dynamical networks with asynchronously triggered subsystem impulses was developed in \cite{LJH12hybrid}. A time-delay version of the cyclic-small-gain theorem was subsequently developed in \cite{TWJ12}. 
In \cite{KJA10}, the nonlinear small-gain theorem was applied for the first time to study robust stability properties of Nash equilibrium points in dynamic games.

From model-based nonlinear control with robustness to parametric and dynamic uncertainties to optimization-based control and learning-based control at the interface of optimization, control, and machine learning, the nonlinear ISS small-gain theorem--and, more broadly, the underlying idea of systematically characterizing and managing nonlinear couplings among diverse dynamical processes--plays a fundamental role in the analysis and design of interconnected nonlinear systems arising from a wide range of applications. 
Despite their effectiveness in robustness analysis and controller design, small-gain methods may yield conservative results, as the ISS of an interconnected network does not necessarily require each individual subsystem to be ISS. Nevertheless, it is important to note that the small-gain condition is necessary for robust stability. That is, if the gain conditions are not satisfied, there are always systems with these gains that will lead to instability \cite{Ito-Pepe-Jiang-Auto-2010,Shamma-TAC-1991,Ito-TAC-2006,Ito-Jiang-TAC-2009}.

This paper reviews the major developments of nonlinear small-gain theory, highlights its underlying ideas and theoretical advances, and discusses representative applications through several case studies.

\section{Small-Gain Theory for Interconnected Nonlinear Systems}\label{section.interconnected}

Control systems can generally be viewed as interconnections of multiple subsystems. However, the overall interconnected system does not necessarily inherit the stability properties of its individual subsystems, even when the subsystems are linear. G. Zames \cite{Zames-TAC-1966} used linear gains to characterize the amplification and attenuation of input and output signals across interconnected subsystems and established a criterion for determining the input-output stability of the overall system: the product of the gains must be less than one. This result is known as the small-gain theorem.

\begin{example}
\label{chapter.ISSsmallgain.example.classicsmallgain}
Consider the interconnected system shown in Figure \ref{chapter.ISSsmallgain.figure.IOinterconnection}, which consists of two subsystems connected in a negative-feedback configuration. 
\begin{figure}[htbp]
\centering
\includegraphics[width=0.8\linewidth,keepaspectratio]{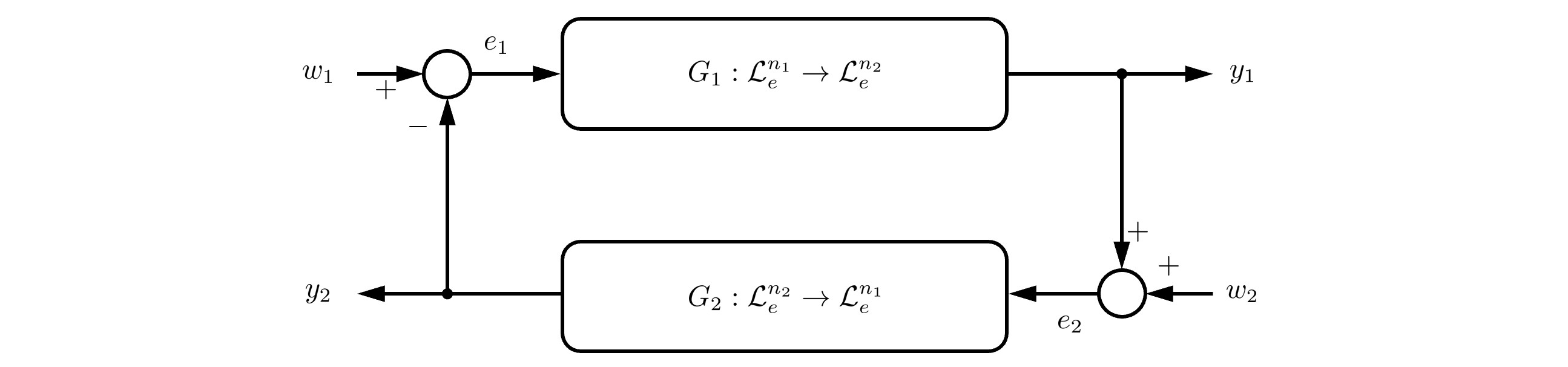}
\caption{An interconnected system in a negative-feedback configuration.}
\label{chapter.ISSsmallgain.figure.IOinterconnection}
\end{figure}

Each subsystem is represented as a functional which maps its input signal to its output signal:
\begin{align}
y_1=G_1 e_1,\quad y_2=G_2 e_2.
\label{chapter.ISSsmallgain.example.classicsmallgain.interconnection}
\end{align}
For $i=1,2$, $e_i\in\mathcal{L}_e^{n_i}$ and
$y_i\in\mathcal{L}_e^{n_{3-i}}$ denote the input and output of subsystem $i$, respectively.
Moreover,
$G_i:\mathcal{L}_e^{n_i}\rightarrow\mathcal{L}_e^{n_{3-i}}$
denotes the mapping from the input $e_i$ to the output $y_i$. The interconnection between the two subsystems is described by
\begin{align}
e_1=w_1-y_2,\quad e_2=w_2+y_1,
\label{chapter.ISSsmallgain.example.classicsmallgain.interconnection'}
\end{align}
where $w_1$ and $w_2$ are regarded as the external inputs of the overall interconnected system.

Assume each subsystem $i$ is input-output $\mathcal{L}_2$-stable, that is, there exist nonnegative constants $\gamma_i$ and $\beta_i$ such that, for every $e_i\in\mathcal{L}_e^{n_i}$,
\begin{align}
\|G_ie_i\|_2\leq\gamma_i\|e_i\|_2+\beta_i.
\label{chapter.ISSsmallgain.example.classicsmallgain.subsystemgain}
\end{align}
where $\|\cdot\|_2$ denotes the $\mathcal{L}_2$-norm. Here, $\gamma_i$ characterizes how the input $e_i$ affects the output $G_ie_i$ and is referred to as the gain of subsystem $i$.

Under the preceding assumptions, the small-gain theorem states that if the product of the gains of the two subsystems is less than one, namely,
\begin{align}
\gamma_1\cdot\gamma_2<1,
\label{chapter.ISSsmallgain.example.classicsmallgain.smallgaincondition}
\end{align}
then the overall interconnected system, with $(w_1,w_2)$ as the input and $(y_1,y_2)$ as the output, remains input-output $\mathcal{L}_2$-stable. Since stability is guaranteed by requiring the product of the gains to be sufficiently small, condition \eqref{chapter.ISSsmallgain.example.classicsmallgain.smallgaincondition} is referred to as the small-gain condition.

An important advantage of the small-gain theorem is that it enables the input-output stability of an interconnected dynamical system to be determined from the static condition on the gains.

Provided that the feedback interconnection of the two subsystems is well-posed, the small-gain theorem can be understood directly from the input-output relations
\eqref{chapter.ISSsmallgain.example.classicsmallgain.interconnection},
\eqref{chapter.ISSsmallgain.example.classicsmallgain.interconnection'}, and
\eqref{chapter.ISSsmallgain.example.classicsmallgain.subsystemgain}. In particular, by the triangle inequality,
\begin{align}
\|y_1\|_2
=\|G_1e_1\|_2
\leq\gamma_1\|e_1\|_2+\beta_1 
\leq\gamma_1\|w_1\|_2+\gamma_1\|y_2\|_2+\beta_1
\label{chapter.ISSsmallgain.example.classicsmallgain.gainproperty1}
\end{align}
and similarly
\begin{align}
\|y_2\|_2\leq\gamma_2\|w_2\|_2+\gamma_2\|y_1\|_2+\beta_2.\label{chapter.ISSsmallgain.example.classicsmallgain.gainproperty2}
\end{align}
Substituting \eqref{chapter.ISSsmallgain.example.classicsmallgain.gainproperty2} into
\eqref{chapter.ISSsmallgain.example.classicsmallgain.gainproperty1} gives
\begin{align}
\|y_1\|_2\leq\gamma_1\|w_1\|_2+\gamma_1\gamma_2\|w_2\|_2+\gamma_1\gamma_2\|y_1\|_2 +\beta_1+\gamma_1\beta_2.
\end{align}
Using the small-gain condition
\eqref{chapter.ISSsmallgain.example.classicsmallgain.smallgaincondition}, we have
\begin{align}
\|y_1\|_2\leq\frac{1}{1-\gamma_1\gamma_2}\left(\gamma_1\|w_1\|_2+\gamma_1\gamma_2\|w_2\|_2+\beta_1+\gamma_1\beta_2\right).
\end{align}
Similarly, one can obtain a bound on the output $y_2$ in terms of the norms of $w_1$ and $w_2$.

If the two subsystems in the preceding interconnection are linear time-invariant systems, the stability of the overall system can be analyzed using the Nyquist criterion \cite{Nyquist1932BSTJ}. From this perspective, the stability of the interconnected system depends on how a signal is amplified and phase-shifted as it propagates around the feedback loop. The small-gain theorem extends this perspective to more general interconnected systems that cannot necessarily be described by transfer functions, including systems whose feedback loops contain nonlinear or time-varying components.
\end{example}

In a network of interconnected nonlinear subsystems, the influence one subsystem has on another is usually described by nonlinear gain functions. At the same time, the behavior inside each subsystem cannot always be adequately described using only input-output characteristics. We therefore use an elementary example to demonstrate how the nonlinear small-gain theorem can be applied to nonlinear control problems and, importantly, how it can lead to control architectures that are both practical and intuitively understandable.

\begin{example}
Consider a second-order nonlinear system:
\begin{subequations}
\begin{align}
&\dot{x}_1=f_1(x_1)+x_2,\\
&\dot{x}_2=f_2(x_1,x_2)+u,
\end{align}
\end{subequations}
where $x=[x_1^T,x_2^T]^T$ with $x_1\in\mathbb{R}^{n_1}$ and $x_2\in\mathbb{R}^{n_2}$ is the state, $u\in\mathbb{R}^{n_2}$ is the control input, and $f_1:\mathbb{R}^{n_1}\rightarrow\mathbb{R}^{n_1}$ and $f_2:\mathbb{R}^{n_1}\times\mathbb{R}^{n_2}\rightarrow\mathbb{R}^{n_2}$ are locally Lipschitz functions.

Intuitively, one may consider $x_2$ as the ``virtual'' control input of the $x_1$-subsystem and design a control system with successive loops:
\begin{subequations}
\begin{align}
x_2^*&=\kappa_1(x_1),\\
u&=\kappa_2(x_2-x_2^*),
\end{align}
\end{subequations}
with $\kappa_1$ corresponding to the outer loop, and $\kappa_2$ the inter loop. Figure \ref{figure.structure.control.system} shows the structure of the proposed control system. Now, the problem is to appropriately choose $\kappa_1$ and $\kappa_2$ to guarantee the closed-loop stability. 
As usual, $\kappa_1$ is assumed to be continuously differentiable.

\begin{figure}[htbp]
\centering
\includegraphics[width=0.8\linewidth,keepaspectratio]{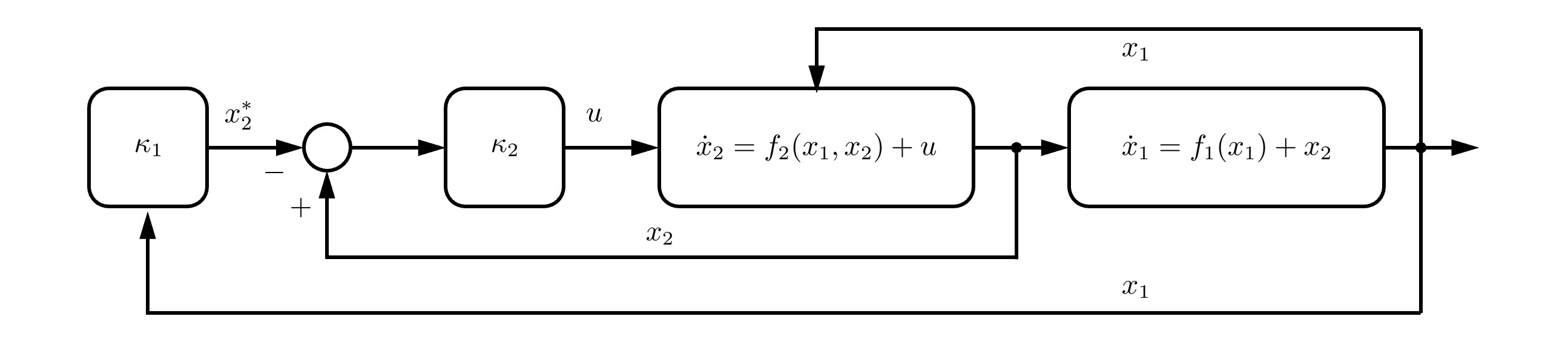}
\caption{Structure of the control system with successive loops.}
\label{figure.structure.control.system}
\end{figure}

By defining
\begin{align}
\tilde{x}_2=x_2-x_2^*,
\end{align}
the closed-loop system can be rewritten as
\begin{subequations}
\begin{align}
\dot{x}_1&=f_1(x_1)+\kappa_1(x_1)+\tilde{x}_2,\\
\dot{\tilde{x}}_2&=f_2'(x_1,\tilde{x}_2)+\kappa_2(\tilde{x}_2)
\end{align}
\end{subequations}
where
\begin{align}
f_2'(x_1,\tilde{x}_2)=f_2(x_1,x_2)-\frac{\partial\kappa_1(x_1)}{\partial x_1}(f_1(x_1)+\kappa_1(x_1)+\tilde{x}_2) .
\end{align}
Accordingly, the system shown in Figure \ref{figure.structure.control.system} can be equivalently transformed into the configuration shown in Figure \ref{figure.transformed.structure.control.system}.

\begin{figure}[htbp]
\centering
\includegraphics[width=0.97\linewidth,keepaspectratio]{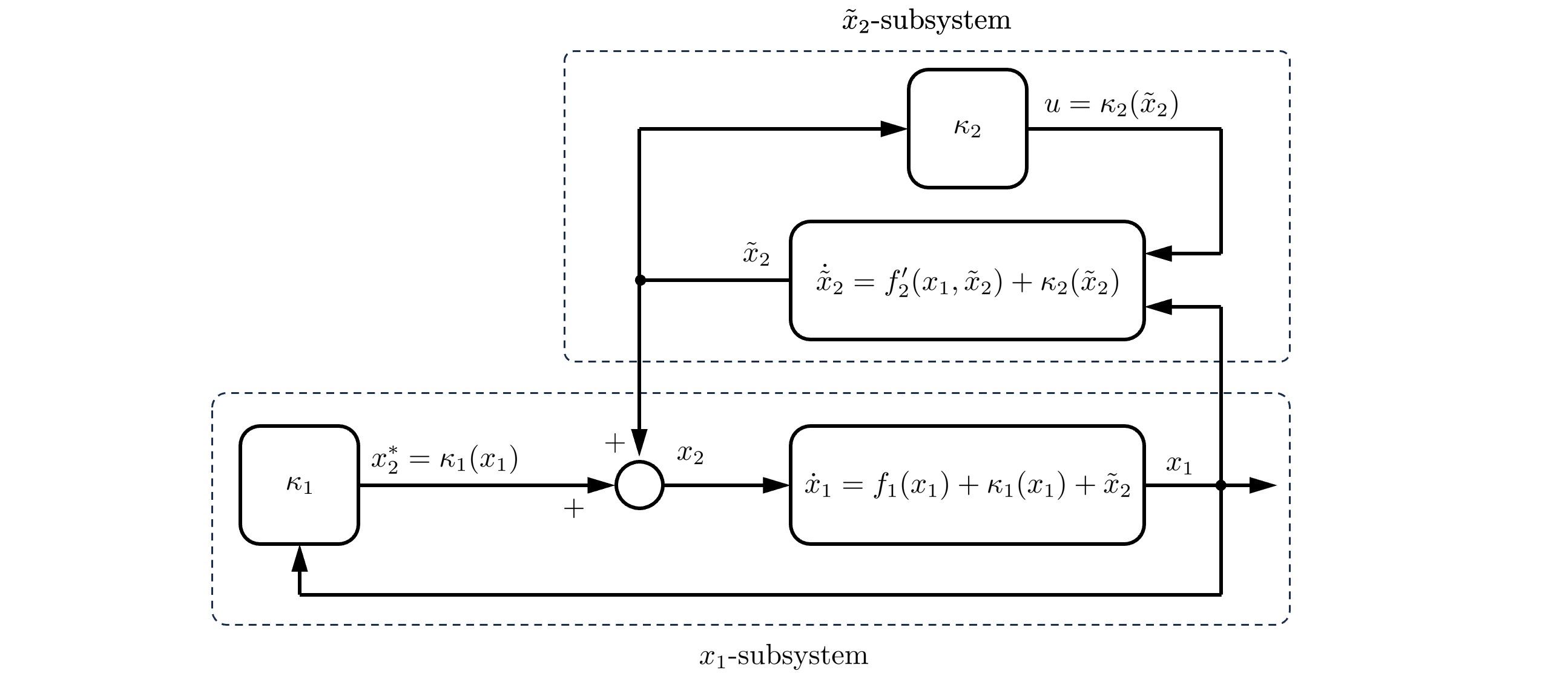}
\caption{Configuration of the closed-loop $x_1$- and $\tilde{x}_2$-subsystems.}
\label{figure.transformed.structure.control.system}
\end{figure}

Clearly, the $x_1$- and $\tilde{x}_2$-subsystems correspond to the outer and inner loops, respectively, and the closed-loop system is formed by their interconnection. The basic idea of the nonlinear small-gain theorem, consistent with systems theory and engineering practice, is to design the functions $\kappa_1$ and $\kappa_2$ such that the $x_1$- and $\tilde{x}_2$-subsystems associated with the outer and inner loops, respectively, are sufficiently robust to one another, thereby ensuring the stability of the overall closed-loop system. This robustness is characterized by the ISS property, while the interconnection is quantified by gain functions. The overall system remains stable provided that the small-gain condition is satisfied, namely, that the composition of the corresponding gain functions is dominated by the identity function.
\end{example}
 
\subsection{Trajectory-Based Nonlinear Small-Gain Theorem}
\label{section.interconnected.trajectory}

\begin{figure}[htbp]
\centering
\includegraphics[width=0.8\linewidth,keepaspectratio]{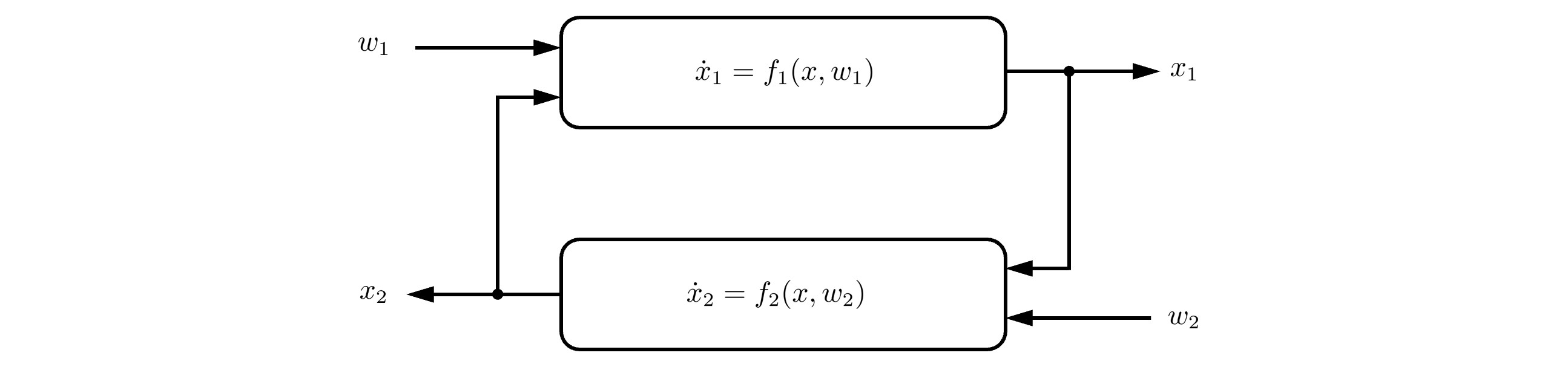}
\caption{An interconnected system in a general configuration.}
\label{interconnected.figure.interconnected1}
\end{figure}

Consider an interconnected system composed of two strongly nonlinear subsystems which are connected beyond the standard negative-feedback configuration (see Figure \ref{interconnected.figure.interconnected1}):
\begin{subequations}
\label{interconnected.trajectory.plant}
\begin{align}
&\dot{x}_1=f_1(x,w_1)\label{interconnected.trajectory.plant1}\\
&\dot{x}_2=f_2(x,w_2),\label{interconnected.trajectory.plant2}
\end{align}
\end{subequations}
where $x=[x_1^T,x_2^T]^T$ with $x_1\in\mathbb{R}^{n_1}$ and $x_2\in\mathbb{R}^{n_2}$ is the state, $w_1\in\mathbb{R}^{m_1}$ and $w_2\in\mathbb{R}^{m_2}$ are the external inputs, and $f_1:\mathbb{R}^{n_1+n_2}\times\mathbb{R}^{m_1}\rightarrow\mathbb{R}^{n_1}$ and $f_2:\mathbb{R}^{n_1+n_2}\times\mathbb{R}^{m_2}\rightarrow\mathbb{R}^{n_2}$ are locally Lipschitz functions satisfying $f_1(0,0)=0$ and $f_2(0,0)=0$. For convenience of notation, define $w=[w_1^T,w_2^T]^T$. By considering $w$ as a function of time, it is assumed to be measurable and locally essentially bounded.

For $i=1,2$, assume that each $x_i$-subsystem is ISS with $x_{3-i}$ and $w_i$ as the inputs in the sense of Sontag \cite{Sontag-2007}. Specifically, there exist $\beta_1,\beta_2\in\mathcal{KL}$\footnote{A continuous function $\beta:\mathbb{R}_+\times\mathbb{R}_+\rightarrow\mathbb{R}_+$ is said to be a class $\mathcal{KL}$ function, denoted by $\beta\in\mathcal{KL}$, if, for each fixed $t\geq 0$, $\beta(\cdot,t)$ is a class $\mathcal{K}$ function, and, for each fixed $s>0$, $\beta(s,t)$ is monotonically decreasing with respect to $t$ and satisfies $\lim_{t\rightarrow\infty}\beta(s,t)=0$.} and $\gamma_{12},\gamma_{21},\gamma_1^w,\gamma_2^w\in\mathcal{K}\cup\{0\}$\footnote{A continuous function $\alpha:\mathbb{R}_+\rightarrow\mathbb{R}_+$ is said to be a class $\mathcal{K}$ function, denoted by $\alpha\in\mathcal{K}$, if it is strictly increasing and satisfies $\alpha(0)=0$.} such that for any initial states $x_1(0),x_2(0)$ and any measurable and locally essentially bounded inputs $w_1,w_2$, it holds that
\begin{subequations}
\label{interconnected.trajectory.ISS.subsystem}
\begin{align}
|x_1(t)|&\leq\max\{\beta_1(|x_{1}(0)|,t),\gamma_{12}\|x_{2}\|_{\infty}),\gamma_1^w(\|w_1\|_{\infty})\}\label{interconnected.trajectory.ISS.subsystem1}\\
|x_2(t)|&\leq\max\{\beta_2(|x_2(0)|,t),\gamma_{21}\|x_{1}\|_{\infty}),\gamma_2^w(\|w_2\|_{\infty})\}\label{interconnected.trajectory.ISS.subsystem2}
\end{align}
\end{subequations}
for all $t\geq 0$. Here, the ISS property of each individual subsystem is expressed using the ``$\max$'' form, which is mathematically equivalent to the ``plus'' form used in \cite{Jiang-Teel-Praly-MCSS-1994}, possibly with different pairs $(\beta,\gamma)$.

\begin{figure}[htbp]
\centering
\includegraphics[width=0.8\linewidth,keepaspectratio]{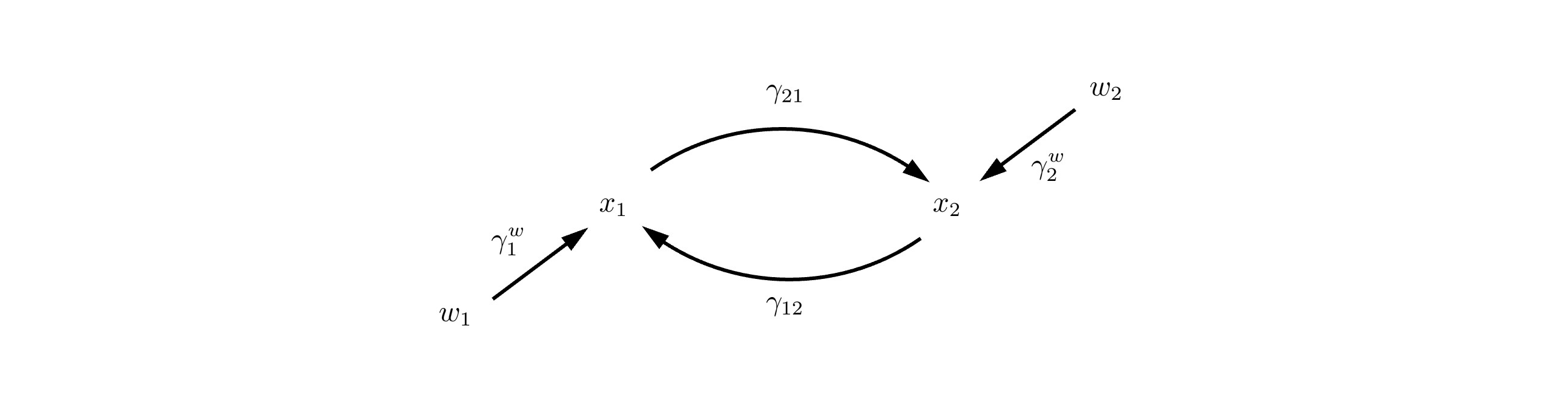}
\caption{Quantifying the interconnections between the two subsystems and the effects of external inputs using gains.}
\label{interconnected.figure.figure5}
\end{figure}

Figure \ref{interconnected.figure.figure5} illustrates how gains can be used to quantify the interconnections between the $x_1$- and $x_2$-subsystems and the effects of the external inputs $w_1$ and $w_2$.

Now, we recall the ISS small-gain result from \cite{Jiang-Teel-Praly-MCSS-1994} which shows that the interconnected system is ISS with respect to the input $w$ under the following {\it nonlinear small-gain condition}:
\begin{align}
\gamma_{12}\circ\gamma_{21}<\id \label{interconnected.trajectory.smallgain}
\end{align}
where $\id$ is the identity function.
By $\gamma_{12}\circ\gamma_{21}<\id$, we mean $\gamma_{12}(\gamma_{21}(s)) < s$ for all $s>0$.
It should be remarked that for any $\gamma_{12},\gamma_{21}\in\mathcal{K}$,
\begin{align}
\gamma_{12}\circ\gamma_{21}<\id\Leftrightarrow\gamma_{21}\circ\gamma_{12}<\id.\label{interconnected.symmetry}
\end{align}

Theorem \ref{interconnected.theorem.trajectory1} presents a trajectory-based ISS small-gain result.

\begin{thm}\label{interconnected.theorem.trajectory1}
Consider the interconnected system composed of two subsystems in the form of \eqref{interconnected.trajectory.plant}, where $x$ is the state and $w$ is the input. Assume that each $x_i$-subsystem ($i=1,2$) is ISS in the sense of \eqref{interconnected.trajectory.ISS.subsystem}. If the small-gain condition (\ref{interconnected.trajectory.smallgain}) holds, then the interconnected system with $w$ as the input is ISS, that is, there exist $\beta\in\mathcal{KL}$ and $\gamma^w\in\mathcal{K}$ such that for any initial state $x(0)$ and any input $w$,
\begin{align}
|x(t)|\le\max\{\beta(|x(0)|,t),\gamma^w(\|w\|_{\infty})\}
, \quad \forall t\ge 0.
\end{align}
\end{thm}
It is worth noting that the original state-space small-gain theorems in Reference \cite{Jiang-Teel-Praly-MCSS-1994} address practical stability by introducing the notion of input-to-state practical stability (ISpS). The small-gain theorem therein is more general than Theorem \ref{interconnected.theorem.trajectory1}. Further extensions of the main result of \cite{Jiang-Teel-Praly-MCSS-1994} can be found in \cite{JW03}.

A special yet interesting case of an interconnected system is a cascade system, for which one of the gains $\gamma_{12}$ and $\gamma_{21}$ is zero. 
Clearly, the small-gain condition holds.
As a result, Theorem \ref{interconnected.theorem.trajectory1} recovers \cite[Lemma 4.7]{book-khalil-2002} with $(w_1,w_2)=(0,0)$ as a special case concerning global asymptotic stability (GAS).

The small-gain result developed in \cite{Jiang-Teel-Praly-MCSS-1994} can cover the more general case in which the subsystems are interconnected with each other by outputs instead of full states. Consider the following interconnected system:
\begin{subequations}
\label{interconnected.trajectory.IOSplant}
\begin{align}
&\dot{x}_i=f_i(x_i,y_{3-i},w_i)\label{interconnected.trajectory.IOSplant1}\\
&y_i=h_i(x_i)\label{interconnected.trajectory.IOSplant2}
\end{align}
\end{subequations}
where, for $i=1,2$, $x_i\in\mathbb{R}^{n_i}$ is the state, $w_i\in\mathbb{R}^{m_i}$ is the input, $y_i\in\mathbb{R}^{l_i}$ is the output, and $f_i,h_i$ are locally Lipschitz functions satisfying $f_i(0,0,0)=0$ and $h_i(0)=0$. For convenience of notation, define $y=[y_1^T,y_2^T]^T$ and $w=[w_1^T,w_2^T]^T$.

Assume that each $x_i$-subsystem is unboundedness observable (UO) with offset and input-to-output practically stable (IOpS) with offset, where $y_{3-i},w_i$ are regarded as its inputs and $y_i$ as its output. Specifically, for $i=1,2$, there exist $\alpha_i^O\in\mathcal{K}_{\infty}$\footnote{A class $\mathcal{K}$ function $\alpha:\mathbb{R}_+\rightarrow\mathbb{R}_+$ is said to be a class $\mathcal{K}_{\infty}$ function, denoted by $\alpha\in\mathcal{K}_{\infty}$, if $\alpha(s)\rightarrow\infty$ as $s\rightarrow\infty$.}, $\beta_i\in\mathcal{KL}$, $\gamma_{i(3-i)},\gamma_i^w\in\mathcal{K}\cup\{0\}$, and constants $D_i^O,c_i,d_i\ge 0$ such that
\begin{subequations}
\label{interconnected.trajectory}
\begin{align}
&|x_i(t)|\leq\alpha_i^O\left(\max\{|x_i(0)|,\|y_{i}\|_{\infty},\|w_i\|_{\infty},D_i^O\}\right)\label{interconnected.trajectory.UO}\\
&|y_i(t)|\leq\max\{\beta_i(\max\{|x_i(0)|,c_i\},t),\gamma_{i(3-i)}(\|y_{3-i}\|_{\infty}),\gamma_i^w(\|w_i\|_{\infty}),d_i\}\label{interconnected.trajectory.IOS}
\end{align}
\end{subequations}
for all $t\geq 0$.

Theorem \ref{interconnected.theorem.trajectory2} gives a small-gain result on the IOpS of the interconnected system.

\begin{thm}\label{interconnected.theorem.trajectory2}
Consider the interconnected system composed of two subsystems in the form of \eqref{interconnected.trajectory.IOSplant}. Assume that each $x_i$-subsystem ($i=1,2$) is UO and IOpS in the sense of \eqref{interconnected.trajectory}. 
Under the nonlinear small-gain condition (\ref{interconnected.trajectory.smallgain}), the interconnected system is UO and IOpS with $y$ as the output and $w$ as the input. Specially, there exist $\beta\in\mathcal{KL}$ and $\gamma^w\in\mathcal{K}$ such that for any initial state $x(0)$ and any input $w$, it holds that
\begin{align}
|y(t)|\le\max\{\beta(\max\{|x(0)|,\bar{c}\},t),\gamma^w(\|w\|_{\infty}),d\}
\end{align}
for all $t\ge 0$, where
\begin{subequations}
\begin{align}
\bar{c}&=\max\{c_1,c_2,d_1,d_2,D_1^O,D_2^O\},\\
d&=\max\{d_1,d_2,\gamma_{12}(d_2),\gamma_{21}(d_1)\}.
\end{align}
\end{subequations}
\end{thm}
It should be noted that Theorem \ref{interconnected.theorem.trajectory2} does not assume the forward completeness of the subsystems. As discussed in \cite{Jiang-Teel-Praly-MCSS-1994}, IOS together with UO implies the forward completeness of the subsystems. Therefore, if the small-gain condition is satisfied, the forward completeness of the interconnected system is guaranteed by the IOS and UO properties of the subsystems.
In \cite{JW08}, Theorem \ref{interconnected.theorem.trajectory2} is generalized to large-scale dynamical networks composed of more than two subsystems. This result is reviewed in Section \ref{section.cyclic}.

\subsection{Lyapunov-Based Nonlinear Small-Gain Theorem}
\label{section.interconnected.Lya}

Lyapunov functions play an essential role in the analysis and synthesis of nonlinear control systems. With the Lyapunov-based formulation of ISS, the ISS property of nonlinear systems can often be verified by constructing ISS-Lyapunov functions. This subsection reviews the Lyapunov-based ISS small-gain theorem developed in \cite{Jiang-Mareels-Wang-Auto-1996} for interconnected ISS systems. In particular, it shows that if an interconnected system satisfies the Lyapunov-based ISS small-gain condition, then an ISS-Lyapunov function for the interconnected system can be constructed from the ISS-Lyapunov functions of its subsystems.

For the interconnected system \eqref{interconnected.trajectory.plant}, assume that each $x_i$-subsystem for $i=1,2$ admits a continuously differentiable ISS-Lyapunov function $V_i:\mathbb{R}^{n_i}\rightarrow\mathbb{R}_+$ satisfying the following:
\begin{enumerate}
\item there exist $\underline{\alpha}_i,\overline{\alpha}_i\in\mathcal{K}_{\infty}$ such that
\begin{align}
\underline{\alpha}_i(|x_i|)\leq V_i(x_i)\leq\overline{\alpha}_i(|x_i|),\quad\forall x_i\in\mathbb{R}^{n_i};\label{interconnected.Lya.ISSLyacon1}
\end{align}
\item there exist $\chi_{i(3-i)},\chi_i^u\in\mathcal{K}$ and a continuous, positive definite $\alpha_i$ such that
\begin{align}
V_i(x_i)\geq\max\{\chi_{i(3-i)}(V_{3-i}(x_{3-i})),\chi_i^w(|w_i|)\}
\Rightarrow\nabla V_i(x_i)f_i(x,w_i)\leq-\alpha_i(V_i(x_i)),\quad\forall x\in\mathbb{R}^{n_i},w_i\in\mathbb{R}^{m_i}.\label{interconnected.Lya.ISSLyacon2}
\end{align}
\end{enumerate}

Theorem \ref{interconnected.theorem.Lya1} gives a Lyapunov-based ISS small-gain theorem.

\begin{thm}\label{interconnected.theorem.Lya1}
The interconnected system \eqref{interconnected.trajectory.plant} with each $x_i$-subsystem admitting an ISS-Lyapunov function $V_i$ satisfying \eqref{interconnected.Lya.ISSLyacon1}--\eqref{interconnected.Lya.ISSLyacon2} is ISS if the following small-gain condition is satisfied:
\begin{align}
\chi_{12}\circ\chi_{21}<\id.\label{interconnected.Lya.smallgain}
\end{align}
\end{thm}
The state-space small-gain results reviewed in Sections
\ref{section.interconnected.trajectory} and \ref{section.interconnected.Lya}
are devoted to continuous-time interconnected systems described by ordinary differential equations (ODE).
The counterparts of the small-gain results for discrete-time systems \cite{JW01,LN03}, hybrid systems \cite{NL05,LN06,NT08,LNT13} and a network of ODEs and PDEs (partial differential equations) \cite{KK19book} have also been developed based on the corresponding extensions of ISS. As an application of the discrete-time ISS small-gain theorem, reference \cite{Sun-Wu-Liu-Wang-TIE-2014} decomposes a class of interconnected switched system into two interacting subsystems, establishing an interconnection model for networked predictive control accordingly, and proves the stability of the closed-loop system by taking advantage of Lyapunov conditions for switched systems and the small-gain theorem.

\subsection{A Small-Gain Interpretation of Robust Stability}

The nonlinear small-gain theorem offers an interpretation of the relationship between ISS and robust stability.

Consider a nonlinear system with an uncertain perturbation:
\begin{align}
\dot{x} = f(x,\Delta(t,x)), \label{system}
\end{align}
where $\Delta(t,x)$ represents the state-dependent perturbation, which may be time-varying. The system is said to be robustly stable if there exists a $\rho\in\mathcal{K}$ such that for every perturbation satisfying
\begin{align}
|\Delta(t,x)| \leq \rho(|x|),\quad \forall t\geq 0,\; \forall x\in\mathbb{R}^n, 
\label{system2}
\end{align}
the origin is globally uniformly asymptotically stable (GUAS).

Suppose that the system \eqref{system} is ISS with respect to the perturbation $\Delta$ viewed as an input, and that it admits an ISS‑Lyapunov function $V$ with Lyapunov-based ISS gain $\gamma$, i.e., for any state $x$ with $V(x)\geq \gamma(|\Delta|)$, one has
\begin{align}
\nabla V(x)f(x,\Delta) \leq -\alpha(V(x)). 
\label{system4}
\end{align}
If the perturbation bound $\rho$ satisfies
\begin{align}
\gamma \circ \rho \circ \underline{\alpha}^{-1} < \id, 
\label{system3}
\end{align}
then, by Theorem \ref{interconnected.theorem.Lya1},
the system \eqref{system} is GUAS at the origin. Thus, ISS implies robustness against all perturbations satisfying \eqref{system2} and the small‑gain condition \eqref{system3}.

Conversely, if the system \eqref{system} is robustly stable for all perturbations bounded by some $\rho\in\mathcal{K}_{\infty}$, then the original system $\dot{x}=f(x,w)$ (with $w$ as an input) is ISS \cite{sontag1995characterizations}. This is the sense in which robust stability is usually said to be equivalent to ISS.

\begin{figure}[htbp]
\centering
\includegraphics[width=0.8\linewidth,keepaspectratio]{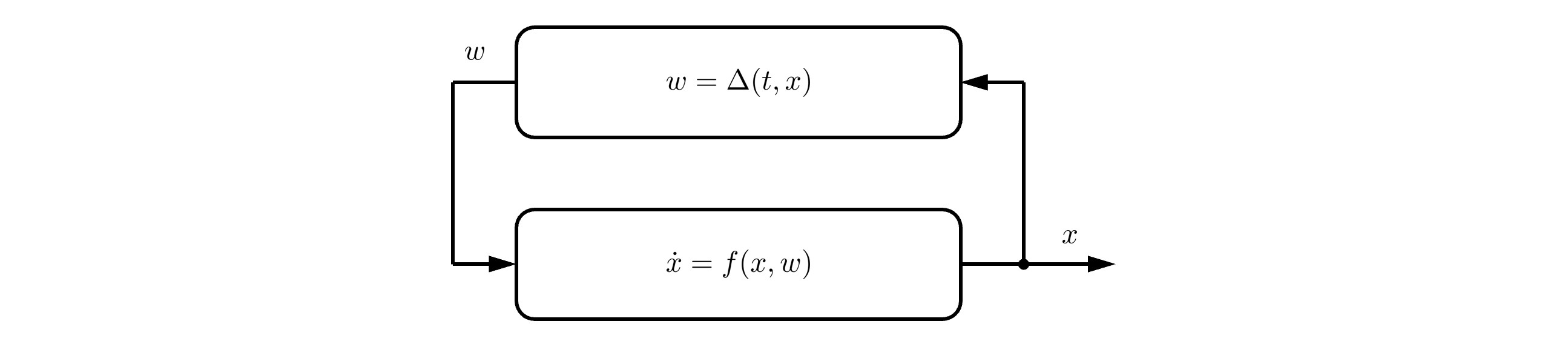}
\caption{A nonlinear system with a dynamic perturbation.}
\label{interconnected.figure.figure6}
\end{figure}

This small-gain perspective on the robust stability of nonlinear systems with dynamic perturbations is illustrated more clearly in Figure \ref{interconnected.figure.figure6}. More specifically, the perturbation $\Delta$ is regarded as a static system that is ISS from the input $V(x)$ to the output $\Delta$, with gain $\rho\circ\underline{\alpha}^{-1}$. The condition (\ref{system3}), which quantifies the size of the perturbation, implies the small-gain condition and, consequently, the GUAS of the overall system.

\subsection{Gain Assignment}
\label{subsection.interconnected.smallgaindesign.GA}
The {\it gain assignment} technique, originally developed in \cite{Jiang-Teel-Praly-MCSS-1994}, provides a systematic approach for assigning arbitrary ISS or IOS gains through feedback for nonlinear systems that can be transformed into a lower-triangular structure.
It can be viewed as a nonlinear extension of the classical pole placement technique for linear time-invariant systems.
The gain assignment technique has since become an important tool for the design of robust nonlinear controllers; see, for example, \cite{Jiang-Teel-Praly-MCSS-1994,PW96,Jiang-Mareels-TAC-1997,JMH99} and the references therein.

This subsection introduces the basic idea of the gain assignment technique \cite{Jiang1997TAC}, whereby feedback is used to transform a system into one with a prescribed Lyapunov function and specified ISS gains. To this end, consider the following first-order nonlinear system subject to exogenous and measurement disturbances:
\begin{subequations}
\label{chapter.ISSsmallgain.example.gainassignment.plant}
\begin{align}
\dot{x}&=f(x,w_1)+g(x,w_1)u,\label{chapter.ISSsmallgain.example.gainassignment.plant1}\\
x^m&=x+w_2,\label{chapter.ISSsmallgain.example.gainassignment.plant2}
\end{align}
\end{subequations}
where $x\in\mathbb{R}$ is the state, $u\in\mathbb{R}$ is the control input, $w_1\in\mathbb{R}$ is a disturbance affecting the system dynamics, $w_2\in\mathbb{R}$ is a measurement disturbance, and $x^m\in\mathbb{R}$ is the measured state. The functions
$f:\mathbb{R}\times\mathbb{R}\rightarrow\mathbb{R}$ and $g:\mathbb{R}\times\mathbb{R}\rightarrow\mathbb{R}$ are locally Lipschitz. Suppose that there exist a function $\psi\in\mathcal{K}$ and a constant $\underline{g}>0$ such that
\begin{subequations}
\begin{align}
|f(x,w_1)|
&\leq\psi(|x|+|w_1|),\\
g(x,w_1)
&\geq\underline{g}
\end{align}
\end{subequations}
for all $x\in\mathbb{R}$ and $w_1\in\mathbb{R}$. The control task is to design a measurement feedback controller so that the resulting closed-loop system is ISS with respect to the inputs $w_1$ and $w_2$.

Consider the candidate Lyapunov function
\begin{align}
V(x)=|x|.
\label{chapter.ISSsmallgain.example.gainassignment.lya}
\end{align}
Then, for every $x\neq0$,
\begin{align}
\nabla V(x)\bigl(f(x,w_1)+g(x,w_1)u\bigr)&=\operatorname{sign}(x)\bigl(f(x,w_1)+g(x,w_1)u\bigr)\nonumber\\
&\leq \psi(|x|+|w_1|)+\operatorname{sign}(x)g(x,w_1)u.\label{chapter.ISSsmallgain.example.gainassignment.lyagradikent}
\end{align}

\begin{figure}[htbp]
\centering
\includegraphics[width=0.8\linewidth,keepaspectratio]{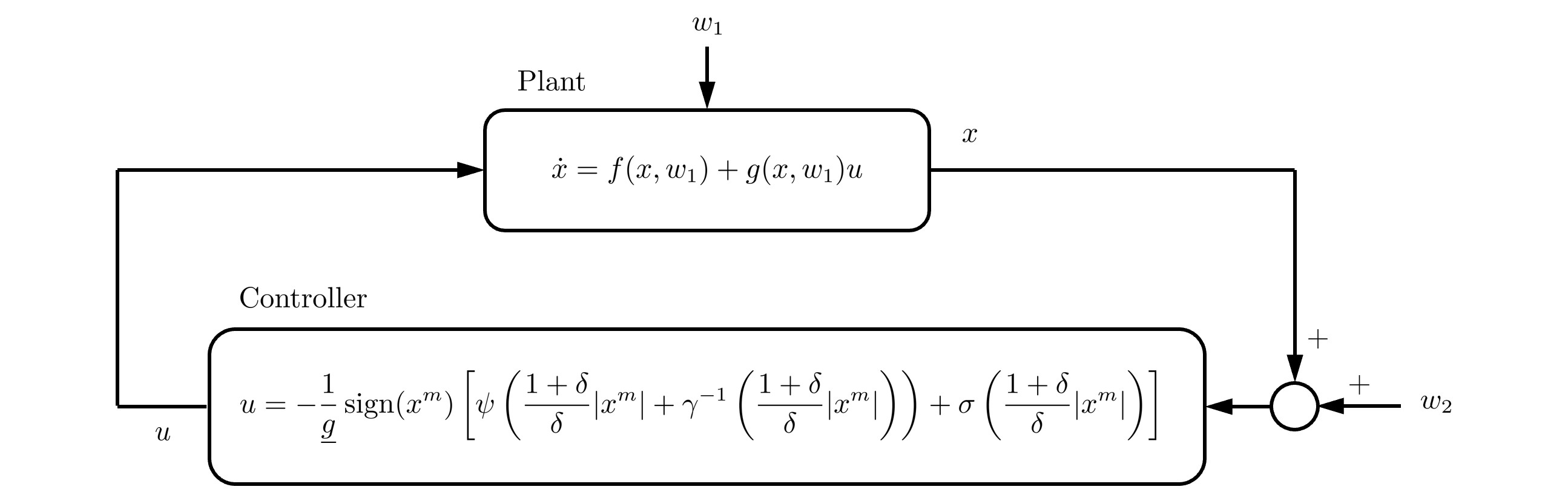}
\caption{The closed-loop system is made ISS by feedback.}
\label{interconnected.figure.figure7}
\end{figure}

Based on this estimate, choose the controller
\begin{align}
u&=-\kappa(x^m)\nonumber\\
&=-\frac{1}{\underline{g}}\operatorname{sign}(x^m)
\left[\psi\left(\frac{1+\delta}{\delta}|x^m|+\gamma^{-1}\left(\frac{1+\delta}{\delta}|x^m|\right)\right)+\sigma\left(\frac{1+\delta}{\delta}|x^m|\right)\right],\label{chapter.ISSsmallgain.example.gainassignment.controllaw}
\end{align}
where $\delta>0$ is a constant, $\gamma\in\mathcal{K}_{\infty}$, and $\sigma:\mathbb{R}_+\rightarrow\mathbb{R}_+$ is a continuous positive-definite function. Figure \ref{interconnected.figure.figure7} shows the block diagram of the above control system.

Consider the closed-loop system composed of the plant \eqref{chapter.ISSsmallgain.example.gainassignment.plant} and the controller \eqref{chapter.ISSsmallgain.example.gainassignment.controllaw}. We verify that $V$ is an ISS-Lyapunov function for the closed-loop system.

Suppose that
\begin{align}
V(x)\geq\max\left\{\gamma(|w_1|),(1+\delta)|w_2|\right\}
\end{align}
and $x\neq0$. By the definition of $V$ in \eqref{chapter.ISSsmallgain.example.gainassignment.lya}, it follows that
\begin{align}
|w_1|\leq\gamma^{-1}(|x|).
\end{align}
Moreover,
\begin{align}
|x^m|&\geq \bigl||x|-|w_2|\bigr|\geq \frac{\delta}{1+\delta}|x|.
\end{align}
Consequently,
\begin{subequations}
\label{chapter.ISSsmallgain.example.gainassignment.bound}
\begin{align}
\psi(|x|+|w_1|)&\leq\psi\left(|x|+\gamma^{-1}(|x|)\right),\label{chapter.ISSsmallgain.example.gainassignment.bound1}\\
\operatorname{sign}(x)g(x,w_1)u&\leq-\psi\left(|x|+\gamma^{-1}(|x|)\right)-\sigma(|x|).\label{chapter.ISSsmallgain.example.gainassignment.bound2}
\end{align}
\end{subequations}
Substituting \eqref{chapter.ISSsmallgain.example.gainassignment.bound} into \eqref{chapter.ISSsmallgain.example.gainassignment.lyagradikent} yields
\begin{align}
\nabla V(x)\left(f(x,w_1)-g(x,w_1)\kappa(x^m)\right)\leq-\sigma(V(x)).
\end{align}

Therefore, for every $x\neq0$,
\begin{align}
V(x)\geq\max\left\{\gamma(|w_1|),\chi(|w_2|)\right\}\Rightarrow\nabla V(x)\left(f(x,w_1)-g(x,w_1)\kappa(x^m)\right)\leq-\sigma(V(x)),
\end{align}
where
\begin{align}
\chi(s)=(1+\delta)s,\quad s\geq0.
\end{align}
Hence, $V$ is an ISS-Lyapunov function for the closed-loop system, with $\gamma$ and $\chi$ serving as the ISS gains associated with the disturbances $w_1$ and $w_2$, respectively.

In the following sections, nontrivial generalizations of the gain assignment technique are discussed to address specific control problems.

\section{Network Small-Gain Theorems}
\label{section.cyclic}

The small-gain theorem introduced in Section \ref{section.interconnected} has found broad applications in the stability and robustness analysis, stabilization, robust adaptive control, observer design, and output regulation of interconnected nonlinear systems; see, e.g., \cite{Chen2015}. For an interconnected system composed of multiple subsystems, if each subsystem is ISS, under what conditions can the stability of the overall interconnected system be guaranteed? One approach is to view the multiple loops as pairwise superpositions of single loops and recursively apply the nonlinear small-gain theorem introduced in Sections \ref{section.interconnected.trajectory} and \ref{section.interconnected.Lya}. An alternative approach is to consider all interconnection loops simultaneously and analyze them directly.

\begin{example}[\cite{Liu-Jiang-Hillbook2014}]
To illustrate the need of small-gain results for network analysis, consider a nonlinear dynamical network composed of three subsystems:
\begin{align}
&\dot{x}_i=f_i(x),~~~i=1,2,3,\label{cyclic.dynamicnetworkexample}
\end{align}
where $x_i\in\mathbb{R}^{n_i}$ is the state of the $i$-th subsystem, $x=[x_1^T,x_2^T,x_3^T]^T$, and $f_i:\mathbb{R}^{n_1+n_2+n_3}\rightarrow\mathbb{R}^{n_i}$ is a locally Lipschitz function satisfying $f_i(0)=0$.

Suppose that each $x_i$-subsystem has an ISS-Lyapunov function $V_i$, which is positive definite and radially unbounded, and satisfies
\begin{align}
V_i(x_i)\geq\max_{j\neq i}\left\{\gamma_{ij}(V_j(x_j))\right\}\Rightarrow \nabla V_i(x_i)f_i(x)\leq-\alpha_i(V_i(x_i)) \label{cyclic.ISSLyapunovexample}
\end{align}
for all $x\in\mathbb{R}^{\sum_{i=1}^{N}n_i}$, where $\gamma_{ij}\in\mathcal{K}\cup\{0\}$ represents the ISS gains and $\alpha_i$ is a continuous and positive definite function. We consider the case in which only $\gamma_{12},\gamma_{13},\gamma_{21},\gamma_{32},\gamma_{31}$ are nonzero ISS gains.

The gain interconnection structure of the dynamical network can be represented by a directed graph, referred to as the {\it gain digraph}, in which the subsystems are represented by nodes and the nonzero gain interconnections by directed links. Since the gain digraph captures the interrelationships among the Lyapunov functions of the subsystems, each $x_i$-subsystem is associated with its corresponding ISS-Lyapunov function $V_i$. The gain digraph of the dynamical network defined above is shown in Figure \ref{cyclic.figure.gaingraphexample}.

\begin{figure}[htbp]
\centering
\includegraphics[width=0.8\linewidth,keepaspectratio]{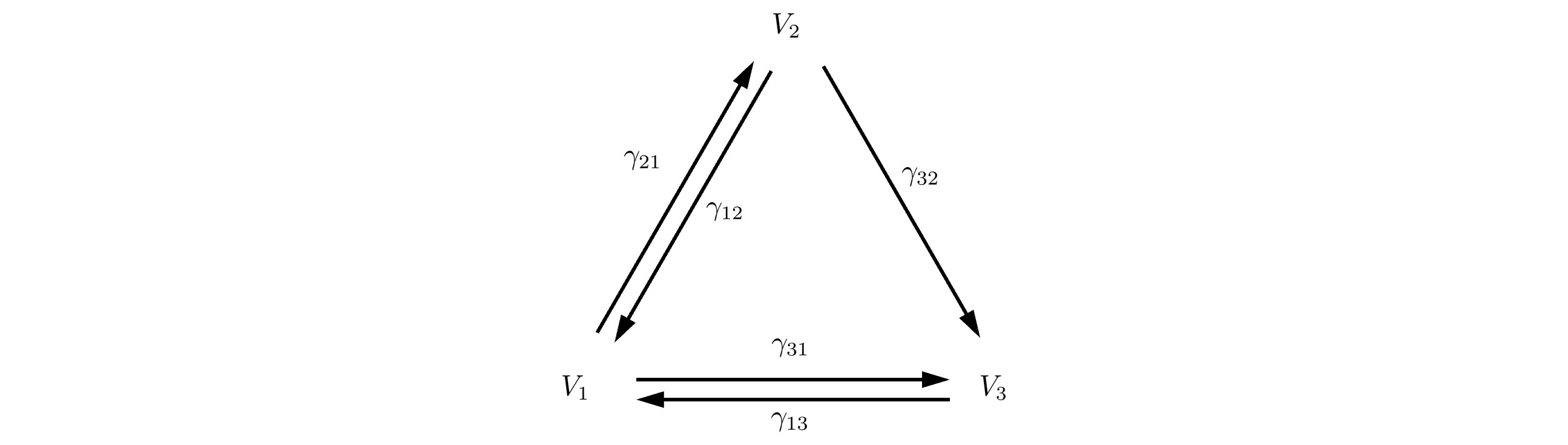}
\caption{The gain digraph of the dynamical network \eqref{cyclic.dynamicnetworkexample}.}
\label{cyclic.figure.gaingraphexample}
\end{figure}

We consider using the small-gain theorem introduced in Section \ref{section.interconnected} twice to analyze the stability property of the dynamical network.
First, we divide the dynamical network into two parts: the $(x_1,x_2)$-subsystem with $x_3$ as the input and the $x_3$-subsystem with $(x_1,x_2)$ as the input.

The $(x_1,x_2)$-subsystem is ISS because the small-gain condition is satisfied:
\begin{align}
\gamma_{12}\circ\gamma_{21}<\id.\label{cyclic.example.con1}
\end{align}

We construct an ISS-Lyapunov function for the $(x_1,x_2)$-subsystem as
\begin{align}
V_{(1,2)}(x_1,x_2)=\max\left\{V_1(x_1),\sigma(V_2(x_2))\right\},
\end{align}
where $\sigma$ is a class $\mathcal{K}_{\infty}$ function that is continuously differentiable on $(0,\infty)$ and satisfies
\begin{align}
\sigma>\gamma_{12},~~\sigma^{-1}>\gamma_{21}.
\end{align}
Then, it holds that
\begin{align}
V_{(1,2)}(x_1,x_2)\geq\gamma_{13}(V_3(x_3))\Rightarrow\nabla V_{(1,2)}(x_1,x_2)f_{(1,2)}(x)\leq-\alpha_{(1,2)}(V_{(1,2)}(x_1,x_2))~~~\text{a.e.},
\end{align}
where $f_{(1,2)}(x):=[f_1^T(x),f_2^T(x)]^T$ and $\alpha_{(1,2)}$ is a continuous and positive definite function.

From \eqref{cyclic.ISSLyapunovexample}, the influence of $V_{(1,2)}(x_1,x_2)$ to $V_3(x_3)$ can be represented by
\begin{align}
V_3(x_3)\geq\gamma_{3(1,2)}(V_{(1,2)}(x_1,x_2))\Rightarrow\nabla V_3(x_3)f_3(x)\leq-\alpha_3(V_3(x_3)),
\end{align}
where $\gamma_{3(1,2)}(s):=\max\{\gamma_{31}(s),\gamma_{32}\circ\sigma^{-1}(s)\}$ for $s\geq 0$.

Then, we consider the interconnection of the $(x_1,x_2)$-subsystem and the $x_3$-subsystem. The dynamical network is asymptotically stable at the origin if it satisfies the small-gain condition $\gamma_{13}\circ\gamma_{3(1,2)}<\id$, or equivalently,
\begin{subequations}
\begin{align}
&\gamma_{13}\circ\gamma_{31}<\id,\label{cyclic.example.con2}\\
&\gamma_{13}\circ\gamma_{32}\circ\sigma^{-1}<\id.\label{cyclic.example.con3}
\end{align}
\end{subequations}
The satisfaction of condition \eqref{cyclic.example.con3} depends on the choice of $\sigma$, which is subject to constraints $\sigma>\gamma_{12}$ and $\sigma^{-1}>\gamma_{21}$.
Note that \eqref{cyclic.example.con1} guarantees the existence of $\sigma$ to satisfy the constraints. By choosing $\sigma$ such that $\sigma^{-1}>\gamma_{21}$ and $\sigma^{-1}$ is very close to $\gamma_{21}$, \eqref{cyclic.example.con3} can be guaranteed by
\begin{align}
\gamma_{13}\circ\gamma_{32}\circ\gamma_{21}<\id.\label{cyclic.example.con3'}
\end{align}

Thus, the dynamical network is asymptotically stable at the origin if \eqref{cyclic.example.con1}, \eqref{cyclic.example.con2}, and \eqref{cyclic.example.con3'} are satisfied. This means that the composition of the ISS gains along every simple cycle in the gain digraph should be less than $\id$. This condition is referred to as the cyclic-small-gain condition.
\end{example}

A basic stability problem in network science is determining when a dynamical network is robustly stable. Here, we consider a dynamical network composed of multiple ISS subsystems and ask whether the cyclic-small-gain condition is sufficient to guarantee the ISS of the overall network. In addition, we investigate how to construct an ISS-Lyapunov function for the dynamical network from the ISS-Lyapunov functions of its individual subsystems.


\subsection{Trajectory-Based Cyclic-Small-Gain Theorem}
\label{section.cyclic.Trajectory}

This section extends the aforementioned nonlinear small-gain theorem to interconnected systems consisting of multiple subsystems coupled through multiple interconnection loops.


Consider the following dynamical network composed of $N$ interconnected subsystems:
\begin{align}
\dot{x}_i=f_i(x_1,\ldots,x_N,w_i),~i=1,\ldots,N\label{chapter.ISSsmallgain.section.nonlinearsmallgain.subsection.cyclic.plant}
\end{align}
where $x_i\in\mathbb{R}^{n_i}$ is the state of subsystem $i$, $w_i\in\mathbb{R}^{m_i}$ is the external input of subsystem $i$, and $f_i:\mathbb{R}^{n_1}\times\cdots\times\mathbb{R}^{n_N}\times\mathbb{R}^{m_i}\rightarrow\mathbb{R}^{n_i}$ is a locally Lipschitz function satisfying $f_i(0,\ldots,0)=0$. For notational convenience, the state and input of the entire interconnected system are denoted as $x=[x_1^T,\ldots,x_N^T]^T$ and $w=[w_1^T,\ldots,w_N^T]^T$, respectively. When $u$ is regarded as a function of time $t$, it is assumed to be piecewise continuous and bounded with respect to time.

Assume that each $x_i$-subsystem ($i=1,\ldots,N$) of system \eqref{chapter.ISSsmallgain.section.nonlinearsmallgain.subsection.cyclic.plant} is ISS. That is, there exist $\beta_i\in\mathcal{KL}$, $\gamma_{ij}\in\mathcal{K}$ ($j\neq i$), and $\chi_i\in\mathcal{K}$ such that for any initial state $x_i(0)$ and any piecewise continuous and bounded inputs $x_j$ ($j\neq i$) and $w_i$,
\begin{align}
|x_i(t)|\leq\max_{j\neq i}\{\beta_i(|x_i(0)|,t),\gamma_{ij}(\|x_j\|_{\infty}),\chi_i(\|w_i\|_{\infty})\}\label{chapter.ISSsmallgain.section.nonlinearsmallgain.subsection.cyclic.ISScon}
\end{align}
holds for all $t\geq 0$.

Theorem \ref{chapter.ISSsmallgain.theorem.cyclic} presents the nonlinear cyclic-small-gain theorem based on trajectory-based ISS arguments \cite{Jiang-Wang-WCICA-2008}.

\begin{thm}\label{chapter.ISSsmallgain.theorem.cyclic}
Consider the interconnected system \eqref{chapter.ISSsmallgain.section.nonlinearsmallgain.subsection.cyclic.plant}, where $x$ is the state and $w$ is the input. Assume that each subsystem $i$ ($i=1,\ldots,N$) is ISS and satisfies property \eqref{chapter.ISSsmallgain.section.nonlinearsmallgain.subsection.cyclic.ISScon}. If
\begin{align}
\gamma_{i_1i_2}\circ\gamma_{i_2i_3}\circ\cdots\circ\gamma_{i_ri_1}<\id\label{chapter.ISSsmallgain.theorem.cyclic.smallgaincondition1}
\end{align}
holds for every simple cycle $(i_1,i_2,\ldots,i_r,i_1)$ in the interconnected system, then the interconnected system is ISS, i.e., there exist $\beta\in\mathcal{KL}$ and $\chi\in\mathcal{K}$ such that for any initial state $x(0)$ and any piecewise continuous and bounded input $w$,
\begin{align}
|x(t)|\leq\max\{\beta(|x(0)|,t),\chi(\|w\|_{\infty})\}
\end{align}
holds for all $t\geq 0$.
\end{thm}

In general, condition \eqref{chapter.ISSsmallgain.theorem.cyclic.smallgaincondition1} requires the composition of the gains along each simple cycle of the interconnected system to be less than the identity function and is therefore referred to as the {\it nonlinear cyclic-small-gain condition}. For an interconnected system consisting of two subsystems, this condition reduces to the nonlinear small-gain condition in Theorem \ref{interconnected.theorem.trajectory1} introduced in Section \ref{section.interconnected.trajectory}.

The following example illustrates how to use the nonlinear cyclic-small-gain theorem to determine the stability properties of an interconnected nonlinear system.

\begin{example}\label{chapter.ISSsmallgain.example.cyclicsmallgain}
Consider the system:
\begin{subequations}
\label{chapter.ISSsmallgain.example.cyclicsmallgain.plant}
\begin{align}
\dot{x}_1&=-x_1^5+ax_2^3\label{chapter.ISSsmallgain.example.cyclicsmallgain.plant1}\\
\dot{x}_2&=-x_2^7+ax_3^5\label{chapter.ISSsmallgain.example.cyclicsmallgain.plant2}\\
\dot{x}_3&=-x_3^3+ax_1^7\label{chapter.ISSsmallgain.example.cyclicsmallgain.plant3}
\end{align}
\end{subequations}
where $x=[x_1,x_2,x_3]^T\in\mathbb{R}^3$ is the state and $a$ is a nonnegative constant. For the $x_i$-subsystem, define
\begin{align}
V_i(x_i)=|x_i|\label{chapter.ISSsmallgain.example.cyclicsmallgain.lyapunov}
\end{align}
It can be readily verified that for any constant $\delta$ satisfying $0<\delta<1$,
\begin{subequations}
\begin{align}
&V_1(x_1)\geq\left(\frac{a}{1-\delta}\right)^{{1}/{5}}|x_2|^{{3}/{5}}~\Rightarrow~\nabla V_1(x_1)(-x_1^5+ax_2^3)\leq-\delta V_1^5(x_1)\label{chapter.ISSsmallgain.example.cyclicsmallgain.lyapunovproperty1}\\
&V_2(x_2)\geq\left(\frac{a}{1-\delta}\right)^{{1}/{7}}|x_3|^{{5}/{7}}~\Rightarrow~\nabla V_2(x_2)(-x_2^7+ax_3^5)\leq-\delta V_2^7(x_2)\label{chapter.ISSsmallgain.example.cyclicsmallgain.lyapunovproperty2}\\
&V_3(x_3)\geq\left(\frac{a}{1-\delta}\right)^{{1}/{3}}|x_1|^{{7}/{3}}~\Rightarrow~\nabla V_3(x_3)(-x_3^3+ax_1^7)\leq-\delta V_3^3(x_2)\label{chapter.ISSsmallgain.example.cyclicsmallgain.lyapunovproperty3}
\end{align}
\end{subequations}
Hence, there exist $\beta_1,\beta_2,\beta_3\in\mathcal{KL}$ such that
\begin{subequations}
\begin{align}
V_1(x_1(t))&\leq\max\left\{\beta_1(V_1(x_1(0)),t),\left(\frac{a}{1-\delta}\right)^{{1}/{5}}\|x_2\|_{\infty}^{{3}/{5}}\right\}\\
V_2(x_2(t))&\leq\max\left\{\beta_2(V_2(x_2(0)),t),\left(\frac{a}{1-\delta}\right)^{{1}/{7}}\|x_3\|_{\infty}^{{5}/{7}}\right\}\\
V_3(x_3(t))&\leq\max\left\{\beta_3(V_3(x_3(0)),t),\left(\frac{a}{1-\delta}\right)^{{1}/{3}}\|x_1\|_{\infty}^{{7}/{3}}\right\}
\end{align}
\end{subequations}
Equivalently,
\begin{subequations}
\begin{align}
|x_1(t)|&\leq\max\left\{\beta_1(|x_1(0)|,t),\gamma_{12}(\|x_2\|_{\infty})\right\}\\
|x_2(t)|&\leq\max\left\{\beta_2(|x_2(0)|,t),\gamma_{23}(\|x_3\|_{\infty})\right\}\\
|x_3(t)|&\leq\max\left\{\beta_3(|x_3(0)|,t),\gamma_{31}(\|x_1\|_{\infty})\right\}
\end{align}
\end{subequations}
where
\begin{align}
\gamma_{12}(s)=\left(\frac{a}{1-\delta}\right)^{{1}/{5}}s^{{3}/{5}},~~~\gamma_{23}(s)=\left(\frac{a}{1-\delta}\right)^{{1}/{7}}s^{{5}/{7}},~~~\gamma_{31}(s)=\left(\frac{a}{1-\delta}\right)^{{1}/{3}}s^{{7}/{3}}
\end{align}
are the gains of the three subsystems, respectively. Hence, system \eqref{chapter.ISSsmallgain.example.cyclicsmallgain.plant} is an interconnected system composed of three ISS subsystems, and the gain interconnections among the three subsystems form a simple cycle (as shown in Figure \ref{chapter.ISSsmallgain.figure.cycliccycle}).

\begin{figure}[htbp]
\centering
\includegraphics[width=0.8\linewidth,keepaspectratio]{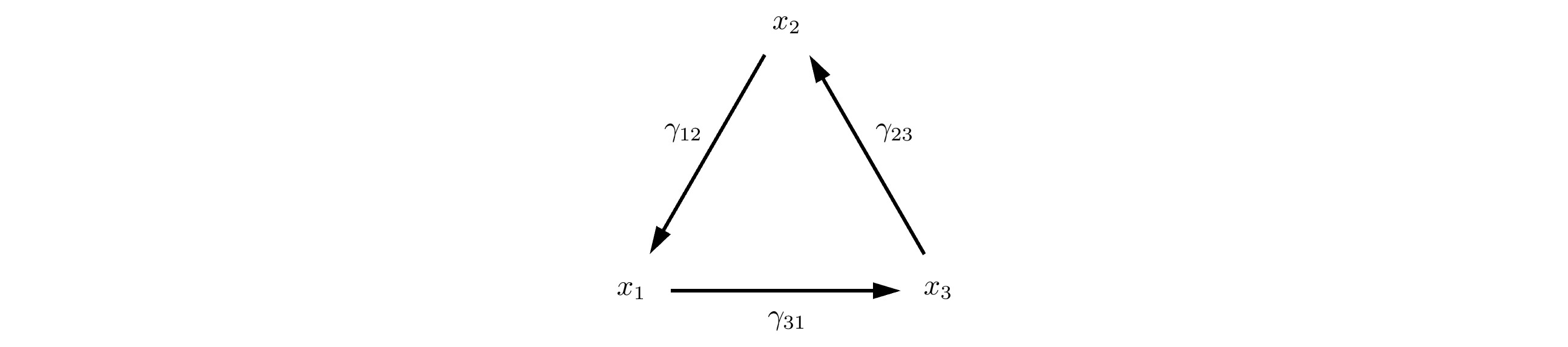}
\caption{An interconnected system formed by three subsystems connected in sequence}
\label{chapter.ISSsmallgain.figure.cycliccycle}
\end{figure}

If $0\leq a<1$, then by choosing $\delta<1-a$, one can guarantee that
\begin{align}
\gamma_{12}\circ\gamma_{23}\circ\gamma_{31}(s)=\gamma_{12}(\gamma_{23}(\gamma_{31}(s)))=\left(\frac{a}{1-\delta}\right)^{{3}/{7}}s<s
\end{align}
holds for all $s>0$, i.e.,
\begin{align}
\gamma_{12}\circ\gamma_{23}\circ\gamma_{31}<\id
\end{align}
In this case, the interconnected system \eqref{chapter.ISSsmallgain.example.cyclicsmallgain.plant} is globally asymptotically stable at the origin. If $a\geq1$, however, no constant $\delta$ satisfying $0<\delta<1$ can be found such that the small-gain condition \eqref{interconnected.trajectory.smallgain} holds, and the global asymptotic stability of system \eqref{chapter.ISSsmallgain.example.cyclicsmallgain.plant} at the origin cannot be guaranteed. Figure \ref{chapter.ISSsmallgain.figure.marginalcyclicsmallgain} shows the state trajectories starting from the same initial state for different values of the parameter $a$.

\begin{figure}[htbp]
\centering
\includegraphics[width=0.856\textwidth]{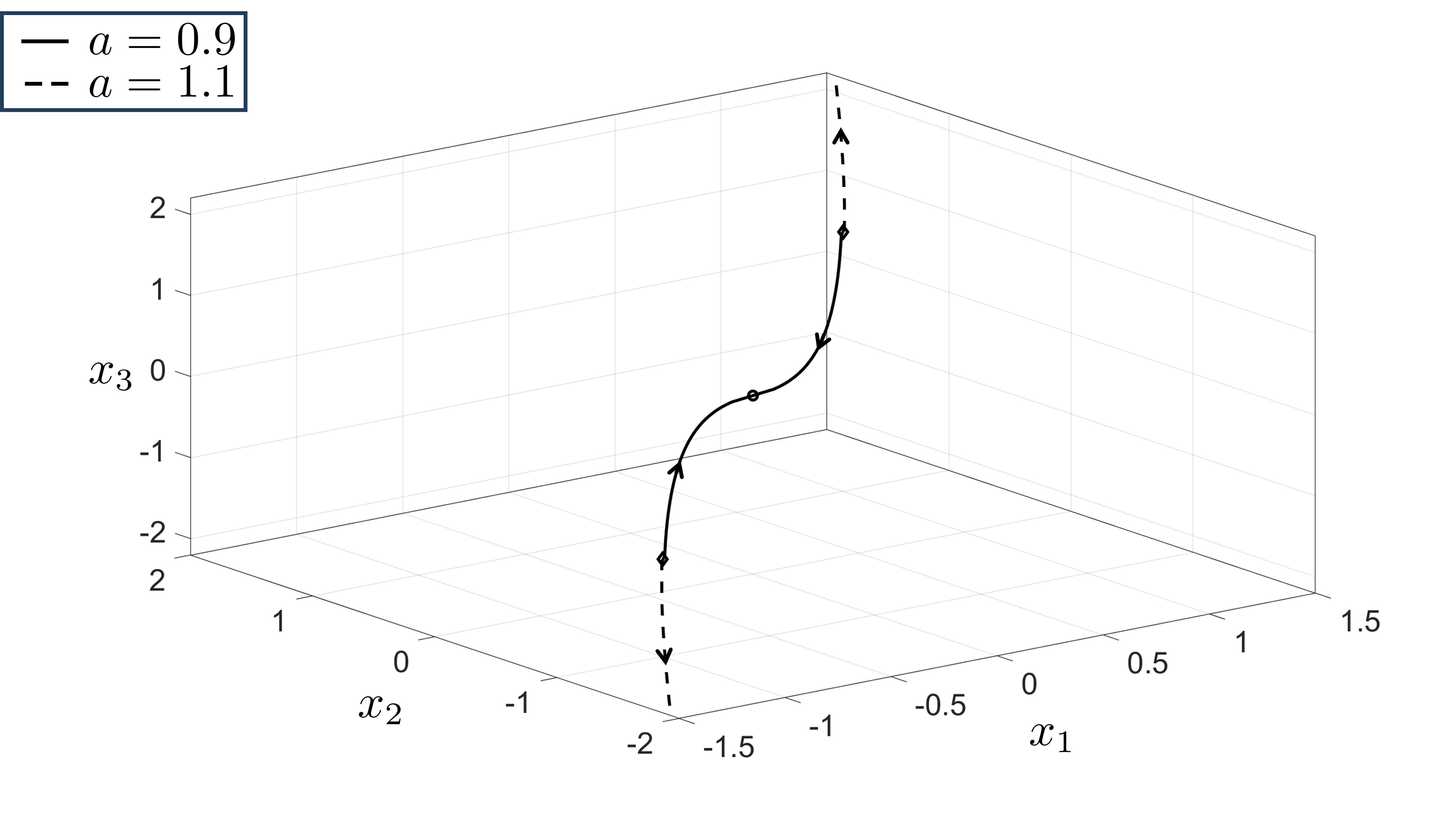}
\caption{State trajectories of an interconnected system under satisfied and unsatisfied nonlinear cyclic-small-gain conditions.}
\label{chapter.ISSsmallgain.figure.marginalcyclicsmallgain}
\end{figure}

In particular, when $a=1$, any state $(x_1,x_2,x_3)$ satisfying $x_1^{35}=x_2^{21}=x_3^{15}$ is an equilibrium point of system \eqref{chapter.ISSsmallgain.example.cyclicsmallgain.plant}. Hence, when $a=1$, the system certainly cannot be asymptotically stable at the origin.
\end{example}

\subsection{Lyapunov-Based Cyclic-Small-Gain Theorem}
\label{section.cyclic.Lyapunov}

Assume that each subsystem $i$ ($i=1,\ldots,N$) of the interconnected system \eqref{chapter.ISSsmallgain.section.nonlinearsmallgain.subsection.cyclic.plant} is ISS and admits a continuously differentiable ISS-Lyapunov function $V_i:\mathbb{R}^{n_i}\rightarrow\mathbb{R}_+$ satisfying the following conditions:
\begin{enumerate}
\item There exist $\underline{\alpha}_i,\overline{\alpha}_i\in\mathcal{K}_{\infty}$ such that
\begin{align}
\underline{\alpha}_i(|x_i|)
\leq V_i(x_i)
\leq\overline{\alpha}_i(|x_i|)
\label{chapter.ISSsmallgain.section.nonlinearsmallgain.subsection.cyclic.ISSLyacon1}
\end{align}
for all $x_i$;

\item There exist $\gamma_{ij}\in\mathcal{K}$ for $j\neq i$, $\chi_i\in\mathcal{K}$, and a continuous positive definite function $\alpha_i:\mathbb{R}_+\rightarrow\mathbb{R}_+$ such that
\begin{align}
&V_i(x_i)\geq
\max_{j\neq i}
\left\{
\gamma_{ij}(V_j(x_j)),
\chi_i(|w_i|)
\right\}
\Rightarrow
\nabla V_i(x_i)
f_i(x_1,\ldots,x_N,w_i)
\leq
-\alpha_i(V_i(x_i))
\label{chapter.ISSsmallgain.section.nonlinearsmallgain.subsection.cyclic.ISSLyacon2}
\end{align}
for all $x$ and $w_i$.
\end{enumerate}

For notational convenience, denote the dynamics of the interconnected system \eqref{chapter.ISSsmallgain.section.nonlinearsmallgain.subsection.cyclic.plant} by
\begin{align}
f(x,w)=[f_1^T(x,w_1),\ldots,f_N^T(x,w_N)]^T
\end{align}

Theorem \ref{chapter.ISSsmallgain.theorem.cyclicLya1} presents a Lyapunov-based nonlinear cyclic-small-gain theorem that provides a systematic way to construct an ISS-Lyapunov function for the overall network from the ISS-Lyapunov functions of its subsystems \cite{LHJ11cyclicCT}.

\begin{thm}
\label{chapter.ISSsmallgain.theorem.cyclicLya1}
Consider the interconnected system \eqref{chapter.ISSsmallgain.section.nonlinearsmallgain.subsection.cyclic.plant}. Suppose that each subsystem admits an ISS-Lyapunov function $V_i$ satisfying \eqref{chapter.ISSsmallgain.section.nonlinearsmallgain.subsection.cyclic.ISSLyacon1}--\eqref{chapter.ISSsmallgain.section.nonlinearsmallgain.subsection.cyclic.ISSLyacon2}. If
\begin{align}
\gamma_{i_1i_2}
\circ\gamma_{i_2i_3}
\circ\cdots
\circ\gamma_{i_ri_1}
<
\id
\label{chapter.ISSsmallgain.theorem.cyclicLya1.smallgaincondition2}
\end{align}
holds for every simple cycle $(i_1,i_2,\ldots,i_r,i_1)$ in the interconnected system, then the following statements hold:
\begin{itemize}
\item The interconnected system is ISS.
\item 
If, additionally, the interconnection digraph among the subsystems contains a globally reachable subsystem, denoted by the $x_{i^*}$-subsystem, in such a way that there exists a path from every subsystem to the $x_{i^*}$-subsystem,
then an ISS-Lyapunov function of the overall interconnected system takes the following form
\begin{align}
V(x)=\max_{i=1,\ldots,N}\left\{\sigma_i(V_i(x_i))\right\}
\end{align}
where
\begin{subequations}
\begin{align}
\sigma_{i^*}(s)&=s,\\
\sigma_j(s)&=\max_{(i^*,i_2,\ldots,i_r,j)\in\mathcal{P}_{i^*j}}
\left\{\hat{\gamma}_{i^*i_2}\circ\hat{\gamma}_{i_2i_3}\circ\cdots\circ\hat{\gamma}_{i_rj}(s)\right\},
\end{align}
\end{subequations}
with $\mathcal{P}_{i^*j}$ denoting the set of all paths from the $x_j$-subsystem to the $x_{i^*}$-subsystem, and
$\hat{\gamma}_{ij}\geq \gamma_{ij}$ being of class $\mathcal{K}_{\infty}$,
continuously differentiable on $(0,\infty)$ and satisfying the cyclic-small-gain condition \eqref{chapter.ISSsmallgain.theorem.cyclicLya1.smallgaincondition2} when each $\gamma_{ij}$ is replaced by $\hat{\gamma}_{ij}$.
%
\end{itemize}
\end{thm}

\begin{example}
\label{chapter.ISSsmallgain.example.lyapunovcyclicsmallgain}
Consider again system \eqref{chapter.ISSsmallgain.example.cyclicsmallgain.plant} in Example \ref{chapter.ISSsmallgain.example.cyclicsmallgain}. It follows from the discussion in Example \ref{chapter.ISSsmallgain.example.cyclicsmallgain} that
\begin{align}
V_i(x_i)=|x_i|
\label{chapter.ISSsmallgain.example.lyapunovcyclicsmallgain.lyapunov}
\end{align}
is an ISS-Lyapunov function for the $x_i$-subsystem and satisfies
\begin{subequations}
\begin{align}
&V_1(x_1)\geq\gamma_{12}(V_2(x_2))\Rightarrow \nabla V_1(x_1)(-x_1^5+ax_2^3)\leq-\delta V_1^5(x_1),\label{chapter.ISSsmallgain.example.lyapunovcyclicsmallgain.lyapunovproperty1}\\
&V_2(x_2)\geq\gamma_{23}(V_3(x_3))\Rightarrow\nabla V_2(x_2)(-x_2^7+ax_3^5)\leq-\delta V_2^7(x_2),\label{chapter.ISSsmallgain.example.lyapunovcyclicsmallgain.lyapunovproperty2}\\
&V_3(x_3)\geq\gamma_{31}(V_1(x_1))\Rightarrow\nabla V_3(x_3)(-x_3^3+ax_1^7)\leq-\delta V_3^3(x_3).\label{chapter.ISSsmallgain.example.lyapunovcyclicsmallgain.lyapunovproperty3}
\end{align}
\end{subequations}
Here, the constant $\delta$ can be chosen arbitrarily subject to
$0<\delta<1$, and the gain functions are defined by
\begin{align}
\gamma_{12}(s)
=\left(\frac{a}{1-\delta}\right)^{1/5}s^{3/5},~~~\gamma_{23}(s)
=\left(\frac{a}{1-\delta}\right)^{1/7}s^{5/7},~~~\gamma_{31}(s)
=\left(\frac{a}{1-\delta}\right)^{1/3}s^{7/3}.
\end{align}

If $a<1$, choose $\delta<1-a$. The Lyapunov-based nonlinear cyclic-small-gain theorem, namely, Theorem \ref{chapter.ISSsmallgain.theorem.cyclicLya1}, guarantees that the interconnected system is globally asymptotically stable at the origin. In the gain interconnection digraph of the three subsystems, shown in Figure \ref{chapter.ISSsmallgain.figure.cycliccycle}, there exists a path from both the $x_2$-subsystem and the $x_3$-subsystem to the $x_1$-subsystem. Accordingly, choose
\begin{align}
\sigma_1=\id,\quad
\sigma_2=\hat{\gamma}_{12},\quad\sigma_3=\hat{\gamma}_{12}\circ\hat{\gamma}_{23},
\end{align}
where
\begin{align}
\hat{\gamma}_{12}(s)&=\left(\frac{a}{1-\delta'}\right)^{1/5}s^{3/5},~~~\hat{\gamma}_{23}(s)=\left(\frac{a}{1-\delta'}\right)^{1/7}s^{5/7},
\end{align}
and the constant $\delta'$ satisfies
\begin{align}
\delta<\delta'<1-a.
\end{align}
It is straightforward to verify that the interconnected system continues to satisfy the nonlinear cyclic-small-gain condition when the original gains $\gamma_{12}$ and $\gamma_{23}$ are replaced by $\hat{\gamma}_{12}$ and $\hat{\gamma}_{23}$, respectively. Therefore, by applying Theorem \ref{chapter.ISSsmallgain.theorem.cyclicLya1}, an ISS-Lyapunov function for the overall interconnected system can be constructed from the subsystem ISS-Lyapunov functions $V_i$ as follows:
%
\begin{align}
V(x)=\max\left\{\sigma_1(V_1(x_1)),\sigma_2(V_2(x_2)),\sigma_3(V_3(x_3))\right\}.\label{chapter.ISSsmallgain.example.lyapunovcyclicsmallgain.totallyapunov}
\end{align}
\end{example}
It should be noted that the requirement in Theorem \ref{chapter.ISSsmallgain.theorem.cyclicLya1} that the interconnection digraph among the subsystems be directed and connected is imposed solely for convenience. If this connectivity condition is not satisfied, Theorem \ref{chapter.ISSsmallgain.theorem.cyclicLya1} can first be applied to each disconnected component to construct an ISS-Lyapunov function for that component. An ISS-Lyapunov function for the overall interconnected system can then be constructed by taking the maximum of the ISS-Lyapunov functions associated with the individual components. A particularly simple case arises when all coupling gains between any pair of subsystems are zero.

\begin{example}
\label{chapter.ISSsmallgain.example.isolated}
Consider an interconnected system of the form \eqref{chapter.ISSsmallgain.section.nonlinearsmallgain.subsection.cyclic.plant} consisting of $N$ subsystems. Suppose that each $x_i$-subsystem is ISS, while all coupling gains among the subsystems are zero. This does not, of course, imply that the subsystems are dynamically uncoupled. More specifically, suppose that each $x_i$-subsystem admits an ISS-Lyapunov function $V_i$ satisfying
\begin{align}
V_i(x_i)\geq\chi_i(|w_i|)\Rightarrow\nabla V_i(x_i)f_i(x,w_i)\leq-\alpha_i(V_i(x_i)),\quad i=1,\ldots,N,
\end{align}
where $\chi_i\in\mathcal{K}$ and $\alpha_i:\mathbb{R}_+\rightarrow\mathbb{R}_+$ is a continuous positive definite function. In the present case, the cyclic-small-gain condition trivially holds and an ISS-Lyapunov function for the overall network can be constructed as follows:
\begin{align}
V(x)=\max_{i=1,\ldots,N}\left\{\sigma_i(V_i(x_i))\right\},
\end{align}
where $\sigma_i$ is an arbitrary $\mathcal{K}_{\infty}$ function that is continuously differentiable on $(0,\infty)$.
\end{example}

\subsection{Generalizations of the Cyclic-Small-Gain Theorem: A Case Study in Finite-Time Stability}
\label{section.finite}

Over the past few decades, finite-time stability (FTS) and finite-time stabilization have attracted considerable attention from the nonlinear systems and control community. The FTS behavior of systems was first studied in the literature on optimal control \cite{Book1982Ryan, Salehi1982_TAC}, and early efforts can be found in \cite{Haimo1986_SIAM, Ryan1991_DC, Bhat1998_TAC}. However, systematic analysis has not been carried out until \cite{Bhat2000_SIAM}. Reference \cite{Bhat2000_SIAM} contributes a Lyapunov formulation of FTS for continuous-time nonlinear systems. In particular, FTS-Lyapunov functions are defined with decreasing rates locally characterized by power functions with positive powers less than one. Subsequently, the concept of FTS has been extended to various nonlinear systems \cite{Orlov2005_SIAM, RenmingYang2012_SIAM, XiaodiLi2019_Auto, YuchunLi2019_Auto, ShixianLuo2022_TAC}, and used for finite-time stabilization \cite{YiguangHong2006_TAC, XianfuZhang2012_Auto, ShihongDing2012_Auto, Polyakov2015_Auto, JianWu2016_Auto, ChangchunHua2017_TAC, ZongYaoSun2017_Auto, BinZhou2020_Auto, ZhiLiangZhao2021_TAC}. For systems subject to exogenous inputs, the notion of finite-time input-to-state stability (FTISS) was first proposed in \cite{YiguangHong2010_SIAMJCO} to characterize how the external inputs impact the internal finite-time stability properties. More theoretical tools for FTISS can be found in \cite{LopezRamirez2020_SCL}, and the concept of FTISS was extended to nonlinear impulsive systems in \cite{XinyiHe2022_Auto}. One may also recognize the efforts for finite-time versions of the nonlinear small-gain theorem. In particular, reference \cite{YiguangHong2010_SIAMJCO} contributed a trajectory-based small-gain theorem for interconnected FTISS systems, while the author of \cite{Pavlichkov2018_CDC} proposed a small-gain theorem for FTISS of infinite networks with linear interconnection gains.

To demonstrate the generality of the nonlinear small-gain theorem, we present here a nonlinear small-gain result for finite-time stability. Consider a large-scale nonlinear network, the $i$th subsystem of which is described by
\begin{align}
\dot{x}_i&=f_i(x_1,\ldots,x_N,w_i), \quad i=1,\ldots,N\label{plant}
\end{align}
where $x_i\in\mathbb{R}^{n_i}$ is the state of the $i$th subsystem, $w_i \in \mathbb{R}^{m_i}$ represents the external disturbance input, and $f_i:\mathbb{R}^{n_1}\times\cdots\times\mathbb{R}^{n_N}\times\mathbb{R}^{m_i}\rightarrow\mathbb{R}^{n_i}$ is a continuous function satisfying $f_i (0,\ldots,0,0)=0$. For $i=1,\ldots,N$, when $u_i$ is considered as a function of time, we assume that $u_i:\mathbb{R}_+\rightarrow\mathbb{R}^{m_i}$ is measurable and locally essentially bounded. Denote $x=[x_1^T,\ldots,x_N^T]^T$.

Each $x_i$-subsystem is assumed to possess an FTISS-Lyapunov function. In particular, assume that each $x_i$-subsystem ($i=1,\ldots,N$) of system \eqref{plant} admits a continuous function $V_i:\mathbb{R}^{n_i}\rightarrow\mathbb{R}_+$ satisfying the following conditions:
\begin{itemize}
\item there exist $\underline{\alpha}_i,\overline{\alpha}_i\in\mathcal{K}_{\infty}$ such that
\begin{align}
\underline{\alpha}_i(|x_i|)\leq V_i(x_i)\leq\overline{\alpha}_i(|x_i|) \label{assumption Vi unbounded}
\end{align}
for all $x_i\in\mathbb{R}^{n_i}$;
\item there exist $\gamma_{ij}\in\mathcal{K}_{\infty} \cup \{ 0 \}$ for $j\neq i$, $\chi_i\in\mathcal{K}_{\infty} \cup \{ 0 \}$ and $\rho_i\in\mathcal{P}^e \mathcal{D}$\footnote{A positive definite function $\alpha$ is said to be of class $\mathcal{P}^e \mathcal{D}$ if there exist constants $a>0$, $0<b<1$ and $\delta > 0$ such that $\alpha (s) = a s^b$ for $s \in [0, \delta)$.} such that, for any measurable and locally essentially bounded $x_j$ for $j \neq i$ and $u_i$, along the trajectories of the $x_i$-subsystem,
\begin{align}
V_i(x_i(t))\geq\max_{j\neq i}\{\gamma_{ij}(V_j(x_j(t))),\chi_i(|w_i(t)|)\}\Rightarrow D^+V_i(x_i(t))\leq-\rho_i(V_i(x_i(t)))  \label{assumption dot V}
\end{align}
holds for all $t\geq 0$.
\end{itemize}

We are ready to state a finite-time small-gain theorem for a network of FTISS subsystems.

\begin{thm}\label{theorem_finitetime}
Assume that each $x_i$-subsystem ($i=1,\ldots,N$) of system \eqref{plant} admits a continuous function $V_i:\mathbb{R}^{n_i}\rightarrow\mathbb{R}_+$ satisfying \eqref{assumption Vi unbounded} and \eqref{assumption dot V}. The system \eqref{plant} is FTISS with $x$ as the state and $w_i$ for $i= 1, \ldots,N $ as the inputs, if there exist $\hat{\gamma}_{ij} \in \mathcal{K}_\infty^e \cup \{ 0 \}$\footnote{A function $\alpha \in \mathcal{K}_\infty$ is said to be of class $\mathcal{K}_\infty^e$ if there exist real constants $a_i \neq 0$, $b_i>0$ for $i=1,\ldots,n$ and $\delta > 0$ such that $\alpha (s) = \sum_{i=1}^{n}a_i s^{b_i}$ for $s \in [0, \delta)$.} for $i=1,\ldots,N$, $j \neq i$ such that the following conditions are satisfied:
\begin{enumerate}[(C1)]
\item if $\gamma_{ij} =0$, then $\hat{\gamma}_{ij}=0$, and if $\gamma_{ij} \in \mathcal{K}_\infty$, then $\hat{\gamma}_{ij} (s) > \gamma_{ij} (s)$ for all $s > 0$ and
\begin{subequations}
\begin{align}
&0< D^- \hat{\gamma}_{ij} (s) < \infty \label{D- hat gamma 1}\\
&0< D_- \hat{\gamma}_{ij} (s) < \infty \label{D- hat gamma 2}
\end{align}
\end{subequations}
for all finite $s>0$\footnote{Recall that for a real-valued function $f:(a,b)\to\mathbb{R}$, the upper right Dini derivative, upper left Dini derivative and lower left Dini derivative at
$t\in(a,b)$ are defined by
$D^{+}f(t)=\limsup_{h\to0^{+}}\Delta f(t,h)=\lim_{\delta\to0^{+}}\sup_{0<h\le\delta}\Delta f(t,h)$, $D^{-}f(t)=\limsup_{h\to0^{-}}\Delta f(t,h)=\lim_{\delta\to0^{-}}\sup_{\delta\le h<0}\Delta f(t,h)$, and $D_{-}f(t)=\liminf_{h\to0^{-}}\Delta f(t,h)=\lim_{\delta\to0^{-}}\inf_{\delta\le h<0}\Delta f(t,h)$, respectively, with $\Delta f(t,h)=(f(t+h)-f(t))/h$.};
\item the cyclic-small-gain condition
\begin{align}
\hat{\gamma}_{i_1 i_2} \circ \hat{\gamma}_{i_2 i_3} \circ \cdots \circ \hat{\gamma}_{i_r i_1} < \id \label{smallgain}
\end{align}
with $1 \le i_j \le N$ for $j=1,\ldots,r$, and $i_j \neq i_{j'}$ if $j \neq j'$, holds for $r=2,\ldots,N$.
\end{enumerate}
Moreover, with the satisfaction of the conditions above, there exist $\sigma_0 \in \mathcal{K}_\infty^e$ and $\breve{\rho} \in \mathcal{P}^e \mathcal{D}$ such that
\begin{align}
\breve{V} (x) = \sigma_0 (\max\{ Q (V_v (x)) \}) \label{bar V x}
\end{align}
with
\begin{subequations}
\begin{align}
V_v (x) &= [V_1 (x_1), \ldots, V_N (x_N)]^T \\
Q(\mathbf{s}) &= \operatorname{MAX} \{ \mathbf{s}, \Gamma(\mathbf{s}), \Gamma^2(\mathbf{s}), \ldots, \Gamma^{N-1}(\mathbf{s}) \} \label{define Q} \\
\Gamma(\mathbf{s})&=[\max_{j\neq 1}\{\hat{\gamma}_{1j}(s_j)\},\ldots,\max_{j\neq N}\{\hat{\gamma}_{Nj}(s_j)\}]^T  \label{define Gamma}
\end{align}
\end{subequations}
for $\mathbf{s}=[s_1,\ldots,s_N]^T\in\mathbb{R}_+^N$ is an FTISS-Lyapunov function, in the sense that, for any measurable and locally essentially bounded $d_i$ with $i=1,\ldots,N$, along the trajectories of system \eqref{plant},
\begin{align}
\breve{V} (x (t)) \ge \breve{w} (t) \Rightarrow D^+ \breve{V} (x (t)) \le - \breve{\rho} (\breve{V} (x (t))) \label{bar V dot}
\end{align}
holds for all $t \ge 0$, where 
\begin{align}
\breve{w} (t) = \sigma_0 (\max \{ Q (w_v (t)) \}) \label{define bar d}
\end{align}
with $w_v (t) = [\chi_1 (|w_1 (t)|), \ldots, \chi_N (|w_N (t)|)]^T$.
\end{thm}

When the interconnected system is composed of two subsystems, we have the following corollary as a special case of Theorem \ref{theorem_finitetime}.
\begin{corollary} \label{corollary two subsystem}
Consider the system \eqref{plant} with $N=2$. Assume that each $x_i$-subsystem ($i=1,2$) of system \eqref{plant} admits a continuous function $V_i:\mathbb{R}^{n_i}\rightarrow\mathbb{R}_+$ satisfying \eqref{assumption Vi unbounded} and \eqref{assumption dot V}. The system \eqref{plant} is FTISS with $x$ as the state and $w_1, w_2$ as the inputs, if there exist $\hat{\gamma}_{12}, \hat{\gamma}_{21} \in \mathcal{K}_\infty^e \cup \{ 0 \}$ satisfying condition (C1) in Theorem \ref{theorem_finitetime} and the small-gain condition
\begin{align}
\hat{\gamma}_{12} \circ \hat{\gamma}_{21} < \id.
\end{align}
Moreover, with the satisfaction of the small-gain condition above, there exist $\sigma_0 \in \mathcal{K}_\infty^e$ and $\breve{\rho} \in \mathcal{P}^e \mathcal{D}$ such that 
\begin{align}
\breve{V} (x) = \max\{ \sigma_0(V_1 (x_1)),  \sigma_0 \circ \hat{\gamma}_{12} (V_2 (x_2)) \} 
\end{align}
is an FTISS-Lyapunov function, in the sense that, for any measurable and locally essentially bounded $w_1, w_2$, along the trajectories of system \eqref{plant}, property \eqref{bar V dot} holds for all $t \ge 0$ with
\begin{align}
\breve{d} (t) =\max \{ \sigma_0 \circ \chi_1 (|w_1 (t)|), \sigma_0 \circ \hat{\gamma}_{12} \circ \chi_2 (|w_2 (t)|), 
\sigma_0 \circ \chi_2 (|w_2 (t)|), \sigma_0 \circ \hat{\gamma}_{21} \circ \chi_1 (|w_1 (t)|) \}.
\end{align}
\end{corollary}

If $V_i (x_i)$ for $i=1,\ldots,N$ are continuously differentiable with respect to $x_i$, then conditions \eqref{assumption Vi unbounded} and \eqref{assumption dot V} can be replaced.
Specifically, consider the system \eqref{plant}. For each $i=1,\ldots,N$, assume that there exists a continuously differentiable $V_i:\mathbb{R}^{n_i}\rightarrow\mathbb{R}_+$ satisfying the following conditions:
\begin{itemize}
\item there exist some $\underline{\alpha}_i,\overline{\alpha}_i\in\mathcal{K}_{\infty}$ such that the condition \eqref{assumption Vi unbounded} is satisfied;
\item there exist $\gamma_{ij}\in\mathcal{K}_{\infty} \cup \{ 0 \}$ for $j\neq i$, $\chi_i\in\mathcal{K}_{\infty} \cup \{ 0 \}$ and $\rho_i\in\mathcal{P}^e \mathcal{D}$ such that
\begin{align}
V_i(x_i)\geq\max_{j\neq i}\{\gamma_{ij}(V_j(x_j)),\chi_i(|w_i|)\}
\Rightarrow \nabla V_i(x_i) f_i(x_1,\ldots,x_N,w_i) \leq-\rho_i(V_i(x_i)) \label{assumption dot V.add}
\end{align}
holds for all $x \in \mathbb{R}^{\sum_{i=1}^{N}n_i}$ and $w_i \in \mathbb{R}^{m_i}$.
\end{itemize}

Then, we have the following corollary of Theorem \ref{theorem_finitetime}.
\begin{corollary} \label{corollary C1}
Assume that each $x_i$-subsystem ($i=1,\ldots,N$) of system \eqref{plant} admits a continuous function $V_i:\mathbb{R}^{n_i}\rightarrow\mathbb{R}_+$ satisfying \eqref{assumption Vi unbounded} and \eqref{assumption dot V}. The system \eqref{plant} is FTISS with $x$ as the state and $d_i$ for $i= 1, \ldots,N $ as the inputs, if there exist $\hat{\gamma}_{ij} \in \mathcal{K}_\infty^e \cup \{ 0 \}$ for $i=1,\ldots,N$, $j \neq i$ which are continuously differentiable on $(0,\infty)$ satisfying the cyclic-small-gain condition \eqref{smallgain} and the following condition:
\begin{enumerate}[(C1\textquotesingle)]
\item if $\gamma_{ij}=0$, then $\hat{\gamma}_{ij} =0$, and if $\gamma_{ij} \in \mathcal{K}_\infty$, then $\hat{\gamma}_{ij} (s) > \gamma_{ij} (s)$ for all $s > 0$.
\end{enumerate}
Moreover, with the above conditions satisfied, there exist certain $\sigma_0 \in \mathcal{K}_\infty^e$ which is continuously differentiable on $(0,\infty)$ and $\breve{\rho} \in \mathcal{P}^e \mathcal{D}$ such that $\breve{V} (x)$ defined in \eqref{bar V x} is an FTISS-Lyapunov function satisfying
\begin{align}
\breve{V} (x) \ge \breve{w} \Rightarrow \nabla \breve{V} (x) f(x,w) \le - \breve{\rho} (\breve{V} (x)) \label{corollary condition dot bar V x}
\end{align}
for almost all $x \in \mathbb{R}^{\sum_{i=1}^{N}n_i}$ and $w_i \in \mathbb{R}^{m_i}$, where
\begin{subequations}
\begin{align}
\breve{w} &= \sigma_0 (\max \{ Q (w_v) \}) \\
f(x,w) &= [f_1^T(x, w_1), \ldots, f_N^T(x, w_N)]^T
\end{align}
\end{subequations}
with $w_v = [\chi_1 (|w_1|), \ldots, \chi_N (|w_N|)]^T$ and $w=[w_1^T, \ldots, w_N^T]^T$.
\end{corollary}

\section{Application 1: Event-Triggered Control}
The integration of nonlinear small-gain methods with control design under information constraints has emerged as an important theme in modern control theory, motivated by the practical demands of networked and embedded systems, where communication, computation, and sensing resources are inherently limited. Such limitations require control strategies that explicitly account for constraints on data transmission rates, quantization precision, and sampling frequency while preserving closed-loop stability and performance guarantees. This section uses event-triggered control as a representative application to illustrate how nonlinear small-gain methods can address the challenges arising from the interplay between nonlinear uncertain dynamics and information constraints.

\subsection{Event Trigger and Self Trigger}
\label{subsection.event-based.smallgain}

We consider an event-triggered control system as an interconnection of the controlled system and the event trigger. With the small-gain methods, event-triggering mechanisms can be designed to avoid infinitely fast sampling, and at the same time, to achieve asymptotic stabilization. The forward completeness issue with event-triggered control can also be addressed systematically by using ISS small-gain arguments.

\begin{figure}[htbp]
\centering
\includegraphics[width=0.8\linewidth,keepaspectratio]{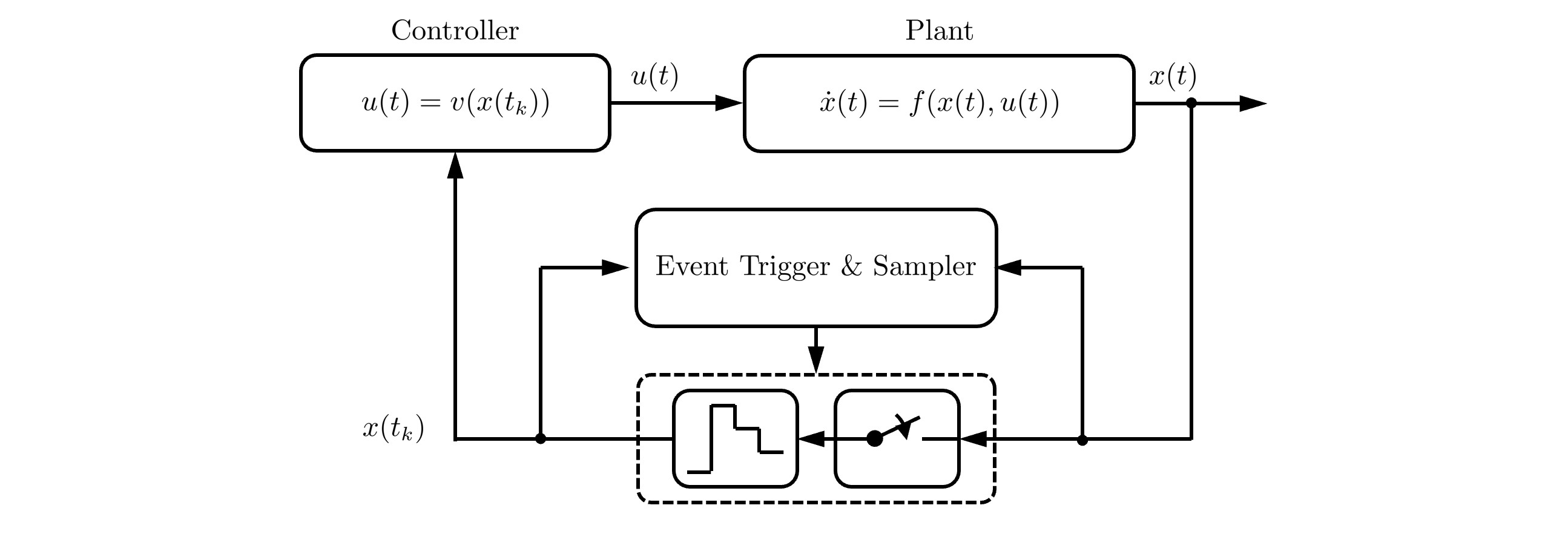}
\caption{A typical event-triggered control system.}
\label{measurement.figure.eventrobustcontrol0}
\end{figure}

An event-triggered state-feedback control system is generally described by
\begin{subequations}
\label{event.plant0}
\begin{align}
\dot{x}(t) &= f(x(t), u(t)) \label{event.plant}\\
u(t) &= v(x(t_k)), \quad t \in [t_k, t_{k+1}), \; k \in \mathcal{S} \subseteq \mathbb{Z}_+ \label{event.control}
\end{align}
\end{subequations}
where $x \in \mathbb{R}^n$ is the state, $u \in \mathbb{R}^m$ is the control input, $f: \mathbb{R}^n \times \mathbb{R}^m \to \mathbb{R}^n$ is a locally Lipschitz function representing system dynamics, $v: \mathbb{R}^n \to \mathbb{R}^m$ is a locally Lipschitz function representing the control law, and $\{t_k\}_{k\in\mathcal{S}}$ is the sequence of sampling time instants determined online based on the measurement of the real-time system state. It is assumed that $f(0, v(0)) = 0$. Figure \ref{measurement.figure.eventrobustcontrol0} shows the diagram of the event-triggered control system.

Suppose that $x(t)$ is right maximally defined for all $t \in [0, T_{\max})$ with $0 < T_{\max} \leq \infty$. With respect to the possible finite-time accumulation of $t_k$ and finite escape of $x(t)$, we consider three cases:
\begin{itemize}
\item Case 1: $\mathcal{S} = \mathbb{Z}_+$ and $\lim_{k\to\infty} t_k < \infty$, which means Zeno behavior \cite{GST12book}.
\item Case 2: $\mathcal{S} = \mathbb{Z}_+$ and $\lim_{k\to\infty} t_k = \infty$. In this case, $x(t)$ is defined on $[0, \infty)$.
\item Case 3: $\mathcal{S}$ is a finite set $\{0,\ldots,k^*\}$ with $k^* \in \mathbb{Z}_+$, i.e., there is a finite number of sampling time instants. In this case, $t_{k^*} < T_{\max}$ and we set $t_{k^*+1} = T_{\max}$ for convenience of discussions.
\end{itemize}
It should be noted that, in any case, $x(t)$ is defined for all $t \in \bigcup_{k\in\mathcal{S}}[t_k, t_{k+1})$. With an appropriate event trigger design, we will show that $\inf_{k\in\mathcal{S}}\{t_{k+1} - t_k\} > 0$, which means that Case 1 is impossible. Also, by means of small-gain arguments, we can prove $T_{\max} = \infty$ for Case 3.

Define
\begin{align}
w(t) = x(t_k) - x(t), \quad t \in [t_k, t_{k+1}), \; k \in \mathcal{S} \label{event.samplingerror}
\end{align}
as the sampling error, and rewrite
\begin{align}
u(t) = v(x(t) + w(t)). \label{event.measurementfeedback}
\end{align}
Substituting \eqref{event.control} into \eqref{event.plant} yields
\begin{align}
\dot{x}(t) = f(x(t), v(x(t_k))) =: \bar{f}(x(t), x(t_k)). \label{event.closedloop1}
\end{align}
Then, by using \eqref{event.measurementfeedback}, we have
\begin{align}
\dot{x}(t) = \bar{f}(x(t), x(t) + w(t)). \label{event.closedloop2}
\end{align}

\begin{figure}[htbp]
\centering
\includegraphics[width=0.8\linewidth,keepaspectratio]{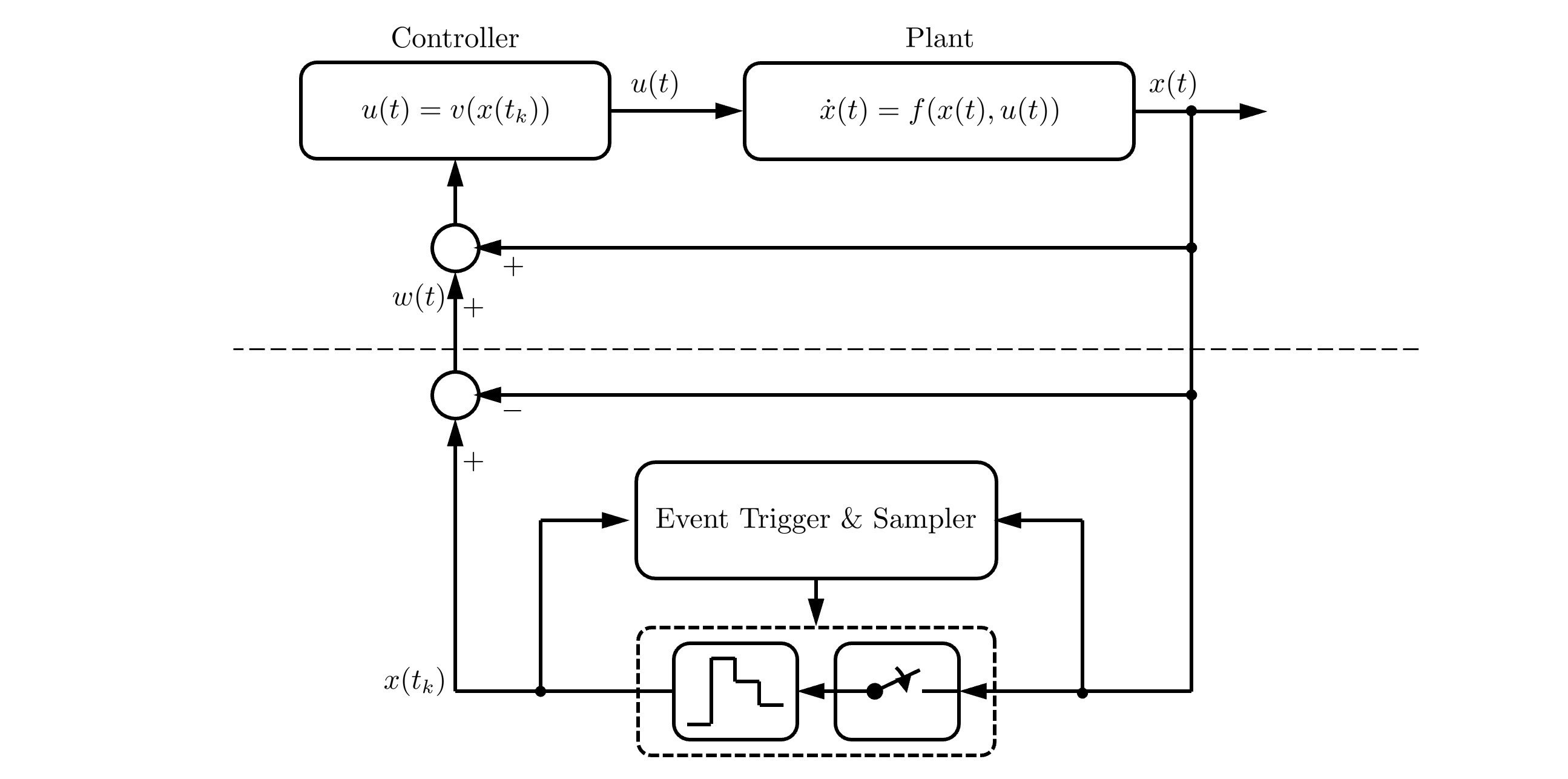}
\caption{Connections between event-triggered and measurement-feedback control.}
\label{measurement.figure.figure11}
\end{figure}

If $w(t)$ is not adjustable, then the event-triggered control problem reduces to a measurement-feedback control problem. 
The basic idea of event-triggered control is to adjust $w(t)$ online through an appropriate data-sampling strategy so as to ensure, whenever possible, the asymptotic convergence of $x(t)$. From this perspective, the structure of the resulting closed-loop system can be represented by the block diagram shown in Figure \ref{measurement.figure.figure11}.

By exploiting the interconnection structure, a nonlinear small-gain approach to event-triggered control of nonlinear systems can be developed. To this end, suppose that system \eqref{event.closedloop2} is ISS with $w$ as the input; that is, there exist $\beta \in \mathcal{KL}$ and $\gamma \in \mathcal{K}$ such that, for any initial state $x(0)$ and any measurable and locally essentially bounded $w$, it holds that
\begin{align}
|x(t)| \leq \max\{\beta(|x(0)|, t), \gamma(\|w\|_\infty)\} \label{event.ISS}
\end{align}
for all $t \geq 0$.

By using the ISS small-gain theorem, under condition \eqref{event.ISS}, if the event trigger is designed such that $|w(t)| \leq \rho(|x(t)|)$ for all $t \geq 0$ with $\rho \in \mathcal{K}$ satisfying
\begin{align}
\rho \circ \gamma < \id, \label{event.smallgain}
\end{align}
then $x(t)$ asymptotically converges to the origin. Based on this idea, the event trigger considered in this section is defined as follows: if $x(t_k) \neq 0$, then
\begin{align}
t_{k+1} = \inf\left\{t > t_k: \rho(|x(t)|) - |x(t) - x(t_k)| = 0\right\}. \label{event.eventtrigger}
\end{align}
The data sampling event is not triggered if for some specific $k^* \in \mathbb{Z}_+$, $x(t_{k^*}) = 0$ or $\{t > t_{k^*}: \rho(|x(t)|) - |x(t) - x(t_{k^*})| = 0\} = \emptyset$. Note that, under the assumption of $f(0, v(0)) = 0$, if $x(t_{k^*}) = 0$, then $u(t) = v(x(t_{k^*})) = 0$ keeps the system state at the origin for all $t \in [t_{k^*}, \infty)$.

With the event trigger \eqref{event.eventtrigger}, given $t_k$ and $x(t_k) \neq 0$, $t_{k+1}$ is the first time instant after $t_k$ such that $\rho(|x(t_{k+1})|) - |x(t_{k+1}) - x(t_k)| = 0$. 
As a consequence, $\rho(|x(t)|) - |x(t) - x(t_k)| > 0$ for all $t \in [t_k, t_{k+1})$, $k \in \mathcal{S}$. By the definition of $w(t)$ in \eqref{event.samplingerror}, we have
\begin{align}
|w(t)| \leq \rho(|x(t)|) \; ,\quad
\forall t \in \bigcup_{k\in\mathcal{S}}[t_k, t_{k+1}).
\label{event.perturbationbound}
\end{align}

Theorem \ref{event.theorem.Zenofree} presents a condition on the ISS gain $\gamma$ to find a $\rho$ for the event trigger \eqref{event.eventtrigger} such that infinitely fast sampling is avoided and the closed-loop event-triggered system is asymptotically stable at the origin.

\begin{thm}\label{event.theorem.Zenofree}
Consider the event-triggered control system \eqref{event.closedloop2} with locally Lipschitz $\bar{f}$ satisfying $\bar{f}(0,0) = 0$ and $w$ defined in \eqref{event.samplingerror}. If condition \eqref{event.ISS} is satisfied with a locally Lipschitz $\gamma$, then one can find a $\rho \in \mathcal{K}_\infty$ such that $\rho$ satisfies \eqref{event.smallgain} and $\rho^{-1}$ is locally Lipschitz. Moreover, with the sampling time instants triggered by \eqref{event.eventtrigger}, it can always be guaranteed that
\begin{align}
\inf_{k\in\mathcal{S}}\{t_{k+1} - t_k\} > 0 \label{event.positivity}
\end{align}
and, for any specific initial state $x(0)$, the system state $x(t)$ satisfies
\begin{align}
|x(t)| \leq \breve{\beta}(|x(0)|, t) \; ,\quad
\forall t \geq 0
\label{event.asymptotic}
\end{align}
where $\breve{\beta} \in \mathcal{KL}$.
\end{thm}

The original proof of Theorem \ref{event.theorem.Zenofree} can be found in \cite{LJ13eventtrigger}.

Also, the small-gain approach naturally leads to a self-triggered sampling strategy. Specifically, we may consider the sampling time instants to be generated by 
\begin{align}
t_{k+1}=\frac{\bar{\rho}(|x(t_k)|)}{\bar{L}(|x(t_k)|)}+t_k,\text{~for~}k,k+1\in \mathbb{S}\subset \mathbb{Z}_+, \label{event.self.triggered.t}
\end{align}
where $\bar{L}$ is a continuous and positive function satisfying
\begin{align}
|\bar{f}(x,v(x(t_k)))|\leq \bar{L}(|x(t_k)|)|x(t_k)|.
\end{align}
A key advantage of the self-triggered sampling mechanism is that it does not require continuous monitoring of the trajectory $x(t)$.

\begin{thm}
\label{event.theorem.self}
Consider the event-triggered control system \eqref{event.closedloop2} with locally Lipschitz $\bar{f}$ satisfying $\bar{f}(0,0) = 0$ and $w$ defined in \eqref{event.samplingerror}. If condition \eqref{event.ISS} is satisfied with a locally Lipschitz $\gamma$, then one can find continuous and positive functions $\bar{\rho},\bar{L}:\mathbb{R}_+\rightarrow \mathbb{R}_+\backslash\{0\}$ such that with the self-triggered sampling strategy \eqref{event.self.triggered.t}, the system state satisfies \eqref{event.asymptotic} for all $t\geq 0$.
\end{thm}

\subsection{Event-Triggered Controller Design for Cascade Systems}
\label{section.ETC.control.design}

In Section \ref{subsection.event-based.smallgain}, it is assumed that system \eqref{event.plant0} has already been rendered input-to-state stable with an appropriately designed feedback law $v$. In general, however, designing an input-to-state stabilizing controller for a nonlinear uncertain system is nontrivial. Using event-triggered control as a representative example, we illustrate how nonlinear small-gain arguments can be employed to construct robustly stabilizing controllers for nonlinear uncertain plants with suitable structural properties.

Consider a class of strict-feedback nonlinear systems
\begin{subequations}
\label{plant00}
\begin{align}
\dot{x}_i&=x_{i+1}+f_i(\bar{x}_i,d),~~~i=1,\ldots,n-1\label{plant1}\\
\dot{x}_n&=u+f_n(\bar{x}_n,d)\label{plant2}
\end{align}
\end{subequations}
where $[x_1,\ldots,x_n]^T=:x$ is the state, $u\in\mathbb{R}$ is the control input, $f_i$'s for $i=1,\ldots,n$ are uncertain locally Lipschitz functions, $d\in\mathbb{R}^{n_d}$ is the external disturbance, and $\bar{x}_i:=[x_1,\ldots,x_i]^T$. It is assumed that $d$ is piece-wise continuous and bounded on the time-line. Note that systems in the form of \eqref{plant00} have been widely studied in the literature of nonlinear control 
\cite{Krstic-Kokotovic-Kanellakopoulos-Book-1995,book-Isidori-1999,Liu-Jiang-Hillbook2014}.
In this subsection, we propose a nontrivial modification of the conventional design for the implementation of event-based control.

For each $i=1,\ldots,n$, assume that there exists a positive definite $\psi_{f_i}$ being Lipschitz on compact sets such that for all $(\bar{x}_i,d)$,
\begin{align}
|f_i(\bar{x}_i,d)|\leq\psi_{f_i}(|[\bar{x}_i^T,d^T]^T|).\label{Kbound}
\end{align}

For a locally Lipschitz function $f_i$ satisfying $f_i(0,0)=0$, there always exists a positive definite $\psi_{f_i}$, Lipschitz on compact sets, such that \eqref{Kbound} holds. In particular, $\psi_{f_i}$ can be chosen such that $\psi_{f_i}(s)=\max_{|[\bar{x}_i^T,d^T]^T|\leq s}|f_i(\bar{x}_i,d)|$ for $s\in\mathbb{R}_+$.
The control task is to find an event-triggered controller of the following form that solves the stabilization problem for system \eqref{plant00}:
\begin{align}
u(t)=\kappa(x(t_k)),~t\in[t_k,t_{k+1}),~k\in\mathbb{S}.
\end{align}


The basic idea of the design is to transform the closed-loop system into a large-scale system composed of $n$ ISS subsystems and then invoke the cyclic small-gain theorem introduced in Section \ref{section.cyclic} to establish ISS of the overall closed-loop system. In this procedure, the sampling error is carefully accounted for so that the resulting ISS gains are Lipschitz on compact sets. Specifically, we first propose a basic control-law structure that transforms the closed-loop system into a network of ISS subsystems. We then refine the corresponding ISS gains to establish ISS of the closed-loop system while ensuring that the ISS gain condition is satisfied, thereby ruling out infinitely fast sampling in the event-triggered control implementation.

For the nonlinear systems in the form of \eqref{plant00}, if there is no sampling error, one may design a control law in the form of
\begin{subequations}
\begin{align}
\breve{p}_1^*&=\breve{\kappa}_1(x_1)\label{oldcontrollaw1}\\
\breve{p}_i^*&=\breve{\kappa}_i(x_i-\breve{p}_{i-1}^*),~~~i=2,\ldots,n-1\label{oldcontrollaw2}\\
u&=\breve{\kappa}_n(x_n-\breve{p}_{n-1}^*)\label{oldcontrollaw3}
\end{align}
\end{subequations}
with appropriately chosen nonlinear functions $\breve{\kappa}_k$ for $k=1,\ldots,n$. Then, the achievement of the control objective can be guaranteed by checking the stability property of the closed-loop system with new state variables defined as
\begin{subequations}
\label{oldstatetransformation}
\begin{align}
e_1&=x_1\label{oldstatetransformation1}\\
e_i&=x_i-\breve{p}_{i-1}^*,~~~i=2,\ldots,n.\label{oldstatetransformation2}
\end{align}
\end{subequations}

In the presence of the sampling error, we propose a control law in the form of
\begin{subequations}
\label{controllaw00}
\begin{align}
p_1^*&=\kappa_1(x_1+w_1)\label{controllaw1}\\
p_i^*&=\kappa_i(x_i+w_i-p_{i-1}^*),~~~i=2,\ldots,n-1\label{controllaw2}\\
u&=\kappa_n(x_n+w_n-p_{n-1}^*).\label{controllaw3}
\end{align}
\end{subequations}
where the $\kappa_i$ are appropriately chosen functions. Clearly, the control law \eqref{controllaw00} uses the available $x_i+w_i$. Here, $w_i$ is the sampling error of $x_i$, and is defined by
\begin{align}
w_i(t)=x_i(t_k)-x_i(t),~t\in[t_k,t_{k+1}),~k\in\mathbb{S}.
\end{align}
For convenience of discussions, denote $w=[w_1,\ldots,w_n]^T$. In the design, we assume that for each $i=1,\ldots,n$, $w_i$ is piece-wise continuous and bounded, and denote $w_i^{\infty}=\|w_i\|_{\infty}$ for $i=1,\ldots,n$, $\bar{w}_i^{\infty}=[w_1^{\infty},\ldots,w_i^{\infty}]^T$ and $w^{\infty}=\bar{w}_n^{\infty}$.

Because of the discontinuity of $w$ caused by data sampling, the $e_2,\ldots,e_n$ defined by the state transformation \eqref{oldstatetransformation} are discontinuous. This leads to difficulties in stability analysis.
To solve this problem, we employ a modified state transformation by using set-valued maps to cover the influence of the sampling error. Define set-valued maps $S_i:\mathbb{R}^i\times\mathbb{R}^i\rightsquigarrow\mathbb{R}$ for $i=1,\ldots,n$ as
\begin{subequations}
\begin{align}
S_i(\bar{x}_i,\bar{w}_i^{\infty})=\{\kappa_i(x_i+a_iw_i^{\infty}-p_{i-1}):|a_i|\leq 1,p_{i-1}\in S_{i-1}(\bar{x}_{i-1},\bar{w}_{i-1}^{\infty})\},~i=1,\ldots,n.\label{Si}
\end{align}
\end{subequations}
By default, denote $S_{0}(\bar{x}_{0},\bar{w}_{0}^{\infty})=\{0\}$. It can be checked that $p_i^*\in S_i(\bar{x}_i,\bar{w}_i^{\infty})$ for $i=1,\ldots,n-1$ and $u\in S_n(\bar{x}_n,\bar{w}_n^{\infty})$.

The new state variables are defined as
\begin{align}
e_i&=\vec{d}(x_i,S_{i-1}(\bar{x}_{i-1},\bar{w}_{i-1}^{\infty})),~~~i=1,\ldots,n,\label{transform2}
\end{align}
where, for each $i=1,\ldots,n$, $S_i:\mathbb{R}^i\times\mathbb{R}^i\leadsto\mathbb{R}$ is an appropriately designed set-valued map to cover the influence of the sampling error, and
\begin{align}
\vec{d}(z,\Omega):=z-\underset{z'\in\Omega}{\arg\min}\{|z-z'|\}
\end{align}
for any $z\in\mathbb{R}$ and any compact $\Omega\subset\mathbb{R}$. 
In the following procedure, we verify the validity of the control law \eqref{controllaw1}--\eqref{controllaw3} by showing that the closed-loop system with state $e=[e_1,\ldots,e_n]^T$ and input $w$ is ISS.

Denote $e_{n+1}=0$, $\bar{e}_i=[e_1,\ldots,e_i]^T$ for $i=1,\ldots,n+1$, $e=\bar{e}_n$ and $d^{\infty}=\|d\|_{\infty}$. Lemma \ref{lemma.ISSsubsystems} shows that, with the set-valued map design, each $e_i$-subsystem for $i=1,\ldots,n$ can be represented by a differential inclusion and can be rendered ISS with $V_i(e_i)=|e_i|$ as an ISS-Lyapunov function by appropriately choosing $\kappa_i$.

\begin{lemma}\label{lemma.ISSsubsystems}
Consider the nonlinear system \eqref{plant00} satisfying \eqref{Kbound}. With the transformation \eqref{transform2} and the control law \eqref{controllaw00}, by choosing $\kappa_i:\mathbb{R}\rightarrow\mathbb{R}$ for $i=1,\ldots,n$ to be continuously differentiable, odd and strictly decreasing, when $e_i\neq 0$, each $e_i$-subsystem can be represented by a differential inclusion as
\begin{align}
\dot{e}_i&= x_{i+1}-e_{i+1}+\phi_i(\bar{x}_i,\bar{e}_{i+1},d),\nonumber\\
&=:F_i(\bar{x}_{i+1},\bar{e}_{i+1},d)\label{ei.DI}
\end{align}
where $\phi_i(\bar{x}_i,\bar{w}_i^{\infty},\bar{e}_{i+1},d)=e_{i+1}+f_i(\bar{x}_i,d)-\big((0.5+0.5\mathrm{sgn}(e_i))\partial\max S_{i-1}+(0.5-0.5\mathrm{sgn}(e_i))\partial\min S_{i-1}\big)\dot{\bar{x}}_{i-1}$ and $x_{i+1}-e_{i+1}\in S_i(\bar{x}_i,\bar{w}_i^{\infty})$.
Moreover, with specific $\kappa_1,\ldots,\kappa_{i-1}$, for any $\gamma_{e_i}^{e_k},\gamma_{e_i}^{w_k}\in\mathcal{K}_{\infty}$ ($k=1,\ldots,i-1$) with their inverse functions being Lipschitz on compact sets, any $\gamma_{e_i}^{e_{i+1}},\gamma_{e_i}^d\in\mathcal{K}_{\infty}$ with their inverse functions being Lipschitz on compact sets, and any constant $0<c_i<1$, one can find a $\kappa_i$ such that the $e_i$-subsystem is ISS with $V_i(e_i)=|e_i|$ as an ISS-Lyapunov function satisfying
\begin{align}
V_i(e_i)\geq\max_{k=1,\ldots,i-1}\left\{\begin{array}{l}
\gamma_{e_i}^{e_k}(V_k(e_k)),\gamma_{e_i}^{e_{i+1}}(V_{i+1}(e_{i+1})),\\
\gamma_{e_i}^{w_k}(w_k^{\infty}),\gamma_{e_i}^{w_i}(w_i^{\infty}),\gamma_{e_i}^d(d^{\infty})
\end{array}\right\}
\Rightarrow\nabla V_i(e_i)F_i\leq-\ell_i(V_i(e_i))~~~\text{a.e.}\label{ei.ISS}
\end{align}
where $\gamma_{e_i}^{w_i}(s)=s/c_i$ for $s\in\mathbb{R}_+$.
\end{lemma}

The proof of Lemma \ref{lemma.ISSsubsystems} can be found in \cite{liu2020robust}.

\begin{figure}[htbp]
\centering
\includegraphics[width=0.8\linewidth,keepaspectratio]{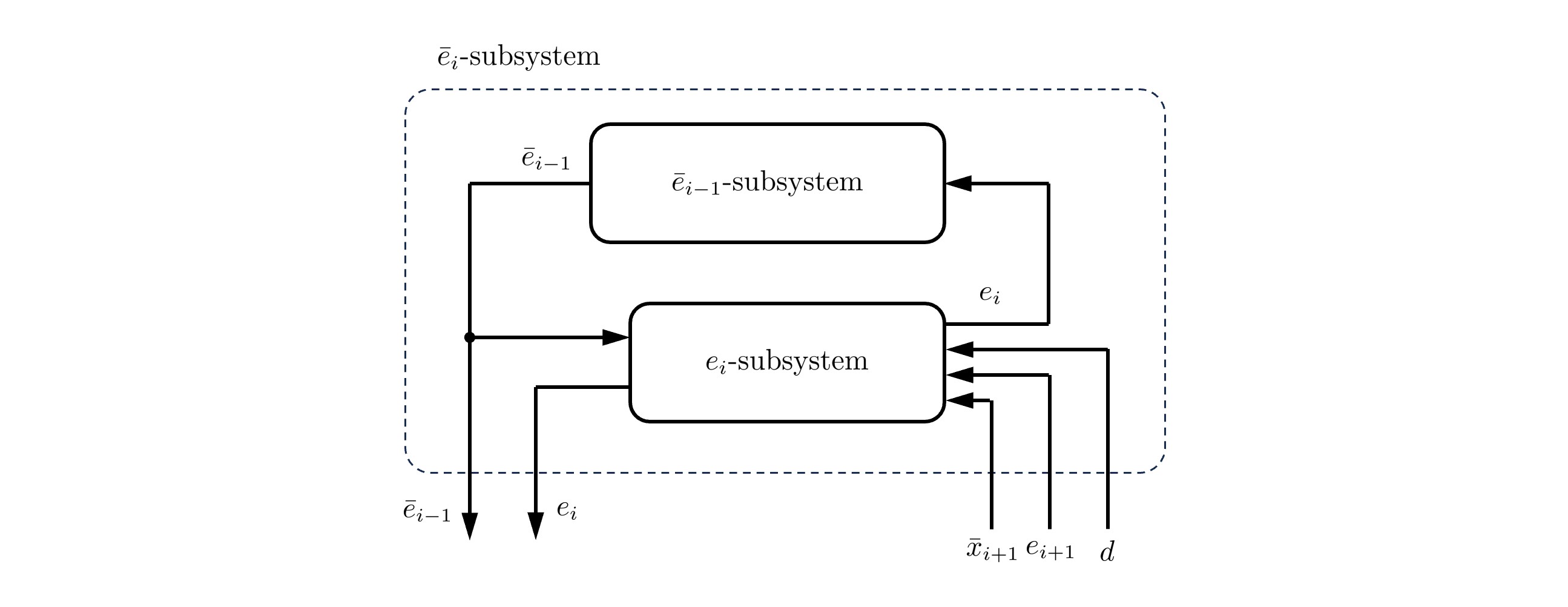}
\caption{A network of ISS $e_i$-subsystems.}
\label{figure.figure12}
\end{figure}

With Lemma \ref{lemma.ISSsubsystems}, we have transformed the system \eqref{plant00} into a network of ISS $e_i$-subsystems (see Figure \ref{figure.figure12}). 
In particular, for each $i=2,\ldots,n$, with $\kappa_1,\ldots,\kappa_{i-1}$ designed, one can design $\kappa_i$ such that the following conditions are satisfied at the same time:
\begin{itemize}
\item[(a)] $~$the interconnection ISS gains $\gamma_{e_i}^{e_k}\in\mathcal{K}_{\infty}$ for $1\leq k\leq i-1$ satisfy the cyclic-small-gain condition in Section \ref{section.cyclic}:
\begin{align}
\begin{array}{r}\gamma_{e_1}^{e_2}\circ\gamma_{e_2}^{e_3}\circ\gamma_{e_3}^{e_4}\circ\cdots\circ\gamma_{e_{i-1}}^{e_i}\circ\gamma_{e_i}^{e_1}<\id,\\
\gamma_{e_2}^{e_3}\circ\gamma_{e_3}^{e_4}\circ\cdots\circ\gamma_{e_{i-1}}^{e_i}\circ\gamma_{e_i}^{e_2}<\id,\\
\vdots~~~~\\
\gamma_{e_{i-1}}^{e_i}\circ\gamma_{e_i}^{e_{i-1}}<\id,
\end{array}\label{cyclic-small-gain}
\end{align}
\item[(b)]  $~$for each $i=1,\ldots,n-1$, $\gamma_{e_i}^{e_{i+1}}$ is Lipschitz on compact sets, and
\item[(c)]  $~$for each $i=1,\ldots,n$, $\gamma_{e_i}^{w_1},\ldots,\gamma_{e_i}^{w_i}$ are Lipschitz on compact sets.
\end{itemize}
The $e$-system is ISS provided that condition \eqref{cyclic-small-gain} is satisfied. Conditions (b) and (c), on the other hand, are required to meet the implementation requirements of event-triggered control, as established in the proof of Theorem \ref{theorem.eventtriggeredcontrol}.

\begin{thm}\label{theorem.eventtriggeredcontrol}
Consider the nonlinear uncertain system \eqref{plant00} satisfying \eqref{Kbound}. By choosing $\kappa_1,\ldots,\kappa_n$ according to Lemma \ref{lemma.ISSsubsystems} such that the ISS gains satisfy conditions (a), (b) and (c), one can design a control law in the form of \eqref{controllaw00} to make the closed-loop system ISS. Specifically, there exist $\beta\in\mathcal{KL}$ and $\gamma,\gamma^d\in\mathcal{K}$ such that for any initial state $x(0)$ and any piece-wise continuous and bounded $w$ and $d$,
\begin{align}
|x(t)|\leq\max\{\beta(|x(0)|,t),\gamma(w^{\infty}),\gamma^d(d^{\infty})\}\label{xISS}
\end{align}
holds for all $t\geq 0$. Moreover, $\gamma$ can be designed to be Lipschitz on compact sets.
\end{thm}

%
The main result of this section can be summarized as follows.

Consider the nonlinear uncertain system \eqref{plant00} satisfying \eqref{Kbound}. Then, an event-triggered controller of the form \eqref{controllaw00} can be designed together with the event-triggering mechanism
\begin{align}
t_{k+1}=\inf\{t>t_k:|x(t)-x(t_k)|\geq \max\{\rho(|x(t)|),\epsilon\}\},\label{measurement.event.eventtrigger2d0}
\end{align}
where $\rho$ is a class $\mathcal{K}_{\infty}$ function satisfying $\rho\circ \gamma<\id$ and $\epsilon>0$ is a constant such that, for any specific initial state $x(0)$, the resulting system state satisfies 
\begin{align}
|x(t)|\leq\max\left\{\breve{\beta}(|x(0)|,t),\breve{\gamma}(\epsilon),\breve{\gamma}^d(\|d\|_{\infty})\right\}
\; , \quad \forall t\geq 0
\label{measurement.event.closedloopdISS}
\end{align}
where $\breve{\beta}\in\mathcal{KL}$ and $\breve{\gamma},\breve{\gamma}^d\in\mathcal{K}$. Moreover, the resulting inter-sampling intervals are uniformly lower bounded by a positive constant, thereby excluding infinitely fast sampling.

Over the past decade, small-gain-based event-triggered control design methods have been extended to systems with state quantization \cite{Liu-Jiang-TAC-2019}, time delays \cite{Zhang-Liu-Jiang-TAC-2021a}, and nonholonomic constraints \cite{Zhang-Liu-Jiang-TAC-2021b,Zhang-Liu-Jiang-TAC-2023}.

\section{Application 2: Distributed Feedback Optimization}
\label{section.distributed.Feedback_Optimization}


Distributed feedback optimization has received increasing attention in the networked control and optimization communities. In this framework, autonomous agents are driven toward an optimal steady-state operation corresponding to the solution of a global optimization problem by using local state feedback, real-time evaluations of their local objective-function gradients, and information exchanged with neighboring agents \cite{Tang-Deng-Hong2019Cyber,Liu-Qin-Hong-Jiang22}. In contrast to conventional distributed optimization \cite{Nedic-Ozdaglar09,Wang-Elia10,Nedic-Olshevsky-Rabbat18,Yang-Yi-Wu-Yuan-Wu-Zeng-Hong-Wang-Lin-Johansson19}, the physical dynamics of the agents remain part of the closed loop and may be higher-order, uncertain, or nonlinear. In contrast to centralized feedback optimization \cite{Jokic-Lazar-Bosch09,Hauswirth-Bolognani-Hug-Dorfler21,Bianchin-Cortes-Poveda-DallAnese22TCNS}, no individual agent is assumed to have access to the global objective function, the complete network state, or the gradient information of other agents.


Since the gradients of the local objective functions are evaluated in real time along the actual system trajectories, the optimization and control components are inherently interconnected. Specifically, the tracking errors of the multi-agent system perturb the optimization dynamics, while the reference signals generated by the optimization component, in turn, drive the tracking errors. As illustrated in \cite{Qin-Liu-Jiang22Adaptive}, neglecting this coupling between real-time optimization and real-time control can lead to instability of the overall optimization-based control system.
Consequently, purely data-driven optimization algorithms can be fragile when applied to real-time control engineering systems. Distributed feedback optimization seeks to address this issue by incorporating physical models into the closed loop and jointly considering real-time optimization, real-time control, and distributed communication.

Next, we illustrate the application of the small-gain theorem to distributed feedback optimization, largely following the framework developed in \cite{Liu-Qin-Hong-Jiang22}.

Consider a multi-agent system consisting of $N$ mobile agents indexed by $\mathcal{N}:=\{1,2,\ldots,N\}$. The dynamics of agent $i$ are described by
\begin{subequations}
\label{plant.general}
\begin{align}
\dot{x}_i&=f_i(x_i,u_i),\label{plant.general1}\\
y_i&=g_i(x_i),\label{plant.general2}
\end{align}
\end{subequations}
where $x_i\in\mathbb{R}^{n_{xi}}$, $u_i\in\mathbb{R}^{n_{ui}}$ and $y_i\in\mathbb{R}^{n_y}$ are the state, input and output, respectively. The functions $f_i:\mathbb{R}^{n_{xi}}\times\mathbb{R}^{n_{ui}}\to\mathbb{R}^{n_{xi}}$
and $g_i:\mathbb{R}^{n_{xi}}\to\mathbb{R}^{n_y}$ are locally Lipschitz.

For each $i\in\mathcal{N}$ and any specific $y_0^r\in\mathbb{R}^{n_y}$, suppose that there exist 
an integer $m_i$,
a continuously differentiable function $T_i:\mathbb{R}^{n_{x_i}}\times \mathbb{R}^{m_i}\times\mathbb{R}^{n_y}\rightarrow\mathbb{R}^{n_{x_i}+m_i}$ and a dynamic feedback controller
\begin{subequations}
\label{controllaw.general}
\begin{align}
\dot{\xi}_i&=f_{ci}(\xi_i,x_i,y_i^r),\label{controllaw.general1}\\
u_i&=g_{ci}(\xi_i,x_i,y_i^r),\label{controllaw.general2}
\end{align}
\end{subequations}
where $\xi_i\in\mathbb{R}^{m_i}$ is the internal state, $y_i^r$ is a reference signal to be designed latter, and $f_{ci}:\mathbb{R}^{m_i}\times\mathbb{R}^{n_{xi}}\times\mathbb{R}^{n_y}\rightarrow\mathbb{R}^{m_i}$ and $g_{ci}:\mathbb{R}^{m_i}\times\mathbb{R}^{n_{xi}}\times\mathbb{R}^{n_y}\rightarrow\mathbb{R}^{n_{ui}}$ are locally Lipschitz functions representing the dynamics and the output map of the control law, respectively, such that $T_i(\cdot,\cdot,r)$ is invertible for any specific $r$, and the controlled agent composed of \eqref{plant.general} and \eqref{controllaw.general} is ISS with $\dot{y}_i^r$ and $\bar{y}_i$ as the inputs and $X_i=T_i(x_i,\xi_i,y_i^r)$ as the state. In particular, there exists an ISS-Lyapunov function $V_i:\mathbb{R}^{n_{xi}+m_i}\rightarrow\mathbb{R}_+$ satisfying
\begin{subequations}
\label{assumption.positivedefiniteness}
\begin{align}
&\underline{\alpha}_i(|X_i|)\leq V_i(X_i)\leq\overline{\alpha}_i(|X_i|)\label{assumption.positivedefiniteness.X}\\
&V_i(X_i)\geq\max\left\{\gamma_{V_i}^{\dot{y}_i^r}(|\dot{y}_i^r|),\gamma_{V_i}^{\bar{y}_i}(|\bar{y}_i|)\right\}\Rightarrow\;\nabla V_i(X_i)F_i(X_i,\dot{y}_i^r,\bar{y}_i)\leq-\alpha_i(V_i(X_i))~~~\text{a.e.}\label{agentISS}
\end{align}
\end{subequations}
for all $X_i,\dot{y}_i^r,\bar{y}_i$, where $\underline{\alpha}_i,\overline{\alpha}_i,\gamma_{V_i}^{\dot{y}_i^r},\gamma_{V_i}^{\bar{y}_i}\in\mathcal{K}_{\infty}$, $F_i(X_i,\dot{y}_i^r,\bar{y}_i)$ represents the dynamics of the controlled agent $i$ with $X_i$ as the state, and $\alpha_i$ is a continuous and positive definite function. Moreover, there exists a $\gamma_{\tilde{y}_i}^{V_i}\in\mathcal{K}_{\infty}$ such that
\begin{align}
|\tilde{y}_i|\leq\gamma_{\tilde{y}_i}^{V_i}(V_i(X_i))\label{estimation.yitilde}
\end{align}
for all $\tilde{y}_i,X_i$. Properties \eqref{assumption.positivedefiniteness} characterize the reference-tracking capability of each controlled agent through a Lyapunov variant of differential input-to-state stability \cite{Angeli-Sontag-Wang03}. In particular, the derivative $\dot y_i^r$ and the offset $\bar y_i=y_i^r-y_*$ of the reference signal are treated as inputs, while the tracking error $\tilde y_i=y_i-y_i^r$ is estimated by \eqref{estimation.yitilde}.

The information exchange topology is described by a weighted digraph $\mathcal{G}=(\mathcal{N},\mathcal{E},\mathcal{A})$, where $\mathcal{N}$ is the node set, $\mathcal{E}\subseteq\mathcal{N}\times \mathcal{N}$ is the edge set with $(i,i)\notin\mathcal{E}$ for all $i\in\mathcal{N}$, and $\mathcal{A}=[a_{ij}]_{N\times N}$ is the weighted
adjacency matrix. We use the convention that $(j,i)\in\mathcal{E}$ means that agent $i$ can receive information from agent $j$. Accordingly, $a_{ij}>0$ if $(j,i)\in\mathcal{E}$ and $a_{ij}=0$ otherwise. The Laplacian matrix $L=[l_{ij}]_{N\times N}$ associated with $\mathcal{G}$ is defined by $l_{ii}=\sum_{j\neq i}a_{ij}$, $l_{ij}=-a_{ij}$, $j\neq i$, and hence $L\mathbf{1}_N=0$.

Assume the digraph $\mathcal{G}$ is quasi-strongly connected, i.e., there exists a node $c\in\mathcal{N}$ such that every node in $\mathcal{N}\setminus\{c\}$ is reachable from $c$ through a directed path. We also assume the digraph $\mathcal{G}$ is weight-balanced, that is, $\sum_{j\in\mathcal{N}}a_{ij}=\sum_{j\in\mathcal{N}}a_{ji}$, $\forall i\in\mathcal{N}$. For a weight-balanced digraph, $\mathbf{1}_N^T L=0$ and $L\mathbf{1}_N=0$.

Each agent $i$ is associated with a local objective function $c_i:\mathbb{R}^{n_y}\to\mathbb{R}$. The global optimization problem is
\begin{align}
\min_{r\in\mathbb{R}^{n_y}} \ c(r):=\sum_{i\in\mathcal{N}}c_i(r),
\label{objective.general}
\end{align}
where $r$ denotes the common steady-state output variable and $c:\mathbb{R}^{n_y}\to\mathbb{R}$ is the global objective function. For each $i\in\mathcal{N}$, assume that $c_i$ is continuously differentiable and $\omega$-strongly convex on $\mathbb{R}^{n_y}$ with $\omega>0$ and that $\nabla c_i$ is $\vartheta$-Lipschitz on $\mathbb{R}^{n_y}$ with
$\vartheta>0$. Then, $c$ has a unique global minimizer \cite{Vainberg61,Polyak63,Scoy-Freeman-Lynch18}. 

The objective is to design distributed controllers such that
\begin{align}
\lim_{t\to\infty}y_i(t)=y_*,\qquad i\in\mathcal{N},
\label{convergence}
\end{align}
where $y_*\in\mathbb{R}^{n_y}$ denotes the unique minimizer of \eqref{objective.general}. In the distributed setting, agent $i$ is allowed to use only local real-time information, in particular $\nabla c_i(y_i(t))$, and information received from its neighbors.

\subsection{Distributed Optimal Coordinator Design}

Based on the real-time gradient measurements $\nabla c_i(y_i)$, we design the following distributed optimal coordinator:
\begin{subequations}
\label{distributedreferencesignalgenerator}
\begin{align}
\dot{y}_i^r
&=-\nabla c_i(y_i)-\sum_{j\in\mathcal{N}}a_{ij}(q_i-q_j),\label{distributedreferencesignalgenerator1}\\
\dot{q}_i
&=\mu\sum_{j\in\mathcal{N}}a_{ji}(y_i^r-y_j^r),\label{distributedreferencesignalgenerator2}
\end{align}
\end{subequations}
for $i\in\mathcal{N}$, where $y_i^r\in\mathbb{R}^{n_y}$ is the reference signal generated for
agent $i$, $q_i\in\mathbb{R}^{n_y}$ is an auxiliary state, $a_{ij}$ are
the adjacency weights associated with the weighted digraph $\mathcal{G}$ and $\mu>0$ is a design parameter.

\begin{figure}[htbp]
\centering
\includegraphics[width=0.8\linewidth,keepaspectratio]{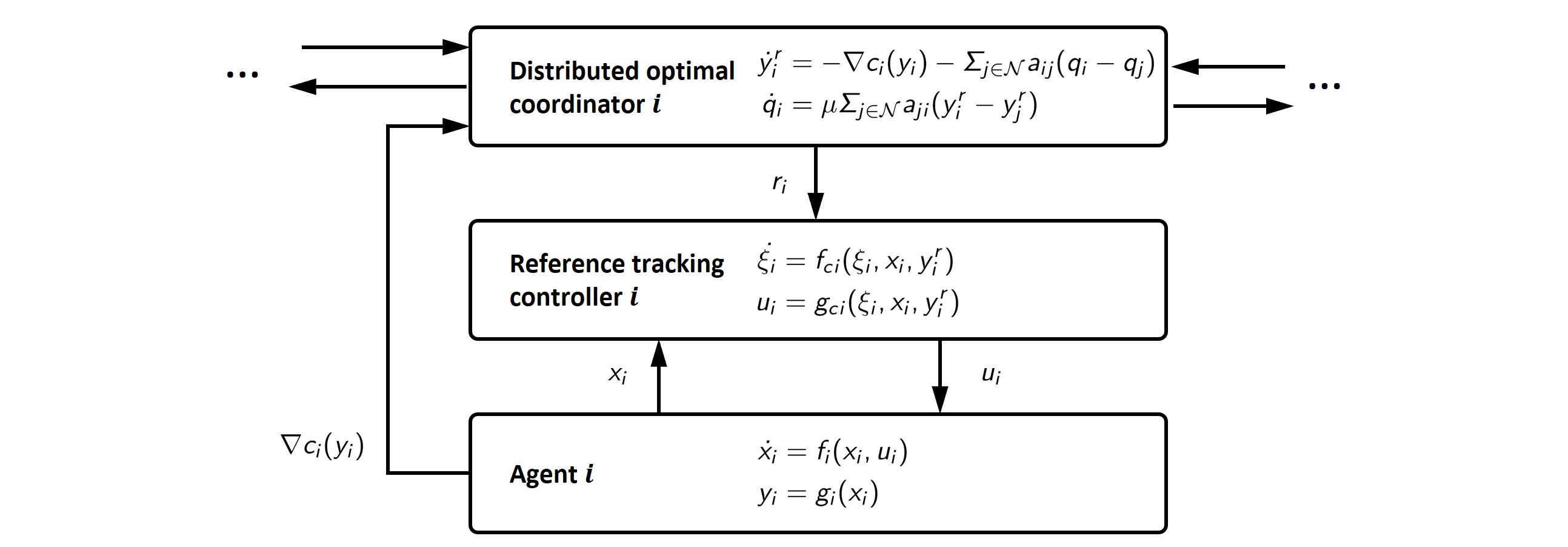}
\caption{The diagram of the closed-loop system under the designed distributed optimal coordinator.}
\label{figure.figure17}
\end{figure}

Define $y=[y_1^T,\ldots,y_N^T]^T$, $y^r=[y_1^{rT},\ldots,y_N^{rT}]^T$, $q=[q_1^T,\ldots,q_N^T]^T$, $\Delta_c(y)=
[\nabla c_1(y_1)^T,\ldots,\nabla c_N(y_N)^T]^T$, $\Delta_c(y^r)=[\nabla c_1(y_1^r)^T,\ldots,\nabla c_N(y_N^r)^T]^T$. Then, \eqref{distributedreferencesignalgenerator} can be written in the compact form
\begin{subequations}
\label{distributedreferencesignalgenerator'}
\begin{align}
\dot{y}^r&=-\Delta_c(y^r)-L_{\otimes}q+\big(\Delta_c(y^r)-\Delta_c(y)\big),\label{distributedreferencesignalgenerator1'}\\
\dot{q}&=\mu L_{\otimes}^T y^r,\label{distributedreferencesignalgenerator2'}
\end{align}
\end{subequations}
where $L_{\otimes}=L\otimes I_{n_y}$. The term $\Delta_c(y^r)-\Delta_c(y)$ captures the effect of the reference-tracking error $y-y^r$ on the optimization dynamics. Figure \ref{figure.figure17} shows the diagram of the closed-loop system under the designed distributed optimal coordinator.

Since $L$ is singular, the nominal system \eqref{distributedreferencesignalgenerator'} with $y\equiv y^r$ does not have a unique equilibrium in the $q$-coordinate. To remove this redundancy, choose $U_1\in\mathbb{R}^{N\times(N-1)}$ such that $U=[U_1,\mathbf{1}_N/\sqrt{N}]$ is unitary, and define $\hat{q}=(U_1^T\otimes I_{n_y})q$, $\bar{L}=LU_1$, $\bar{y}=y^r-y_0^r$, and $\bar{q}=\hat{q}-\hat{q}_0$, where $\bar{L}_{\otimes}=\bar{L}\otimes I_{n_y}$, $\bar{L}_{\otimes}\hat{q}_0=-\Delta_c(\mathbf{1}_N\otimes y_*)$, and $y_0^r=\mathbf{1}_N\otimes y_*$. Then, the reduced-order model is
\begin{subequations}
\label{distributedreferencesignalgenerator'''}
\begin{align}
\dot{\bar{y}}&=-(\Delta_c(y^r)-\Delta_c(y_0^r))-\bar{L}_{\otimes}\bar{q}+\big(\Delta_c(y^r)-\Delta_c(y)\big),\label{distributedreferencesignalgenerator1'''}\\
\dot{\bar{q}}&=\mu\bar{L}_{\otimes}^T\bar{y}.\label{distributedreferencesignalgenerator2'''}
\end{align}
\end{subequations}

For each $i\in\mathcal{N}$, define $\bar{y}_i=y_i^r-y_*$ and $\tilde{y}_i=y_i-y_i^r$. Then $\bar{y}=[\bar{y}_1^T,\ldots,\bar{y}_N^T]^T$ and $\tilde{y}=[\tilde{y}_1^T,\ldots,\tilde{y}_N^T]^T$, where $\tilde{y}$ denotes the vector of reference-tracking errors. Define $Z=[\bar{y}^T,\bar{q}^T]^T$. Then, it follows that the system \eqref{distributedreferencesignalgenerator'''} is ISS with input $\tilde{y}$ and state $Z$. More precisely, there exist constants $b_1>0$, $b_2>0$, $0<\varepsilon<1$ , and positive definite matrix $P$ such that
\begin{align}
V_0(Z)=Z^T(P\otimes I_{n_y})Z\label{optimization.Lyapunov}
\end{align}
is an ISS-Lyapunov function satisfying
\begin{align}
\dot{V}_0(Z)\leq -b_1V_0(Z)+b_2|\tilde{y}|^2.\label{ISS.generator}
\end{align}

\subsection{Small-Gain Synthesis for the Closed-Loop System}

The closed-loop system can be viewed as an interconnection of the distributed optimal coordinators and the controlled agents. We first derive the ISS gains associated with the corresponding subsystems and then impose a cyclic-small-gain condition to ensure closed-loop stability.

First, from the coordinator dynamics and the Lipschitz continuity of $\nabla c_i$, one obtains, for each $i\in\mathcal{N}$,
\begin{subequations}
\begin{align}
\left|\dot{y}_i^r\right| &\leq \max\left\{ \gamma_{\dot{y}_i^r}^{V_i}(V_i(X_i)), \gamma_{\dot{y}_i^r}^{V_0}(V_0(Z))\right\},\label{theorem.main1.proof1}\\
|\bar{y}_i| &\leq \gamma_{\bar{y}_i}^{V_0}(V_0(Z)),\label{theorem.main1.proof2}
\end{align}
\end{subequations}
where $\gamma_{\dot{y}_i^r}^{V_i}$, $\gamma_{\bar{y}_i}^{V_0}$ and $\gamma_{\dot{y}_i^r}^{V_0}$ are class $\mathcal{K}_{\infty}$ functions determined by $\vartheta$, $\epsilon_1$, $\lambda_{\min}(P)$, $|\bar{L}_i|$ and  $\gamma_{\tilde{y}_i}^{V_i}$ where $\bar{L}_i$ denotes the $i$-th row of $\bar{L}$.

\begin{figure}[htbp]
\centering
\includegraphics[width=0.8\linewidth,keepaspectratio]{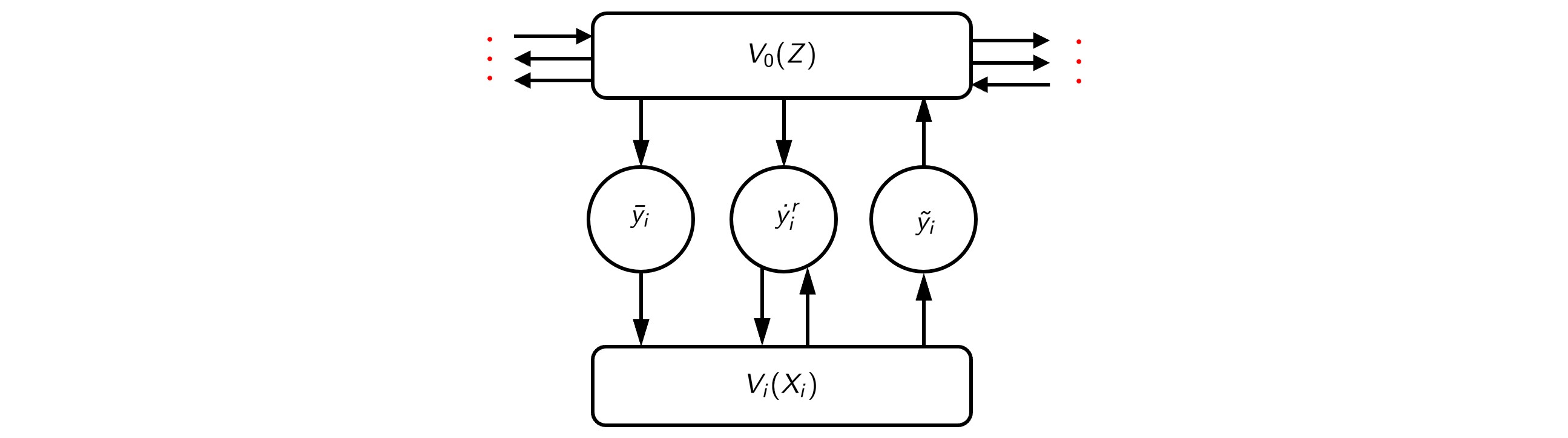}
\caption{The ISS interconnections within the closed-loop multi-agent system.}
\label{figure.gaininterconnection.withstaticinterconnection}
\end{figure}

Moreover, by \eqref{ISS.generator}, for any $0<\epsilon_2<b_1$, define $\gamma_{V_0}^{\tilde{y}_i}(s) = \frac{b_2N}{b_1-\epsilon_2}s^2$ for all $s\in\mathbb{R}_+ $. Then
\begin{align}
V_0(Z) \geq \max_{i\in\mathcal{N}} \left\{ \gamma_{V_0}^{\tilde{y}_i}(|\tilde{y}_i|) \right\} \quad\Rightarrow\quad
\dot{V}_0(Z)\leq-\epsilon_2V_0(Z).
\label{V0.ISS.threshold}
\end{align}
Based on \eqref{V0.ISS.threshold} and \eqref{estimation.yitilde}, the closed-loop system can be viewed as an interconnection of ISS subsystems shown in Figure \ref{figure.gaininterconnection.withstaticinterconnection}.

According to the revised cyclic-small-gain theorem for distributed feedback optimization \cite[Proposition 4]{Liu-Qin-Hong-Jiang22}, it is sufficient that every simple gain cycle in Figure \ref{figure.gaininterconnection.withstaticinterconnection} be less than the identity map. In particular, for each $i\in\mathcal{N}$, the following small-gain condition is required:
\begin{subequations}
\label{cycle.condition}
\begin{align}
\gamma_{\tilde{y}_i}^{V_i} \circ \gamma_{V_i}^{\dot{y}_i^r} \circ \gamma_{\dot{y}_i^r}^{V_0} \circ \gamma_{V_0}^{\tilde{y}_i} &< \id,
\label{cycle.condition1}\\
\gamma_{\tilde{y}_i}^{V_i} \circ \gamma_{V_i}^{\bar{y}_i} \circ \gamma_{\bar{y}_i}^{V_0} \circ \gamma_{V_0}^{\tilde{y}_i} &< \id,
\label{cycle.condition2}\\
\gamma_{\dot{y}_i^r}^{V_i} \circ \gamma_{V_i}^{\dot{y}_i^r} &< \id.
\label{cycle.condition3}
\end{align}
\end{subequations}
A sufficient condition for \eqref{cycle.condition} is that for each $i\in\mathcal{N}$,
\begin{subequations}
\label{theorem.main1.condition1}
\begin{align}
b_{3i} \left( \gamma_{\tilde{y}_i}^{V_i} \circ \gamma_{V_i}^{\dot{y}_i^r} \right)(s) &<s,
\label{theorem.main1.condition11}\\
b_4 \left( \gamma_{\tilde{y}_i}^{V_i} \circ \gamma_{V_i}^{\bar{y}_i} \right)(s) &<s,
\label{theorem.main1.condition12}
\end{align}
\end{subequations}
for all $s>0$, where $b_4$ and $b_{3i}$ are constants defined by $b_1$, $b_2$, $N$, $\epsilon_1$, $\epsilon_2$, $\vartheta$, $|\bar{L}_i|$ and $\lambda_{\min}(P)$.

Under \eqref{theorem.main1.condition1}, the revised cyclic-small-gain theorem yields an ISS-Lyapunov function for the closed-loop multi-agent system. Let $X=[X_1^T,\ldots,X_N^T]^T$ and define $\sigma_i = \gamma_{V_0}^{\tilde{y}_i} \circ \gamma_{\tilde{y}_i}^{V_i}$. Then, a Lyapunov function for the closed-loop system can be constructed as
\begin{align}
V(Z,X) = \max\left\{ V_0(Z),\, \max_{i\in\mathcal{N}}\sigma_i(V_i(X_i)) \right\},\label{theorem.main1.proof4}
\end{align}
which satisfies
\begin{align}
\dot{V}(Z,X) \leq -\alpha_V(V(Z,X))
\end{align}
for all initial conditions and for almost all $t\geq0$, where $\alpha_V$ is a class $\mathcal{K}_{\infty}$ function. Thus, $V$ converges to $0$ as $t$ tends to $\infty$, which implies that \eqref{convergence} is achieved.

Note that convergence \eqref{convergence} alone does not directly imply the boundedness of $q$, because $Z$ contains the reduced coordinate $\bar{q}$ rather than the full auxiliary state $q$. Nonlinear small-gain arguments can be further employed to recover the boundedness of the full-state of the closed-loop system, based on mild integrability assumptions; see \cite{Liu-Qin-Hong-Jiang22} for details.

The cyclic-small-gain condition above enables a robust-decoupling interpretation of the design. The distributed optimal coordinators generate reference signals, while the local controllers make the nonlinear agents track these references with ISS-type robustness. The term $\dot{y}_i^r$ creates additional gain cycles between the coordinators and the controlled agents, which is why a cyclic-small-gain argument is needed.

\subsection{Nonlinear PI Control for Robust Reference-Tracking}
\label{section.PI}


In the framework mentioned above, it is assumed that each autonomous agent enjoys the robust reference-tracking ability in the sense of differential input-to-state stability \eqref{assumption.positivedefiniteness}. Here we will show how to apply nonlinear PI to ensure this property. Robust reference-tracking of nonlinear uncertain systems is not new yet is nontrivial. 
Reference \cite{Freeman-Kokotovic96book} has developed a backstepping scheme for robust integral control of a class of nonlinear systems with unknown nonlinearities and external disturbances. In \cite{Jiang-Mareels01}, set-point regulation with partial-state and output feedback has been achieved for a class of nonlinear systems in the presence of an unknown equilibrium due to uncertain nonlinearities and dynamic uncertainties.

In order to fulfill the differential input-to-state stability property as in \eqref{assumption.positivedefiniteness}, this section proposes a refined small-gain design.
Moreover, we show that the ISS gains are modifiable. 
For simplicity, in this section we consider first-order nonlinear agents. See \cite{Liu-Qin-Hong-Jiang22} for an extension to higher-order multi-agent systems.

For $i=1,\ldots,N$, consider agents described by nonlinear integrators of the form:
\begin{subequations}
\label{plant.firstorder}
\begin{align}
\dot{x}_i&=u_i+\phi_i(x_i)\label{plant.firstorder1}\\
y_i&=x_i\label{plant.firstorder2}
\end{align}
\end{subequations}
where $x_i\in\mathbb{R}^{n}$ is the state, $u_i\in\mathbb{R}^{n}$ is the control input, and $\phi_i:\mathbb{R}^{n}\rightarrow\mathbb{R}^{n}$ is a locally Lipschitz function. we suppose that there exists a nonempty set $\Theta\subseteq\mathbb{R}^{n}$ such that $y_*\in\Theta$ and there exists $\psi_i\in\mathcal{K}_{\infty}$ which is linearly bounded near zero and continuously differentiable on $(0,\infty)$ such that
\begin{align}
|\phi_i(x_i+y_*)-\phi_i(y_*)|\leq\psi_i(|x_i|)\label{assumnption.dynamicsuppbound.property2}
\end{align}
holds for any $y_*\in\Theta$ and for all $x_i\in\mathbb{R}^{n}$. If $\Theta$ is bounded, then there always exists a $\psi_i$ for the locally Lipschitz function $\phi_i$ to satisfy condition \eqref{assumnption.dynamicsuppbound.property2}. In practice, this may require that a range of the optimal solution $y_*$ is known {\em a priori}. If $\phi_i$ is globally Lipschitz, then one may choose $\Theta=\mathbb{R}^{n}$ and use the Lipschitz constant to define $\psi_i$. 
Notice that \eqref{plant.firstorder1} includes the single-integrator dynamics commonly considered in the existing literature as a special case.

{\bf Observer-based Controller Design.}
The controller design employs an observer to estimate and compensate the influence of the unknown $y_*$.

Recall the definition of tracking error $\tilde{y}_i=\tilde{x}_i=x_i-y_i^r=y_i-y_i^r$. Then, by taking the derivative of $\tilde{x}_i$ and using \eqref{plant.firstorder1}, we have
\begin{align}
\dot{\tilde{x}}_i=u_i+\bar{\phi}_i(\tilde{x}_i,\bar{y}_i)+z_i-\dot{y}_i^r,\label{errorsystem.firstorder}
\end{align}
where $\bar{\phi}_i(\tilde{x}_i,\bar{y}_i)=\phi_i(\tilde{x}_i+\bar{y}_i+y_*)-\phi_i(y_*)$ and $z_i=\phi_i(y_*)$. Here, $y_*$ is a constant, and is not considered as an argument of $\bar{\phi}_i$. One has that there exists a $\psi_i\in\mathcal{K}_{\infty}$ continuously differentiable on $(0,\infty)$ such that
\begin{align*}
|\bar{\phi}_i(\tilde{x}_i,\bar{y}_i)|\leq\psi_i(|[\tilde{x}_i^T,y_i^{rT}-y_*^T]^T|).
\end{align*}

With both $y^*$ and $\phi_i$ unknown, $\phi_i(y_*)$ is generally unknown. By considering the unknown term $z_i=\phi_i(y_*)$ as a disturbance, normal robust nonlinear control designs are readily applicable to the system \eqref{errorsystem.firstorder}. But such treatment cannot guarantee asymptotic convergence even if $\dot{y}_i^r$ vanishes.

In the observer-based design, $z_i$ is considered as a new state with its dynamics represented by the auxiliary system:
\begin{align}
\dot{z}_i=0.\label{augmentation.firstorder}
\end{align}
Then, we design a reduced-order observer for the augmented system composed of \eqref{errorsystem.firstorder} and \eqref{augmentation.firstorder} to estimate $z_i$:
\begin{subequations}
\label{observer.firstorder}
\begin{align}
\dot{\xi}_i&=-m_i(\xi_i+m_i\tilde{x}_i+u_i)\label{observer.firstorder1}\\
\hat{z}_i&=\xi_i+m_i\tilde{x}_i\label{observer.firstorder2}
\end{align}
\end{subequations}
where $\xi_i\in\mathbb{R}^{n}$ is the state of the observer, $\hat{z}_i\in\mathbb{R}^{n}$ is an estimate of $z_i$, and $m_i$ is a positive constant.

Define $\tilde{z}_i=\hat{z}_i-z_i$ as the observation error. Taking the derivative of $\tilde{z}_i$, and using \eqref{errorsystem.firstorder}, \eqref{augmentation.firstorder}, \eqref{observer.firstorder}, we have
\begin{align}
\dot{\tilde{z}}_i=-m_i\tilde{z}_i+m_i(\bar{\phi}_i(\tilde{x}_i,\bar{y}_i)-\dot{y}_i^r),\label{observationerrorsystem.firstorder}
\end{align}
which means that the observation error system \eqref{observationerrorsystem.firstorder} is ISS with $\tilde{x}_i$, $\bar{y}_i$ and $\dot{y}_i^r$ as the inputs and $\tilde{z}_i$ as the state.

Then, by using $\hat{z}_i$ to compensate $z_i$, design a control law for system \eqref{plant.firstorder1} as
\begin{align}
u_i=-\kappa_i(\tilde{x}_i)-\hat{z}_i\label{controllaw.firstorder}
\end{align}
where $\kappa_i(\tilde{x}_i)=[\kappa_{i1}(\tilde{x}_{i1}),\ldots,\kappa_{in}(\tilde{x}_{in})]^T$ with $\kappa_{ij}:\mathbb{R}\rightarrow\mathbb{R}$ for $j=1,\ldots,n$ being odd, strictly increasing and continuously differentiable functions.

By substituting \eqref{controllaw.firstorder} into \eqref{errorsystem.firstorder} and using the definition of $\tilde{z}_i$, the controlled $\tilde{x}_i$-subsystem can be rewritten as
\begin{align}
\dot{\tilde{x}}_i=-\kappa_i(\tilde{x}_i)+\bar{\phi}_i(\tilde{x}_i,\bar{y}_i)-\tilde{z}_i-\dot{y}_i^r,\label{errorsystem.firstorder.controlled}
\end{align}
which implies that, by appropriately choosing $\kappa_i$, the closed-loop system \eqref{errorsystem.firstorder.controlled} is ISS with $(\tilde{z}_i,\bar{y}_i,\dot{y}_i^r)$ as the input and $\tilde{x}_i$ as the state.

In this way, the controlled agent composed of the agent \eqref{plant.firstorder} and the observer-based controller described by \eqref{observer.firstorder} and \eqref{controllaw.firstorder} is transformed into an interconnection of the observation error system \eqref{observationerrorsystem.firstorder} and the control error system \eqref{errorsystem.firstorder.controlled}, both of which can be rendered ISS. The controlled agent admits the ISS property defined by \eqref{assumption.positivedefiniteness.X}--\eqref{estimation.yitilde}, and satisfies the conditions \eqref{theorem.main1.condition1}.

{\bf Implementation as a Nonlinear PI Controller.}
The observer-based controller composed of \eqref{observer.firstorder} and \eqref{controllaw.firstorder} can be equivalently rewritten as
\begin{subequations}
\label{PIcontroller}
\begin{align}
\dot{\xi}_i&=m_i\kappa_i(y_i-y_i^r)\label{PIcontroller1}\\
u_i&=-(\kappa_i(y_i-y_i^r)+m_i(y_i-y_i^r))-\xi_i\label{PIcontroller2}
\end{align}
\end{subequations}
which is basically a nonlinear PI controller.

The proposed design does not use $\dot{y}_i^r$. In practice, if $\dot{y}_i^r$, defined by \eqref{distributedreferencesignalgenerator1}, is also available, then one may introduce a feedforward term to the PI controller to compensate $\dot{y}_i^r$. In this case, the PI controller \eqref{PIcontroller2} is modified as
\begin{align}
u_i=-(\kappa_i(y_i-y_i^r)+m_i(y_i-y_i^r))-\xi_i+\dot{y}_i^r.\label{PIcontroller2'}
\end{align}

\begin{figure}[htbp]
\centering
\includegraphics[width=0.8\linewidth,keepaspectratio]{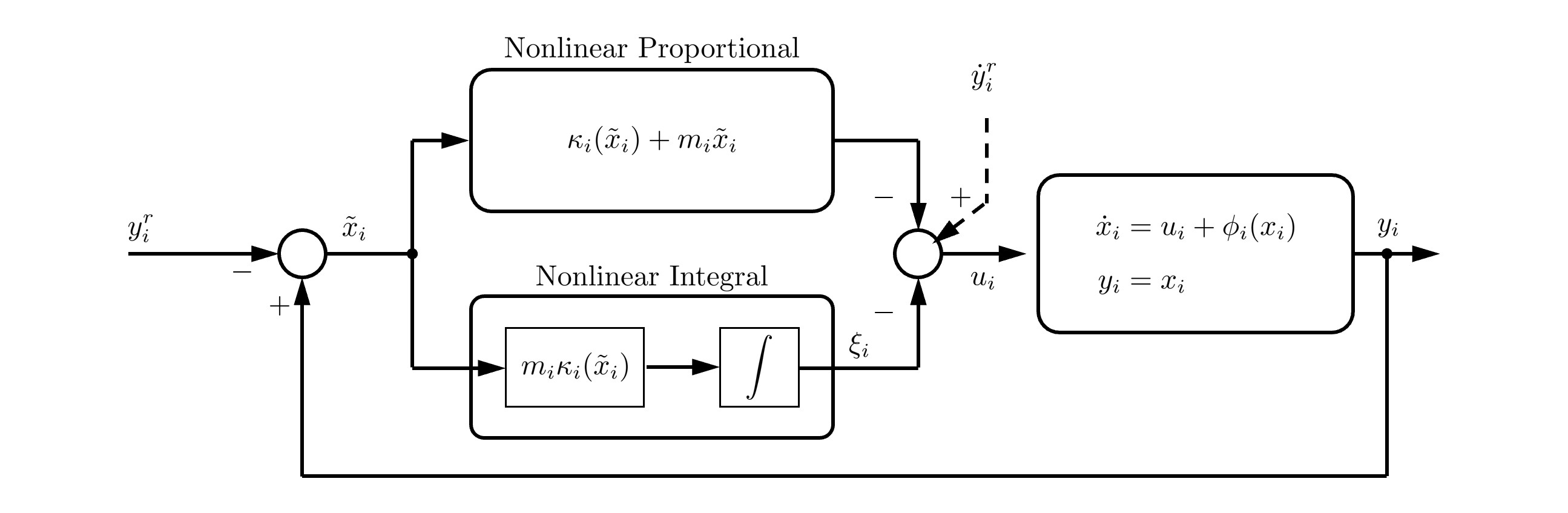}
\caption{The proposed observer-based controller as a nonlinear PI controller with the dashed line indicating the optional feed-forward term.}
\label{figure.nonlinearPI}
\end{figure}

With the feedforward-augmented PI controller composed of \eqref{PIcontroller1} and \eqref{PIcontroller2'}, the controlled agent is ISS with only $\bar{y}_i$ as the input. Figure \ref{figure.nonlinearPI} shows the block diagram of the controlled agent with the proposed nonlinear PI controller.

The preceding subsections have presented a gradient-based distributed feedback optimization framework in which agents use real-time evaluations of local gradients along their output trajectories, with closed-loop stability established through ISS and small-gain arguments. Recent developments have extended this framework in several directions. For example, reference \cite{Liu-Bin-Notarnicola-Parisini-Jiang23CDC} considers distributed feedback optimization for multi-agent systems with discrete-time linear dynamics, external disturbances, and parametric uncertainties. In addition, \cite{Deng-Xu-Yang-Yue-Chai24AC} investigates distributed optimization for heterogeneous, uncertain, high-order nonlinear multi-agent systems operating over intermittent communication networks. Reference \cite{Liu-Krstic-Jiang25AC} proposed an adaptive dynamic programming-based extremum seeking method for distributed feedback optimization which eliminates the need for analytical gradient information and exact linear agent models. Reference \cite{Belgioioso-LiaoMcPherson-deBadyn-Bolognani-Smith-Lygeros-Dorfler25AC} proposed a dynamic feedback controller for tracking solution trajectories of time-varying generalized equations, including local minimizers of nonlinear programs and competitive equilibria. Reference \cite{Tang-Krstic-Poveda26TAC} established sufficient conditions for solving fixed-time feedback optimization problems with slowly varying objective functions. Reference \cite{Qin-Liu26US} proposed an event-triggered mechanism for feedback optimization in a class of nonlinear systems. More recently, \cite{Liu-Bin-Notarnicola-Parisini-Jiang26TAC} addressed the distributed feedback optimization problem for both continuous- and discrete-time linear multi-agent systems subject to heterogeneous dynamics, parametric uncertainties, and exogenous disturbances. Finally, refined small-gain arguments have been applied to the study of distributed feedback optimization in nonlinear multi-agent systems under uncertainty \cite{Liu-Liu-Jiang25JSSC,Liu-Jiang26TAC}, in mechanical systems described by Euler--Lagrange (EL) equations \cite{Qin-Jiang-Liu-Jiang-Auto22,Liu-Malikopoulos-Jiang26CSL}, and subject to local inequality constraints \cite{Qin-Liu-Liu-Jiang-Chai24} and resource allocation constraints \cite{Qin-Liu-Jiang-Lam-Feng26AC}.

\section{Application 3: Safety-Critical Control}


Dynamic uncertainties are ubiquitous in robotics and control engineering systems. They can arise from model mismatch due to unmodeled system dynamics or uncertain actuator dynamics, imperfections in perception and information processing, and dynamically varying interactions with the environment. In safety-critical systems, such uncertainties can compromise the satisfaction of safety constraints, necessitating systematic methodologies for characterizing and mitigating their effects. This section illustrates the importance and subtlety of safety-critical control through a single mobile agent operating in the presence of a stationary spherical obstacle.

The mobile agent dynamics are modeled as a cascade comprising a nominal kinematic system and an uncertain actuation system \cite{Wu-Liu-Egerstedt-Jiang-TAC-2023,Wu-Liu-JSSC-2022,Liu-Wu-Liu-Jiang-US-2025}. Specifically, the kinematic dynamics are given by
\begin{align}
\dot{p}=v,\label{chapter.dynamicuncertainty.eq.def.p.kinematics}
\end{align}
where $p\in\mathbb{R}^n$ is the position and $v\in\mathbb{R}^n$ is the velocity. The velocity $v$ is produced by an actuation system of the form
\begin{subequations}\label{chapter.dynamicuncertainty.eq.def.v.actuation}
\begin{align}
\dot{z}&=f(z,v^*)\\
v&=g(z,v^*)
\end{align}
\end{subequations}
where $z\in\mathbb{R}^m$ is the state, $v^*\in\mathbb{R}^n$ is the velocity-reference input, and $f$ and $g$ are locally Lipschitz continuous functions specifying the dynamics and the output map of the actuation system. In our problem setting, we consider the case where $f$ and $g$ are unknown functions, which means that they cannot be directly used for controller design. Beyond the mobile agent systems considered here, extensions to more general safety-critical systems can be found in \cite{Liu-Wu-Liu-Jiang-Auto-2025,Wu-Liu-Jiang-TAC-2026}.

Suppose that the center of the spherical obstacle is located at $o\in\mathbb{R}^n$. To analyze safety with respect to the stationary obstacle, the relative position between the mobile agent and the obstacle is defined as
\begin{align}
\tilde{p}=p-{o},\label{chapter.dynamicuncertainty.eq.multi.kinematicstransform2}
\end{align}
which satisfies
\begin{align}
\dot{\tilde{p}} = v.\label{chapter.dynamicuncertainty.eq.relative_position_kinematics}
\end{align}
To characterize safety, we consider a safety indicator function $h:\mathbb{R}^n \backslash \{0\} \rightarrow (0, \infty)$ defined by
\begin{align}
h(\tilde{p})=\mu(|\tilde{p}|), \label{chapter.dynamicuncertainty.eq.single.lyapunov}
\end{align}
where $\mu:(0,\infty)\rightarrow(0,\infty)$ is an $\mcfun$ function. Recall that a continuously differentiable function $\mu:(0,\infty)\rightarrow(0,\infty)$ is said to be of class $\mcfun$ if it is strictly decreasing, strictly convex, and satisfies $\lim_{s\rightarrow\infty}\mu(s)=0$ and $\lim_{s\rightarrow\infty}\partial\mu(s)/\partial s=0$. More general obstacle representations have been considered in \cite{Wu-Liu-Niu-Jiang-RAL-2022,Wu-Liu-Zhang-Ding-Jiang-Chai-TAC-2026}.

Given a desired safe distance $D>0$, the system composed of \eqref{chapter.dynamicuncertainty.eq.def.v.actuation} and \eqref{chapter.dynamicuncertainty.eq.relative_position_kinematics} with a suitable controller is said to be safe if there exist $\beta\in\mathcal{KL}$ and constants $h_0, z_0, b_0, \bar{z}\geq 0$ such that for any initial state $\tilde{p}(0)$ satisfying $\mu(|\tilde{p}(0)|)\le h_0$ and $z(0)$ satisfying $|z(0)|\le z_0$, the following properties hold for all $t \ge 0$:
\begin{subequations}\label{chapter.dynamicuncertainty.eq.problemformulation}
\begin{align}
h(\tilde{p}(t)) &\le \max\{\beta(h(\tilde{p}(0))+|z(0)|+b_0, t), \mu(D)\}, \label{chapter.dynamicuncertainty.eq.problemformulation1}\\
|z(t)| &\le \bar{z}. \label{chapter.dynamicuncertainty.eq.problemformulation2}
\end{align}
\end{subequations}

\begin{figure}[htbp]
\centering
\includegraphics[width=0.7\linewidth]{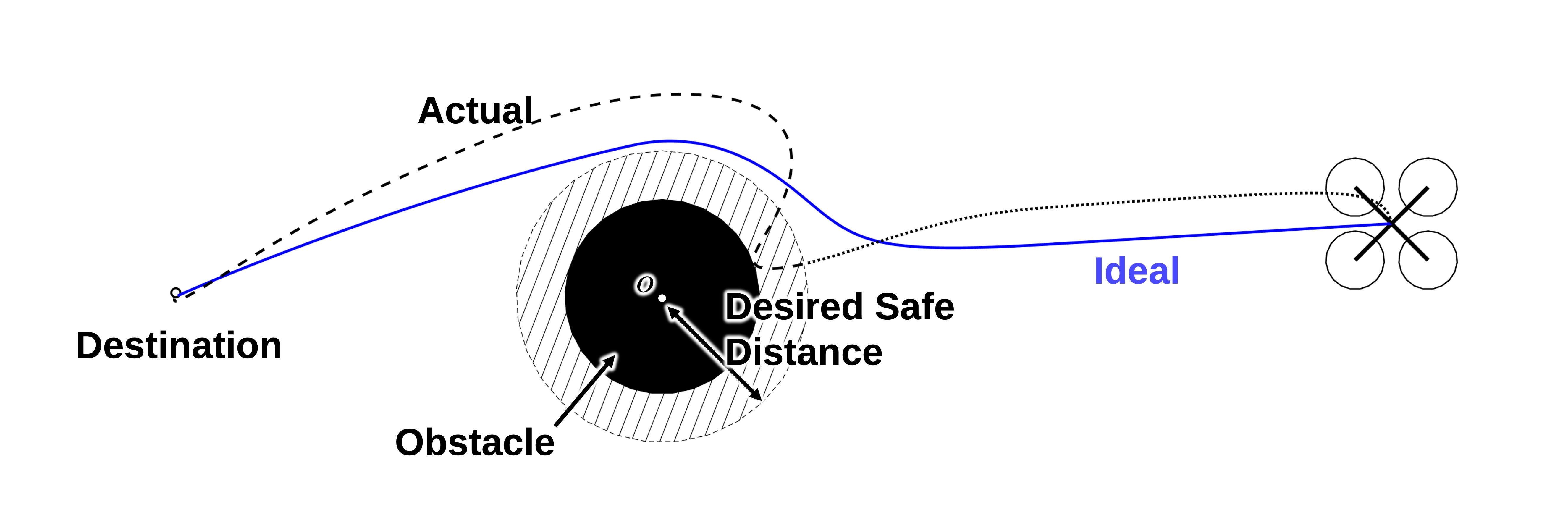}
\caption{Uncertain actuation dynamics can lead to collisions even when the nominal path is collision-free.}
\label{ch2_fig1_scenario}
\end{figure}

As illustrated in Figure \ref{ch2_fig1_scenario}, uncertain actuation dynamics can lead to collisions even when the ideal path is collision-free. Moreover, it is desirable that the state $z$ of the actuation system remains bounded for the well-posedness of the closed-loop system.

\begin{figure}[htbp]
\centering
\includegraphics[width=0.8\linewidth,keepaspectratio]{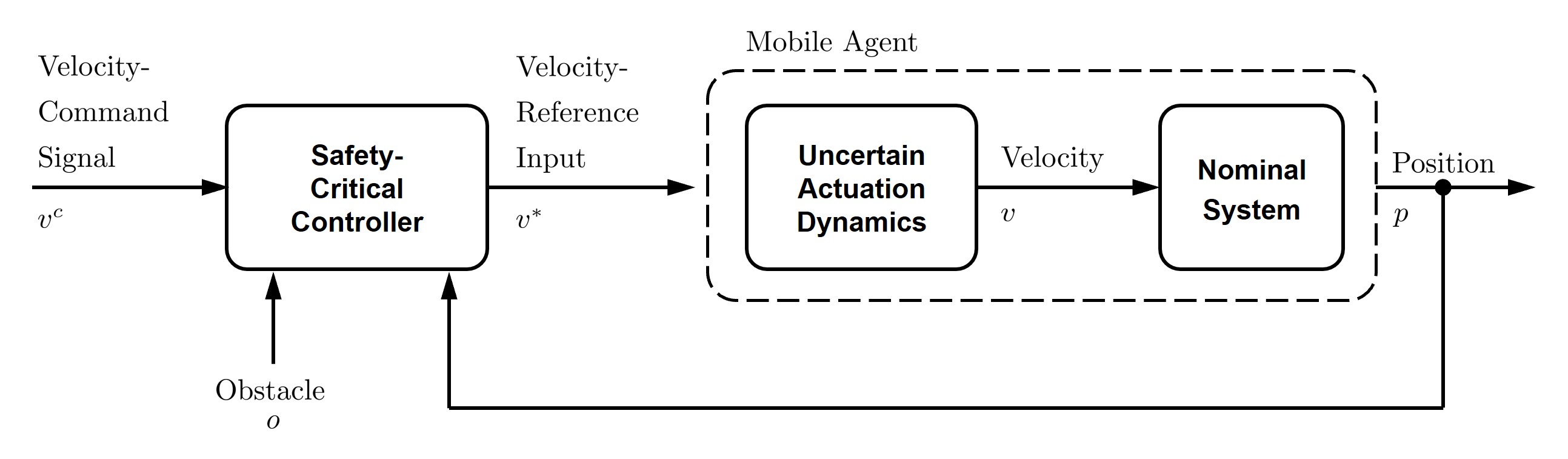}
\caption{Structure of a safety-critical control system subject to uncertain actuation dynamics.}
\label{ch2_fig2_diagram}
\end{figure}

%
The velocity-command signal associated with the primary objective is denoted by $v^c\in\mathbb{R}^n$. In practice, $v^c$ is provided by a higher-level planner or primary controller. Treating the velocity-reference input $v^*$ as the control input, and assuming that $\tilde{p}$ is available for feedback, the objective is to design 
a safety-critical controller that maintains a sufficient distance between the mobile agent and the obstacle, as specified in \eqref{chapter.dynamicuncertainty.eq.problemformulation}, 
while minimizing the deviation of $v^*$
 from the commanded velocity $v^c$. The resulting structure of the safety-critical controller is illustrated in
Figure \ref{ch2_fig2_diagram}.

Due to uncertainties in the actuation dynamics, the actual velocity $v$ may differ from the velocity-reference input $v^*$. Define the velocity-tracking error
\begin{align}
\tilde{v}=v-v^*.\label{chapter.dynamicuncertainty.eq.multi.referencetrackingerror}
\end{align}

We assume that, for the actuation system \eqref{chapter.dynamicuncertainty.eq.def.v.actuation}, there exist $\beta_{\tilde{v}}\in\mathcal{KL}$ and $\gamma_{\tilde{v}},\alpha_{z1},\alpha_{z2}\in\mathcal{K}$ such that for any $z(0)$ and any locally Lipschitz $v^*$,
\begin{subequations}
\label{chapter.dynamicuncertainty.eq.asmp.vtilde.IOpS0}
\begin{align}
|\tilde{v}(t)|&\leq \max\{\beta_{\tilde{v}}(|z(0)|+|v^*(0)|,t), \gamma_{\tilde{v}}(\|D^+v^*\|_t)\}\label{chapter.dynamicuncertainty.eq.asmp.vtilde.IOpS}\\
|z(t)|&\le \max\{\alpha_{z1}(|z(0)|), \alpha_{z2}(\|v^*\|_t) \} \label{chapter.dynamicuncertainty.eq.asmp.z.ISS}
\end{align}
\end{subequations}
for all $t\geq 0$.

Moreover, we assume that the signal $v^c$ is continuously differentiable, and there exist positive constants $\bar{v}^c$ and $\bar{v}^{cd}$ such that
\begin{align}
|v^c(t)|\le\bar{v}^c,\quad |\dot{v}^c(t)|\le\bar{v}^{cd} \label{chapter.dynamicuncertainty.eq.asmp.vc}
\end{align}
for all $t\ge0$.

\subsection{Robust Safety-Critical Controller Design}

%
In the presence of uncertain actuation dynamics, the velocity-tracking error $\tilde{v}$, as defined in \eqref{chapter.dynamicuncertainty.eq.multi.referencetrackingerror}, must be explicitly accounted for:
\begin{align}
\dot{p} &= v = v^* + \tilde{v}, \label{chapter.dynamicuncertainty.eq.multi.kinematicstransform}
\end{align}
which implies
\begin{align}
\dot{\tilde{p}} = v = v^* + \tilde{v}. \label{chapter.dynamicuncertainty.eq.model.tildep}
\end{align}

In the presence of the uncertain actuation dynamics, we formulate a QP-based safety-critical controller as follows:
\begin{subequations}\label{chapter.dynamicuncertainty.eq.def.QP}
\begin{align}
&v^* = \argmin_{v^* \in \mathbb{R}^n} |v^* - v^c|^2, \label{chapter.dynamicuncertainty.eq.def.controller} \\
&\st \quad A(\tilde{p})v^* \leq b(\tilde{p})\label{chapter.dynamicuncertainty.eq.def.QP.conventional.feasibleset}
\end{align}
\end{subequations}
with
\begin{subequations}\label{chapter.dynamicuncertainty.eq.def.QP.Ab}
\begin{align}
A(\tilde{p}) &= -\frac{\tilde{p}^T}{|\tilde{p}|}, \label{chapter.dynamicuncertainty.eq.QP2.conventional.Ai} \\
b(\tilde{p}) &= -\alpha_h(h(\tilde{p}) - \mu(D_s)), \label{chapter.dynamicuncertainty.eq.QP2.conventional.ai}
\end{align}
\end{subequations}
where $h(\tilde{p})$ is defined in \eqref{chapter.dynamicuncertainty.eq.single.lyapunov}, $\alpha_h\in\mathcal{K}^e$\footnote{A function $\alpha:(-a,b)\rightarrow(-c,\infty)$ with constants $a,b,c\in\mathbb{R}_+\cup\{\infty\}$ is said to be of class $\mathcal{K}^e$, denoted by $\alpha\in\mathcal{K}^e$, if it is continuous, strictly increasing, and satisfies $\alpha(0)=0$.} is a continuously differentiable function, and $D_s$ is a positive constant representing the enlarged safety margin.

For the position-error system \eqref{chapter.dynamicuncertainty.eq.model.tildep}, if $v^*$ satisfies the constraint \eqref{chapter.dynamicuncertainty.eq.def.QP.conventional.feasibleset}, then the following inequality holds:
\begin{align}
-\frac{\tilde{p}^T}{|\tilde{p}|}v^* \leq -\alpha_h(h(\tilde{p}) - \mu(D_s)).
\end{align}
Consequently,
\begin{align}
\nabla h(\tilde{p}) \dot{\tilde{p}} &= \frac{\dd \mu(|\tilde{p}|)}{\dd |\tilde{p}|} \frac{\tilde{p}^T}{|\tilde{p}|} (v^* + \tilde{v}) \nonumber \\
&\leq \frac{\dd \mu(|\tilde{p}|)}{\dd |\tilde{p}|} \left(\alpha_h(h(\tilde{p}) - \mu(D_s))\right)
+ \frac{\dd \mu(|\tilde{p}|)}{\dd |\tilde{p}|} \frac{\tilde{p}^T}{|\tilde{p}|} \tilde{v} \nonumber \\
&\leq \frac{\dd \mu(|\tilde{p}|)}{\dd |\tilde{p}|} \left(\alpha_h(h(\tilde{p}) - \mu(D_s)) - |\tilde{v}|\right). \label{chapter.dynamicuncertainty.eq.QP2.conventional.hproperty}
\end{align}

Note that for each $\tilde{p}\neq 0$ and each $v^c$, the QP \eqref{chapter.dynamicuncertainty.eq.def.QP}--\eqref{chapter.dynamicuncertainty.eq.def.QP.Ab} admits a unique solution $v^*$. Let $\phi:(\mathbb{R}^n\backslash\{0\})\times\mathbb{R}^n\rightarrow\mathbb{R}^n$ denote the map from $(\tilde{p},v^c)$ to $v^*$ resulting form solving the QP. The following proposition gives an explicit expression of $\phi$ and presents properties on the boundedness of $\phi$ and the changing rate of the velocity-reference input $v^*$.

\begin{proposition}\label{chapter.dynamicuncertainty.proposition.feasibility}
Consider the kinematic model \eqref{chapter.dynamicuncertainty.eq.multi.kinematicstransform} and the QP-based controller \eqref{chapter.dynamicuncertainty.eq.def.QP}--\eqref{chapter.dynamicuncertainty.eq.def.QP.Ab}. The following properties hold:
\begin{enumerate}
\item[(a)] {\em Explicit Expression of the Controller:}\label{chapter.dynamicuncertainty.proposition.explicit_expression} The function $\phi$ is given by
\begin{align}
\phi(\tilde{p},v^c)= v^c + A^T(\tilde{p})\min \{ b(\tilde{p}) - A(\tilde{p})v^c, 0\}, \label{chapter.dynamicuncertainty.eq.v^*.solution}
\end{align}
for all $\tilde{p}\neq 0$ and all $v^c\in\mathbb{R}^n$.
\item[(b)] \label{chapter.dynamicuncertainty.proposition.feasibility.upperbound} {\em An Upper Bound of the Controller:} For all $\tilde{p}\neq 0$ and all $v^c\in\mathbb{R}^n$, it holds that
\begin{align}
|\phi(\tilde{p},v^c)|\le |v^c| - \min\{b(\tilde{p}), 0\}. \label{chapter.dynamicuncertainty.eq.v^*.bound}
\end{align}
\item[(c)] \label{chapter.dynamicuncertainty.proposition.feasibility.Lipschitz} {\em Lipschitz Continuity of the Controller:} The function $\phi$ is Lipschitz continuous on any compact subset of $(\mathbb{R}^n\backslash\{0\})\times\mathbb{R}^n$. 
\item[(d)] \label{chapter.dynamicuncertainty.proposition.feasibility.changingrate} {\em Changing Rate of the Velocity-Reference Input:} Under condition \eqref{chapter.dynamicuncertainty.eq.asmp.vc}, for any piecewise continuous $\tilde{v}$, on any time interval $[0,T)$ on which $\tilde{p}(t)$ is defined and nonzero, it holds that
\begin{align}
\|D^+v^*\|_t \le \max\{\gamma_d(\|h(\tilde{p})\|_t), \gamma_d(\|\tilde{v}\|_t), c_{d}\}\label{chapter.dynamicuncertainty.eq.v^*.Dini}
\end{align}
for all $t\in[0, T)$, where $\gamma_d$ is a class $\mathcal{K}_{\infty}$ function, and $c_d$ is a positive constant, which are given by
\begin{subequations} \label{chapter.dynamicuncertainty.eq.gamma_dc_d}
\begin{align}
\gamma_d(s) &= 2\sqrt{n}\left(\alpha_{h,\mu}(s) + \alpha_{p}(s) \left(2\bar{v}^c + \max\{\alpha_h(s -\mu(D_s)), 0\} \right)\right)(s +\max\{\alpha_h(s-\mu(D_s)) ), 0\} + \bar{v}^c), \label{chapter.dynamicuncertainty.eq.gamma_d} \\
c_d &= 4\sqrt{n}\bar{v}^{cd},\label{chapter.dynamicuncertainty.eq.c_d}
\end{align}
\end{subequations}
respectively, with
\begin{subequations}\label{chapter.dynamicuncertainty.eq.dini_alphas}
\begin{align}
\alpha_{h,\mu}(s) &= \sup_{s'\in [0, s]} \left|\frac{\dd \alpha_h(s'-\mu(D_s))}{\dd (s'-\mu(D_s)) } \alpha_{\mu}(s') \right| ~\text{for}~ s \geq 0, \label{chapter.dynamicuncertainty.eq.alpha_hmu}\\
\alpha_{\mu}(s) &= \begin{cases}
-\frac{\dd \mu(\mu^{-1}(s))}{\dd \mu^{-1}(s)}, & \text{for}~ s > 0, \\
0, & \text{for}~ s = 0,
\end{cases}
\label{chapter.dynamicuncertainty.eq.def.alphamu} \\
\alpha_p(s) &=\begin{cases}
\frac{1}{\mu^{-1}(s)}, & \text{for}~s > 0, \\
0, & \text{for}~s = 0.
\end{cases}\label{chapter.dynamicuncertainty.eq.alpha_p}
\end{align}
\end{subequations}
\end{enumerate}
\end{proposition}

\begin{figure}[htbp]
\centering
\includegraphics[width=0.85\linewidth]{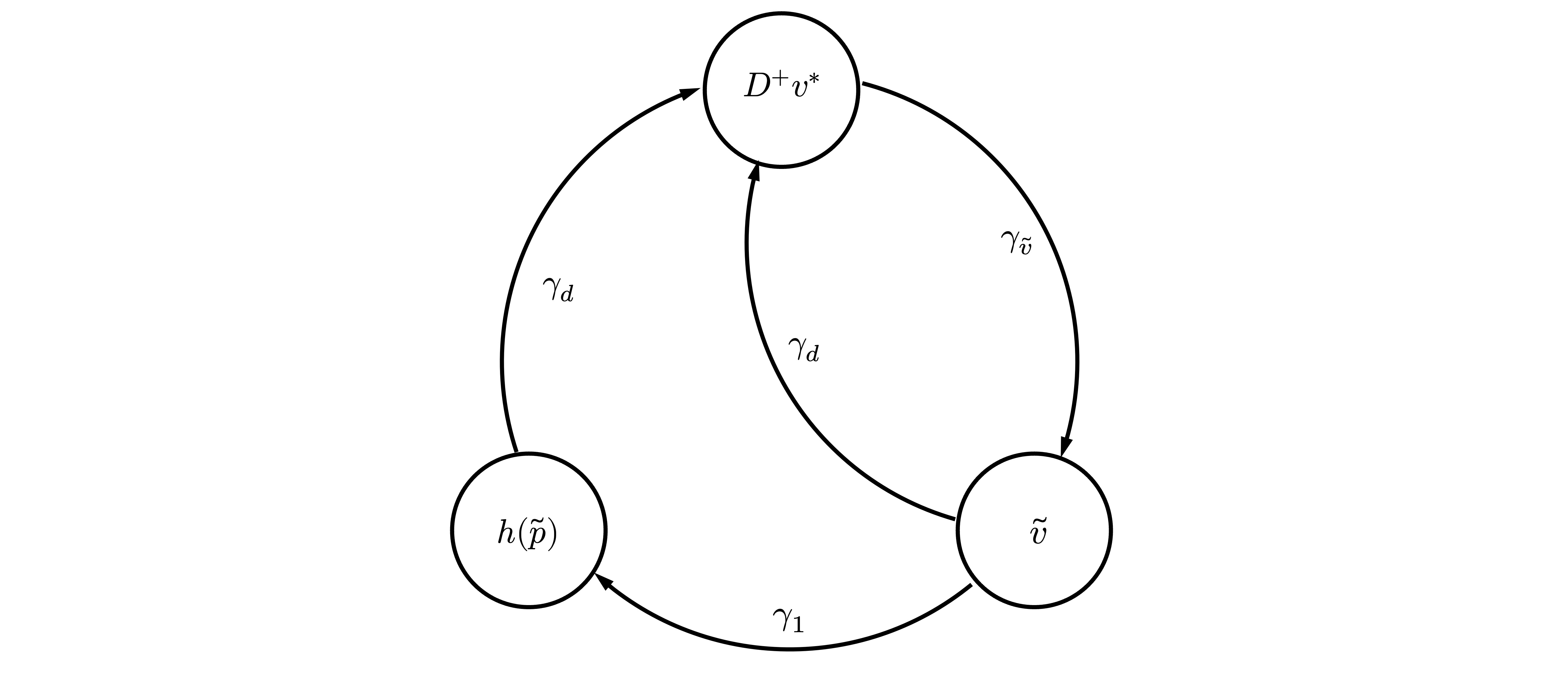}
\caption{Gain interconnection among $h(\tilde{p})$, $\tilde{v}$ and $D^+v^*$.}
\label{ch2_fig_2_5_smallgain_original}
\end{figure}

For the closed-loop safety-critical system, property \eqref{chapter.dynamicuncertainty.eq.v^*.Dini} indicates how $h(\tilde{p})$ and $\tilde{v}$ influence $D^+v^*$. Within the closed loop, one may also recognize that $h(\tilde{p})$ is influenced by $\tilde{v}$ as $\tilde{v}$ appears in the safety-critical controller (also see Proposition \ref{chapter.dynamicuncertainty.proposition.interconnectedsubsystems} in the following subsection) and $\tilde{v}$ is influenced by $D^+v^*$ as indicated in \eqref{chapter.dynamicuncertainty.eq.asmp.vtilde.IOpS}. This means a nontrivial interaction among $h(\tilde{p})$, $\tilde{v}$ and $D^+v^*$, as shown in Figure \ref{ch2_fig_2_5_smallgain_original}.

Even with $D_s > D$, it is still challenging for the refined QP-based controller \eqref{chapter.dynamicuncertainty.eq.def.QP}--\eqref{chapter.dynamicuncertainty.eq.def.QP.Ab} to ensure safety in the presence of nonzero $\tilde{v}$, as the boundedness of $\tilde{v}$ cannot be guaranteed {\em a priori} due to the interaction. In the following sections, we carefully analyze the interaction and introduce a nonlinear small-gain method to select the functions $\alpha_h$ and $\mu$ as well as the constant $D_s$ for the controller \eqref{chapter.dynamicuncertainty.eq.def.QP}--\eqref{chapter.dynamicuncertainty.eq.def.QP.Ab} such that the closed-loop system admits the desired safety property \eqref{chapter.dynamicuncertainty.eq.problemformulation}.

\subsection{Small-Gain Synthesis for Closed-Loop Safety}

\begin{figure}[htbp]
\centering
\includegraphics[width=0.95\linewidth]{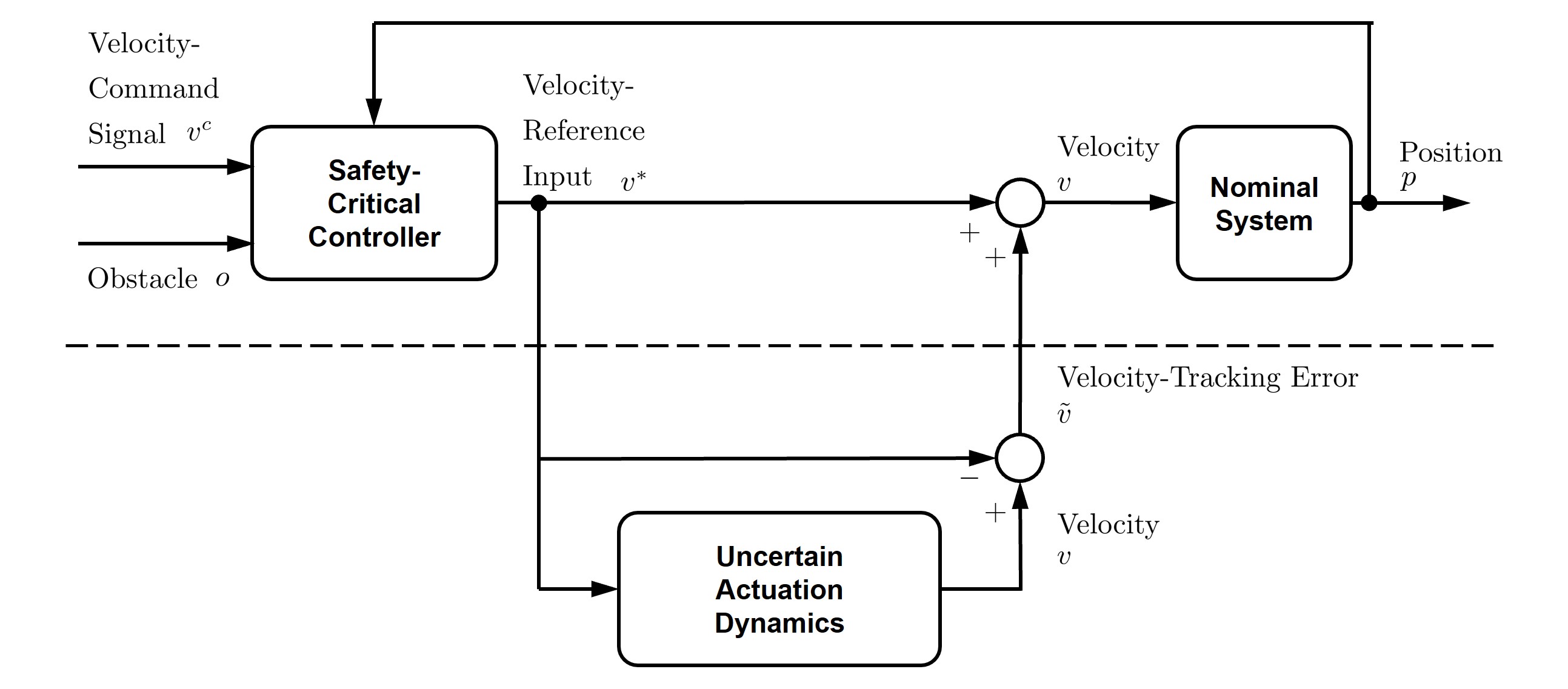}
\caption{An equivalent representation of the safety-critical control system illustrating the interaction between the velocity-tracking error $\tilde{v}$ and the safety indicator function $h(\tilde{p})$ within the closed-loop system.}
\label{ch2_fig3_diagram_interconnected}
\end{figure}

%
To elucidate the effects of the velocity-tracking error and uncertain actuation dynamics on the safety property, the closed-loop system is reformulated as an interconnection of two subsystems. As illustrated in Figure \ref{ch2_fig3_diagram_interconnected}, one subsystem represents the controlled nominal system subject to the velocity-tracking error, while the other characterizes the velocity-tracking error induced by the uncertain actuation dynamics.

In this subsection, we discuss the interaction between the velocity-tracking error $\tilde{v}$ and the safety indicator function $h(\tilde{p})$ within the closed-loop system. The interaction is characterized by Propositions \ref{chapter.dynamicuncertainty.proposition.interconnectedsubsystems} and \ref{chapter.dynamicuncertainty.proposition.interconnectedsubsystems'}.

\begin{proposition}\label{chapter.dynamicuncertainty.proposition.interconnectedsubsystems}
Consider the kinematic model \eqref{chapter.dynamicuncertainty.eq.multi.kinematicstransform} and the QP-based safety-critical controller \eqref{chapter.dynamicuncertainty.eq.def.QP}--\eqref{chapter.dynamicuncertainty.eq.def.QP.Ab}. Under condition (\ref{chapter.dynamicuncertainty.eq.asmp.vc}), given any $\gamma_{1}\in\mathcal{K}_{\infty}$, constant $c_0\in\mathbb{R}_+$ and constant $c_1\in(\mu(D_s),\mu(D))$, select $\alpha_h:(-\mu(D_s), \infty)\rightarrow \mathbb{R}$ to be of class $\mathcal{K}^e$ and in the specific form
\begin{align}
\alpha_h(s) = (1 + c_0)\gamma_{1}^{-1}\left(\frac{c_1}{c_1-\mu(D_s)}s\right),\quad\forall s\geq 0.\label{chapter.dynamicuncertainty.eq.proposition.alphaV}
\end{align}
Then, there exists $\beta_1 \in \mathcal{KL}$ such that, for any $\tilde{p}(0)\neq 0$ and any locally Lipschitz $\tilde{v}$ satisfying $\gamma_{1}(\|\tilde{v}\|_{\infty}) < \sup_{s > 0} \mu(s)$, the inequality
\begin{align}
h(\tilde{p}(t)) \leq \max\{\beta_{1}(h(\tilde{p}(0)), t), \gamma_{1}(\|\tilde{v}\|_t), c_1\} \label{chapter.dynamicuncertainty.eq.proposition.V.IOpS}
\end{align}
holds over any time interval $[0,T)$ on which $\tilde{p}(t)$ is defined and nonzero.
\end{proposition}

\begin{proposition}\label{chapter.dynamicuncertainty.proposition.interconnectedsubsystems'}
Under conditions \eqref{chapter.dynamicuncertainty.eq.asmp.vtilde.IOpS0} and \eqref{chapter.dynamicuncertainty.eq.asmp.vc}, given the velocity-reference input $v^*$ generated by the QP-based controller \eqref{chapter.dynamicuncertainty.eq.def.QP}--\eqref{chapter.dynamicuncertainty.eq.def.QP.Ab}, consider the mobile agent modeled by \eqref{chapter.dynamicuncertainty.eq.def.p.kinematics}--\eqref{chapter.dynamicuncertainty.eq.def.v.actuation}, as well as the velocity-tracking error $\tilde{v}$ defined in \eqref{chapter.dynamicuncertainty.eq.multi.referencetrackingerror}. For any $z(0) \in \mathbb{R}^m$, any $v^c(0) \in \mathbb{R}^n$ and any locally Lipschitz, nonzero $\tilde{p}$,
\begin{align}
|\tilde{v}(t)| \leq \max\left\{\beta_{2}(|z(0)| + |\phi(\tilde{p}(0),v^c(0))|, t), \gamma_{2}(\|\tilde{v}\|_t), \gamma_{2}(\|h(\tilde{p})\|_t), c_{2} \right\}\label{chapter.dynamicuncertainty.eq.proposition.V_vtilde}
\end{align}
holds over any time interval $[0,T)$ on which $\tilde{v}(t)$ is defined, where $\beta_2\in\mathcal{KL}$, $\gamma_2\in\mathcal{K}$ and constant $c_2\geq 0$ are given by
\begin{subequations}\label{chapter.dynamicuncertainty.eq.proposition.V_vtild_parameters}
\begin{align}
\beta_{2}(s, t) &= \beta_{\tilde{v}}(s, t), \label{chapter.dynamicuncertainty.eq.def.betaV2vtilde} \\
\gamma_{2}(s) &= \gamma_{\tilde{v}} \circ \gamma_d(s), \label{chapter.dynamicuncertainty.eq.def.gammaV2vtilde} \\
c_{2}&= \gamma_{\tilde{v}}(c_d), \label{chapter.dynamicuncertainty.eq.def.dV2vtilde}
\end{align}
\end{subequations}
with $\gamma_d$ and $c_d$ defined in \eqref{chapter.dynamicuncertainty.eq.gamma_dc_d}.
\end{proposition}

\begin{figure}[htbp]
\centering
\includegraphics[width=1\linewidth]{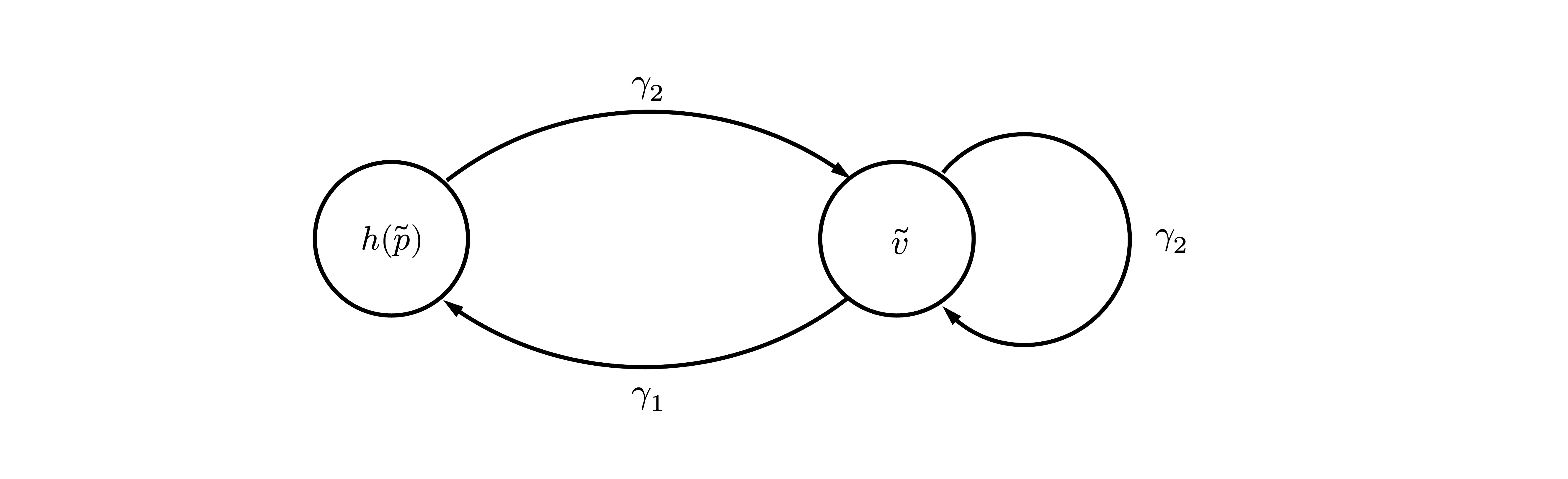}
\caption{Gain interconnection between $h(\tilde{p})$ and $\tilde{v}$.}
\label{ch2_fig4_interconnected}
\end{figure}

Propositions \ref{chapter.dynamicuncertainty.proposition.interconnectedsubsystems} and \ref{chapter.dynamicuncertainty.proposition.interconnectedsubsystems'} naturally induce two interacting subsystems, with $\tilde{v}$ and $h(\tilde{p})$ serving as their respective outputs. Furthermore, the interconnections between $\tilde{v}$ and $h(\tilde{p})$ are characterized by gain functions; see Figure \ref{ch2_fig4_interconnected}.

%
Since the closed-loop safety-critical control system resulting from the above controller design has been reformulated as an interconnected system, with the interconnections naturally characterized by gain functions, it is natural to apply nonlinear small-gain analysis to establish the desired safety properties of the closed-loop system.

%
Given the interconnection gains between the two subsystems, we impose the following small-gain condition to ensure the safety of the closed-loop system:
\begin{align}
\gamma_{1} \circ \gamma_{2}(s) < s, \quad \gamma_{2} \circ \gamma_{1}(s) < s, \quad
\gamma_{2}(s) < s,\label{chapter.dynamicuncertainty.eq.smallgain}
\end{align}
for all $s\in[0,\bar{s}]$, with
\begin{align}
\bar{s} = \mu\left( \frac{D_s + D}{2} \right),
\label{chapter.dynamicuncertainty.eq.smallgain_domain}
\end{align}
where $D$ and $D_s$ are positive constants representing the desired safe distance and an additional safety margin, respectively.

\begin{figure}[htbp]
\centering
\includegraphics[width=1\linewidth]{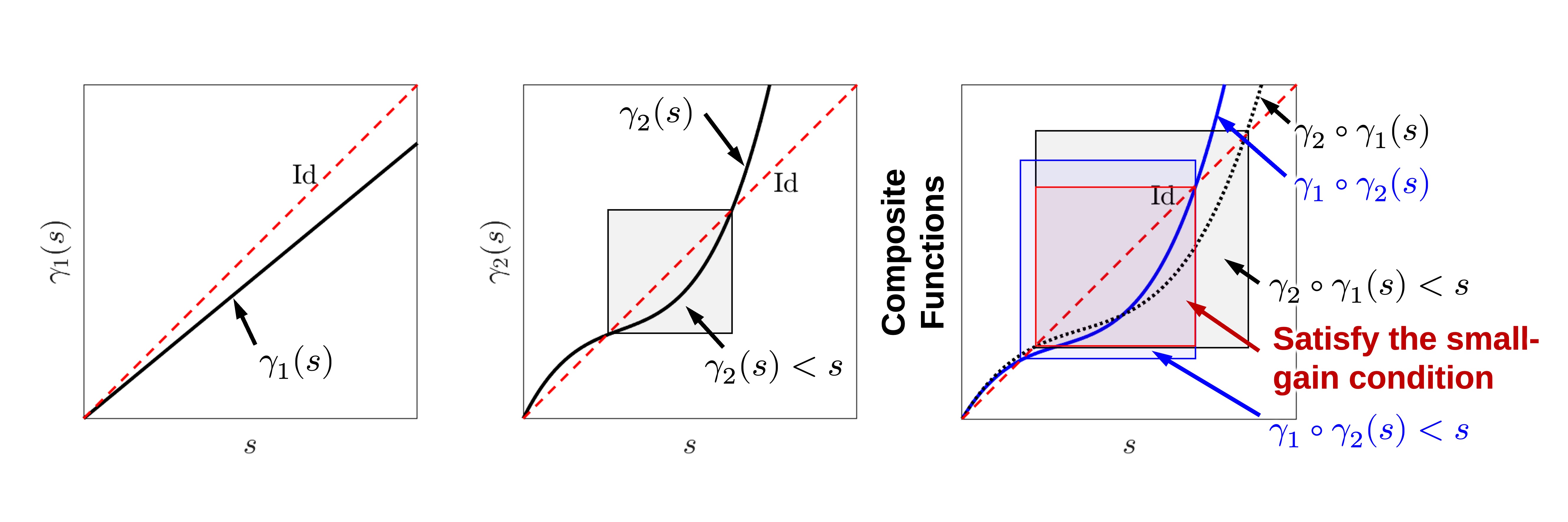}
\caption{An example of local satisfaction of the small-gain condition.}
\label{ch2_fig5_smallgain}
\end{figure}

It is well-known that $\gamma_{1} \circ \gamma_{2}<\id$ is equivalent to $\gamma_{2} \circ \gamma_{1}<\id$. However, the equivalence does not necessarily hold when the small-gain condition is required to hold only on a bounded interval. That is, $\gamma_{1} \circ \gamma_{2}(s) < s$ for $s\in[0,\bar{s}]$ does not necessarily imply $\gamma_{2} \circ \gamma_{1}(s) < s$ for $s\in[0,\bar{s}]$. 
For example, consider $\gamma_1(s)=s+s^2$ and $\gamma_2(s)=s/2$ on the interval $[0,3/2]$. Then,
$\gamma_1(\gamma_2(s)) = \textstyle\frac{s}{2}+ \textstyle\frac{s^2}{4} <s$ for all  $s\in [0,3/2]$,
whereas
$\gamma_2(\gamma_1(s)) = \textstyle\frac{s+s^2}{2}$, which 
violates $\gamma_2\circ\gamma_1(s) < s$ for $s>1$.
This example demonstrates that the order of composition matters when the small-gain condition is imposed only on a bounded region; see also Figure \ref{ch2_fig5_smallgain}.

Theorem \ref{chapter.dynamicuncertainty.theorem.smallgaincondition} identifies conditions under which a safety-critical controller of the form \eqref{chapter.dynamicuncertainty.eq.def.QP}--\eqref{chapter.dynamicuncertainty.eq.def.QP.Ab} can be designed to satisfy the nonlinear small-gain condition \eqref{chapter.dynamicuncertainty.eq.smallgain}, thereby ensuring the desired safety properties of the closed-loop system. It is worth emphasizing that the nonlinear small-gain theorem was originally developed primarily for stability analysis and stabilizing controller design. Its extension to safety-critical control is not straightforward, and small-gain arguments must therefore be carefully re-examined in the context of safety. In particular, the techniques underlying the proof of the nonlinear small-gain theorem (see, e.g., \cite{Jiang-Teel-Praly-MCSS-1994}) require appropriate reinterpretation and adaptation for safety-critical control. 

\begin{thm}
\label{chapter.dynamicuncertainty.theorem.smallgaincondition}
Under conditions \eqref{chapter.dynamicuncertainty.eq.asmp.vtilde.IOpS0} and \eqref{chapter.dynamicuncertainty.eq.asmp.vc}, consider the mobile agent described by \eqref{chapter.dynamicuncertainty.eq.def.v.actuation}, \eqref{chapter.dynamicuncertainty.eq.relative_position_kinematics} and \eqref{chapter.dynamicuncertainty.eq.single.lyapunov}, and the controller given by \eqref{chapter.dynamicuncertainty.eq.def.QP}--\eqref{chapter.dynamicuncertainty.eq.def.QP.Ab}. The following two conclusions hold:
\begin{enumerate}
\item[(A)] \label{chapter.dynamicuncertainty.theorem.smallgaincondition.conclusion1} For any desired safe distance $D > 0$, any additional safety margin $D_s > D$, any $\mu \in \mcfun$, and any function $\alpha_h:(-\mu(D_s),\infty)\to\mathbb{R}$ that is of class $\mathcal{K}^e$, if $\bar{v}^c$ is sufficiently small, by appropriately choosing $\gamma_{\tilde{v}} \in \mathcal{K}$, there exist $\beta\in\mathcal{KL}$ and constants $h_0, z_0, b_0, \bar{z}\geq 0$ such that for any initial state $\tilde{p}(0)$ satisfying $\mu(|\tilde{p}(0)|)\le h_0$ and $z(0)$ satisfying $|z(0)|\le z_0$, property \eqref{chapter.dynamicuncertainty.eq.problemformulation} holds for all $t \geq 0$.

\item[(B)] \label{chapter.dynamicuncertainty.theorem.smallgaincondition.conclusion2} Given any $\gamma_{\tilde{v}} \in \mathcal{K}$ satisfying
\begin{align}
\gamma_{\tilde{v}}(s)\leq k_{\tilde{v}} s
\label{chapter.dynamicuncertainty.theorem.smallgaincondition.gamma_tildev}
\end{align}
with some constant $k_{\tilde{v}} > 0$, for any desired safe distance $D > 0$, if $\bar{v}^c$ and $\bar{v}^{cd}$ are sufficiently small, by appropriately choosing $\mu \in \mcfun$, $\alpha_h \in \mathcal{K}^e$ and $D_s>D$, there exist $\beta\in\mathcal{KL}$ and constants $h_0, z_0, b_0, \bar{z}\geq 0$ such that, for any initial state $\tilde{p}(0)$ satisfying $\mu(|\tilde{p}(0)|)\le h_0$ and $z(0)$ satisfying $|z(0)|\le z_0$, property \eqref{chapter.dynamicuncertainty.eq.problemformulation} holds for all $t \geq 0$.
\end{enumerate}
\end{thm}

\section{Conclusions and Future Directions}
\label{section.conclusions}


Since our 2008 survey of nonlinear small-gain theory \cite{Jiang-Liu-ARC-2018}, the control field has undergone a profound transformation. Driven by advances in artificial intelligence, data science, and diverse robotic platforms, there is an increasing need for control-theoretic tools that not only explain the mechanisms underlying emerging dynamical systems but also facilitate the construction of systems with increasingly sophisticated capabilities. Understanding, characterizing, and designing dynamic interconnections are central to this endeavor.


Nonlinear small-gain theory provides a powerful framework for addressing these challenges. By characterizing the dynamic interactions within and among interconnected subsystems and analyzing their associated gain structures, the theory enables one to infer whether the overall system possesses desired properties. This perspective allows complex control problems to be decomposed into subsystem-level problems and, conversely, enables subsystems with prescribed functionalities to be systematically integrated to achieve more powerful collective behaviors.


Building on the foundational results of nonlinear small-gain theory, this review has demonstrated its applicability to event-triggered control, distributed feedback optimization, and safe control, all for nonlinear systems. The latter two directions have emerged prominently only over the past decade, and both are distinguished by the tight coupling between dynamic optimization processes and control systems. Nonlinear small-gain tools have proved particularly effective in addressing these challenges and, in some cases, currently provide the only available effective solutions.


More broadly, nonlinear small-gain theory should be viewed not merely as a collection of technical results, but as a systematic methodology for analyzing and synthesizing interconnected systems. Its continued relevance suggests opportunities for developing richer system-theoretic and control tools that can guide the analysis and design of increasingly complex, data-driven, and autonomous systems. As control continues to evolve toward systems with greater intelligence, autonomy, and interconnectedness, the perspective offered by nonlinear small-gain theory is likely to remain an important foundation for both understanding and shaping their collective behavior.

%
%
While information technology has been a major driver of advances in control theory over the past few decades, the rapid rise of artificial intelligence and data science in the Fourth Industrial Revolution makes it difficult to predict the trajectory of control theory over the next decade. Nonetheless, we anticipate two closely related themes playing a central role in the future development of systems and control:
\begin{itemize}
%
\item {\em Interplay between learning and control in dynamical systems.} As data-driven methods and artificial intelligence become increasingly integrated into physical and cyber-physical systems, learning and control can no longer be viewed as separate tasks. Learning mechanisms can be used to identify uncertain dynamics, estimate latent states, adapt models, and improve decision policies, while control actions simultaneously influence the data collected and the operating conditions under which learning takes place. A central challenge is therefore to develop rigorous frameworks that provide guarantees of stability, safety, robustness, and performance throughout this coupled learning-and-control process. Addressing this challenge requires control-theoretic principles capable of accommodating imperfect models, limited and evolving data, online adaptation, and learning components with complex and potentially nontransparent behavior. Preliminary results in this direction can be found in \cite{Jiang-Bian-Gao-book2020}.
%
%
\item {\em Large-scale systems subject to dynamic couplings and constraints.} Future engineered systems will increasingly comprise heterogeneous subsystems interconnected through physical, informational, and decision-making networks. Their behavior will be shaped not only by interconnection dynamics, but also by dynamic constraints arising from resource limitations, communication restrictions, safety requirements, optimization objectives, and interactions with the environment. Understanding how these couplings and constraints jointly influence stability, feasibility, resilience, and performance will be essential for the analysis and design of such systems. Compositional and scalable methodologies will be particularly important for relating subsystem-level properties to network-level guarantees. In this context, small-gain methods and other interconnection-aware tools may provide a valuable foundation while motivating new theoretical developments for highly distributed, adaptive, and constrained dynamical networks.
\end{itemize}


\section*{Acknowledgments}
It is a pleasure to thank Alessandro Astolfi, Tamer Basar, David Hill, Miroslav Krstic, Iven Mareels and Laurent Praly for their insightful remarks and valuable feedback, which have greatly contributed to the preparation of this review article.

\bibliographystyle{materials/elsarticle-num}

\bibliography{cas-refs-X}

\begin{thebibliography}{100}
\expandafter\ifx\csname url\endcsname\relax
  \def\url#1{\texttt{#1}}\fi
\expandafter\ifx\csname urlprefix\endcsname\relax\def\urlprefix{URL }\fi
\expandafter\ifx\csname href\endcsname\relax
  \def\href#1#2{#2} \def\path#1{#1}\fi

\bibitem{Sandberg-BSTJ-1964}
I.~W. Sandberg, On the $\mathcal{L}_2$-boundedness of solutions of nonlinear
  functional equations, Bell System Technical Journal 43 (1964) 1581--1599.

\bibitem{Zames-TAC-1966}
G.~Zames, On the input-output stability of time-varying nonlinear feedback
  systems--{Part I}: {C}onditions derived using concepts of loop gain,
  conicity, and positivity, IEEE Transactions on Automatic Control 11 (1966)
  228--238.

\bibitem{book-Desoer-Vidyasagar-1975}
C.~A. Desoer, M.~Vidyasagar, Feedback Systems: Input-Output Properties, NY:
  Academic Press, 1975.

\bibitem{Zames-CSM-1996}
G.~Zames, Input-output feedback stability and robustness, IEEE Control Systems
  Magazine 16~(3) (1996) 61--66.

\bibitem{book-Zhou-Doyle-Glover-1995}
K.~Zhou, J.~C. Doyle, K.~Glover, Robust and Optimal Control, Prentice Hall,
  1995.

\bibitem{book-khalil-2002}
H.~K. Khalil, Nonlinear Systems, 3rd Edition, NJ: Prentice-Hall, 2002.

\bibitem{book-Brogliato-Maschke-Lozano-Egeland-2007}
B.~Brogliato, R.~Lozano, B.~Maschke, O.~Egeland, Dissipative Systems Analysis
  and Control: Theory and Applications, 2nd Edition, Springer London, 2007.

\bibitem{book-Haddad-Chellaboina-2008}
W.~M. Haddad, V.~Chellaboina, Nonlinear Dynamical Systems and Control: A
  {Lyapunov}-Based Approach, Princeton University Press, Princeton, New Jersey,
  USA, 2008.

\bibitem{Anderson-Franklin-1972}
B.~D.~O. Anderson, The small gain theorem, the passivity theorem and their
  equivalence, Journal of Franklin Institute 293 (1972) 105--115.

\bibitem{book-Astorm-Wittenmark-1995}
K.~J. {\AA}str{\"{o}}m, B.~Wittenmark, Adaptive Control, 2nd Edition, Pearson
  Education, 1995.

\bibitem{Lurie-Postnikov-PrikladnayaMatematikaiMekhanika-44}
A.~I. Lurie, V.~N. Postnikov, On the theory of stability of control systems,
  Prikladnaya Matematika i Mekhanika 8 (1944) 246--248.

\bibitem{Popov-Automation-1962}
V.~M. Popov, Absolute stability of nonlinear systems of automatic control,
  Automation and Remote Control 22 (1962) 857--875.

\bibitem{Popov-AutomationandRemoteControl-63}
V.~M. Popov, The solution of a new stability problem for controlled systems,
  Automation and Remote Control 24 (1963) 1--23.

\bibitem{book-Willems-1971}
J.~C.Willems, The Analysis of Feedback Systems, 2nd Edition, M.I.T. Press,
  Cambridge, Mass, 1971.

\bibitem{Willems-SIAMCON-1971}
J.~C. Willems, The generation of {Lyapunov} functions for input-output stable
  systems, SIAM J. Control 9~(1) (1971).

\bibitem{Willems-ARMA-1972}
J.~C. Willems, Dissipative dynamical systems, part {I}: General theory, Archive
  for Rationale Mechanics Analysis 45 (1972) 321--351.

\bibitem{Hill-Moylan-Automatica-1977}
D.~J. Hill, P.~J. Moylan, Stability results for nonlinear feedback systems,
  Automatica 13 (1977) 377--382.

\bibitem{Moylan-Hill-TAC-1978}
P.~J. Moylan, D.~J. Hill, Stability criteria for large-scale systems, IEEE
  Transactions on Automatic Control 23 (1978) 143--149.

\bibitem{Hill-Moylan-TAC-1980b}
D.~J. Hill, P.~J. Moylan, Connections between finite-gain and asymptotic
  stability, IEEE Transactions on Automatic Control 25 (1980) 931--936.

\bibitem{Zhao-Hill-TAC-2008}
J.~Zhao, D.~J. Hill, Dissipativity theory for switched systems, IEEE
  Transactions on Automatic Control 53~(4) (2008) 941--953.

\bibitem{Zhao-Hill-Auto-2008}
J.~Zhao, D.~J. Hill, On stability, {$\mathcal{L}_2$}-gain and
  {$\mathcal{H}_\infty$} control for switched systems, Automatica 44~(5) (2008)
  1220--1232.

\bibitem{Siljak-IFACWC-72}
D.~D. {\v{S}}iljak, Stability of large-scale systems, in: Proceedings of the
  5th IFAC World Congress, 1972, pp. C--32:1--11.

\bibitem{Araki-Kondo-TAC-1972}
M.~Araki, B.~Kondo, Stability and transient behavior of composite nonlinear
  systems, IEEE Transactions on Automatic Control 17~(4) (1972) 537--541.

\bibitem{Michel-Porter-TAC-1972}
A.~Michel, D.~Porter, Stability analysis of composite systems, IEEE
  Transactions on Automatic Control 17~(2) (1972) 222--226.

\bibitem{Porter-Michel-TAC-1974}
D.~Porter, A.~Michel, Input-output stability of time-varying nonlinear
  multiloop feedback systems, IEEE Transactions on Automatic Control 19~(4)
  (1974) 422--427.

\bibitem{Cook-IJC-74}
P.~A. Cook, On the stability of interconnected systems, International Journal
  of Control 20 (1974) 407--415.

\bibitem{Araki-TAC-1976}
M.~Araki, Input-output stability of composite feedback systems, IEEE
  Transactions on Automatic Control 21 (1976) 254--259.

\bibitem{book-Utkin-1992}
V.~Utkin, Sliding Modes in Control and Optimization, Springer-Verlag, 1992.

\bibitem{book-Boothby-1975}
W.~Boothby, An Introduction to Differentiable Manifolds and Riemanniann
  Geometry, Academic Press, 1975.

\bibitem{Brockett-SIAMCON-1972}
R.~Brockett, System theory on group manifolds and coset spaces, SIAM Journal on
  Control 10 (1972) 265--284.

\bibitem{Brockett-ProcIEEE-1976}
R.~Brockett, Nonlinear systems and differential geometry, Proceedings of the
  IEEE 64 (1976) 61--72.

\bibitem{Haynes-Hermes-SIAMCON-1970}
G.~Haynes, H.~Hermes, Nonlinear controllability via {L}ie theory, SIAM Journal
  on Control 8 (1970) 450--460.

\bibitem{Hermann-Krener-TAC-1977}
R.~Hermann, A.~Krener, Nonlinear controllability and observability, IEEE
  Transactions on Automatic Control 22 (1977) 728--740.

\bibitem{Krener-SIAMCON-1974}
A.~Krener, A generalization of {Chow}’s theorem and the bang-bang theorem to
  nonlinear control problems, SIAM Journal on Control 12 (1974) 43--52.

\bibitem{Lobry-SIAMCON-1974}
C.~Lobry, Controllability of nonlinear systems on compact manifolds, SIAM
  Journal on Control 12 (1974) 1--4.

\bibitem{Sussman-Jurdjevic-JDE-1972}
H.~Sussman, V.Jurdjevic, Controllability of nonlinear systems, Journal of
  Differential Equations 12 (1972) 95--116.

\bibitem{Jurdjevic-Respondek-1980}
V.~Jurdjevic, W.~Respondek, On linearization of control systems, Bull. Acad.
  Polon. Sci. S\'er. Sci. Math. 28~(9-10) (1980) 517–522.

\bibitem{Hunt-Su-Meyer-TAC-1983}
L.~R. Hunt, R.~Su, G.~Meyer, Global transformations of nonlinear systems, IEEE
  Transactions on Automatic Control 28 (1983) 24--31.

\bibitem{Isidori-Christopher-TAC-1990}
A.~Isidori, C.~I. Byrnes, Output regulation of nonlinear systems, IEEE
  Transactions on Automatic Control 35~(2) (1990) 131--140.

\bibitem{Kokotovic-CSM-1992}
P.~V. Kokotovi{\'c}, The joy of feedback: nonlinear and adaptive, IEEE Control
  Systems Magazine 12~(1) (1992) 7--17.

\bibitem{Krstic-Kokotovic-Kanellakopoulos-Book-1995}
M.~Krsti{\'c}, I.~Kanellakopoulos, P.~V. Kokotovi{\'c}, Nonlinear and Adaptive
  Control Design, John Wiley \& Sons, New York, 1995.

\bibitem{book-Sepulchre-Jankovic-Kokotovic-1997}
R.~Sepulchre, M.~Jankovi{\'c}, P.~V. Kokotovi{\'c}, Constructive Nonlinear
  Control, Springer Verlag, London, 1997.

\bibitem{Teel-NOLCOS-1992}
A.~R. Teel, Using saturation to stabilize a class of single-input partially
  linear composite systems, in: Proceedings of the 2nd IFAC Symposium on
  Nonlinear Control Systems, 1992, pp. 379--384.

\bibitem{Mazenc-Praly-TAC-1996}
F.~Mazenc, L.~Praly, Adding integrations, saturated controls and stabilization
  for feedforward systems, IEEE Transactions on Automatic Control 41~(11)
  (1996) 1559--1578.

\bibitem{Jankovic-Sepulchre-Kokotovic-TAC-1996}
M.~Jankovi{\'c}, R.~Sepulchre, P.~V. Kokotovi{\'c}, Constructive {L}yapunov
  stabilization of nonlinear cascade systems, IEEE Transactions on Automatic
  Control 41~(12) (1996) 1723--1736.

\bibitem{book-Romeo-Antonio-Johan-Hebertt-1998}
R.~Ortega, A.~Loria, P.~J. Nicklasson, H.~Sira-Ramirez, Passivity-based Control
  of Euler-Lagrange Systems: Mechanical, Electrical and Electromechanical
  Applications, Springer, 1998.

\bibitem{book-van-der-Schaft-2017}
A.~{v}an~{d}er Schaft, $L_2$-Gain and Passivity Techniques in Nonlinear
  Control, 3rd Edition, Springer, 2017.

\bibitem{Isidori-Astolfi-TAC23}
A.~Isidori, A.~Astolfi, Disturbance attenuation and {$H_\infty$} control via
  measurement feedback in nonlinear systems, IEEE Transactions on Automatic
  Control 37~(9) (1992) 1283--1293.

\bibitem{Hill-Auto-1991}
D.~J. Hill, A generalization of the small-gain theorem for nonlinear feedback
  systems, Automatica 27 (1991) 1043--1045.

\bibitem{Mareels-Hill-JMSEC-1992}
I.~M.~Y. Mareels, D.~J. Hill, Monotone stability of nonlinear feedback systems,
  Journal of Mathematical Systems, Estimation, and Control 2 (1992) 275--291.

\bibitem{Sontag-TAC-1989}
E.~D. Sontag, Smooth stabilization implies coprime factorization, IEEE
  Transactions on Automatic Control 34 (1989) 435--443.

\bibitem{Sontag-TAC-1990}
E.~D. Sontag, Further facts about input to state stabilization, IEEE
  Transactions on Automatic Control 35 (1990) 473--476.

\bibitem{Jiang-Teel-Praly-MCSS-1994}
Z.~P. Jiang, A.~R. Teel, L.~Praly, Small-gain theorem for {ISS} systems and
  applications, Mathematics of Control, Signals and Systems 7 (1994) 95--120.

\bibitem{Jiang-Mareels-TAC-1997}
Z.~P. Jiang, I.~M.~Y. Mareels, A small-gain control method for nonlinear
  cascade systems with dynamic uncertainties, IEEE Transactions on Automatic
  Control 42 (1997) 292--308.

\bibitem{Teel-TAC-1996}
A.~R. Teel, A nonlinear small gain theorem for the analysis of control systems
  with saturation, IEEE Transactions on Automatic Control 41 (1996) 1256--1270.

\bibitem{Jiang-Mareels-Wang-Auto-1996}
Z.~P. Jiang, I.~M.~Y. Mareels, Y.~Wang, A {L}yapunov formulation of the
  nonlinear small-gain theorem for interconnected systems, Automatica 32 (1996)
  1211--1214.

\bibitem{Karafyllis-Jiang-IMA-2011}
I.~Karafyllis, Z.~P. Jiang, A vector small-gain theorem for general nonlinear
  control systems, IMA Journal of Mathematical Control and Information 28
  (2011) 309--344.

\bibitem{Ito-Pepe-Jiang-Auto-2010}
H.~Ito, P.~Pepe, Z.~P. Jiang, A small-gain condition for {iISS} of
  interconnected retarded systems based on {Lyapunov}-{Krasovskii} functionals,
  Automatica 46 (2010) 1646--1656.

\bibitem{Pepe-Karafyllis-Jiang-SCL-2017}
P.~Pepe, I.~Karafyllis, Z.~P. Jiang, {Lyapunov-Krasovskii} characterization of
  the input-to-state stability for neutral systems in {Hale}'s form, Systems
  and Control Letters 102 (2017) 48--56.

\bibitem{Jiang-Lin-Wang-2016}
Z.~P. Jiang, Y.~Lin, Y.~Wang, Input-to-state stability of switched systems with
  time delays, in: M.~Malisoff, et~al. (Eds.), Recent Results on Nonlinear
  Delay Control Systems, Advances in Dynamics and Delays, Springer, London,
  2016, pp. 225--241.

\bibitem{Angeli-Astolfi-SCL07}
D.~Angeli, A.~Astolfi, A tight small-gain theorem for not necessarily {ISS}
  systems, Systems \& Control Letters 56~(1) (2007) 87--91.

\bibitem{Karafyllis-Krstic-2026}
I.~Karafyllis, M.~Krstic, Beyond nonlinear small-gain design: {DADS} with
  partial-state feedback, arXiv preprint arXiv:2605.21344 (2026).

\bibitem{book-Isidori-1999}
A.~Isidori, Nonlinear Control Systems II, Springer-Verlag, London, 1999.

\bibitem{book-Karafyllis-Jiang-2011}
I.~Karafyllis, Z.~P. Jiang, Stability and Stabilization of Nonlinear Systems,
  London: Springer, 2011.

\bibitem{T03}
A.~R. Teel, Input-to-state stability and the nonlinear small-gain theorem,
  private communications (2003).

\bibitem{DRW07}
S.~Dashkovskiy, B.~S. R{\"{u}}ffer, F.~R. Wirth, An {ISS} small-gain theorem
  for general networks, Mathematics of Control, Signals and Systems 19 (2007)
  93--122.

\bibitem{DRW10}
S.~Dashkovskiy, B.~S. R{\"{u}}ffer, F.~R. Wirth, Small gain theorems for large
  scale systems and construction of {ISS} {L}yapunov functions, SIAM Journal on
  Control and Optimization 48 (2010) 4089--4118.

\bibitem{JW08}
Z.~P. Jiang, Y.~Wang, A generalization of the nonlinear small-gain theorem for
  large-scale complex systems, in: Proceedings of the 7th World Congress on
  Intelligent Control and Automation, 2008, pp. 1188--1193.

\bibitem{JLW08}
Z.~P. Jiang, Y.~Lin, Y.~Wang, Nonlinear small-gain theorems for discrete-time
  large-scale systems, in: Proceedings of the 27th Chinese Control Conference,
  2004, pp. 704--708.

\bibitem{LHJ11cyclicCT}
T.~Liu, D.~J. Hill, Z.~P. Jiang, {L}yapunov formulation of {ISS}
  cyclic-small-gain in continuous-time dynamical networks, Automatica 47 (2011)
  2088--2093.

\bibitem{LHJ12cyclicDT}
T.~Liu, D.~J. Hill, Z.~P. Jiang, {L}yapunov formulation of the large-scale,
  {ISS} cyclic-small-gain theorem: {T}he discrete-time case, Systems \& Control
  Letters 61 (2012) 266--272.

\bibitem{Chen-Astolfi-TAC23}
K.~Chen, A.~Astolfi, Active nodes of network systems with sum-type dissipation
  inequalities, IEEE Transactions on Automatic Control 69~(6) (2023)
  3896--3911.

\bibitem{LN06}
D.~Liberzon, D.~Ne\v{s}i\'{c}, Stability analysis of hybrid systems via
  small-gain theorems, in: J.~P. Hespanha, A.~Tiwari (Eds.), Proceedings of the
  9th International Workshop on Hybrid Systems: Computation and Control,
  Lecture Notes in Computer Science, Berlin: Springer, 2006, pp. 421--435.

\bibitem{LN07}
D.~Liberzon, D.~Ne\v{s}i\'{c}, Input-to-state stabilization of linear systems
  with quantized state measurements, IEEE Transactions on Automatic Control 52
  (2007) 767--781.

\bibitem{KJ07}
I.~Karafyllis, Z.~P. Jiang, A small-gain theorem for a wide class of feedback
  systems with control applications, SIAM Journal on Control and Optimization
  46 (2007) 1483--1517.

\bibitem{HLT08}
J.~P. Hespanha, D.~Liberzon, A.~R. Teel, {L}yapunov conditions for
  input-to-state stability of impulsive systems, Automatica 44 (2008)
  2735--2744.

\bibitem{NT08}
D.~Ne\v{s}i\'{c}, A.~R. Teel, A {L}yapunov-based small-gain theorem for hybrid
  {ISS} systems, in: Proceedings of the 47th IEEE Conference on Decision and
  Control, 2008, pp. 3380--3385.

\bibitem{CT09}
C.~Cai, A.~R. Teel, Characterizations of input-to-state stability for hybrid
  systems, Systems \& Control Letters 58 (2009) 47--53.

\bibitem{DK09}
S.~Dashkovskiy, M.~Kosmykov, Stability of networks of hybrid {ISS} systems, in:
  Proceedings of Joint 48th IEEE Conference on Decision and Control and 28th
  Chinese Control Conference, 2009, pp. 3870--3875.

\bibitem{HW08}
W.~P. M.~H. Heemels, S.~Weiland, Input-to-state stability and interconnections
  of discontinuous dynamical systems, Automatica 44 (2008) 3079--3086.

\bibitem{KJ09a}
I.~Karafyllis, Z.~P. Jiang, Necessary and sufficient {Lyapunov}-like conditions
  for robust nonlinear stabilization, ESAIM: Control, Optimisation and Calculus
  of Variations 16 (2009) 887--928.

\bibitem{KJ13}
I.~Karafyllis, Z.~P. Jiang, Global stabilization of nonlinear systems based on
  vector control {Lyapunov} functions, IEEE Transactions on Automatic Control
  58 (2013) 2550--2562.

\bibitem{LJH12hybrid}
T.~Liu, Z.~P. Jiang, D.~J. Hill, {Lyapunov} formulation of the {ISS}
  cyclic-small-gain theorem for hybrid dynamical networks, Nonlinear Analysis:
  Hybrid Systems 6 (2012) 988--1001.

\bibitem{TWJ12}
S.~Tiwari, Y.~Wang, Z.~P. Jiang, Nonlinear small-gain theorems for large-scale
  time-delay systems, Dynamics of Continuous, Discrete and Impulsive Systems
  Series A: Mathematical Analysis 19 (2012) 27--63.

\bibitem{KJA10}
I.~Karafyllis, Z.~P. Jiang, G.~Athanasiou, Nash equilibrium and robust
  stability in dynamic games: A small-gain perspective, Computers and
  Mathematics with Applications 60 (2010) 2936--2952.

\bibitem{Shamma-TAC-1991}
J.~S. Shamma, The necessity of the small-gain theorem for time-varying and
  nonlinear systems, IEEE Transactions on Automatic Control 36~(10) (1991)
  1138--1147.

\bibitem{Ito-TAC-2006}
H.~Ito, State-dependent scaling problems and stability of interconnected {iISS}
  and {ISS} systems, IEEE Transactions on Automatic Control 51 (2006)
  1626--1643.

\bibitem{Ito-Jiang-TAC-2009}
H.~Ito, Z.~P. Jiang, Necessary and sufficient small gain conditions for
  integral input-to-state stable systems: a {L}yapunov perspective, IEEE
  Transactions on Automatic Control 54 (2009) 2389--2404.

\bibitem{Nyquist1932BSTJ}
H.~Nyquist, Regeneration theory, Bell System Technical Journal 11~(1) (1932)
  126--147.

\bibitem{Sontag-2007}
E.~D. Sontag, Input to state stability: {B}asic concepts and results, in:
  Nonlinear and Optimal Control Theory, Berlin: Springer-Verlag, 2008, pp.
  163--220.

\bibitem{JW03}
Z.~P. Jiang, Y.~Wang, Small-gain theorems on input-to-output stability, in:
  Proceedings of the 3rd International DCDIS Conference, 2003, pp. 220--224.

\bibitem{JW01}
Z.~P. Jiang, Y.~Wang, Input-to-state stability for discrete-time nonlinear
  systems, Automatica 37 (2001) 857--869.

\bibitem{LN03}
D.~S. Laila, D.~Ne\v{s}i\'{c}, {L}yapunov based small-gain theorem for
  parameterized discrete-time interconnected {ISS} systems, IEEE Transactions
  on Automatic Control 48 (2003) 1783--1788.

\bibitem{NL05}
D.~Ne{\v{s}}i{\'{c}}, D.~Liberzon, A small-gain approach to stability analysis
  of hybrid systems, in: Proceedings of the 44th IEEE Conference on Decision
  and Control, IEEE, Seville, Spain, Spain, 2005, pp. 5409--5414.

\bibitem{LNT13}
D.~Liberzon, D.~Ne{\v{s}}i{\'{c}}, A.~R. Teel, Lyapunov-based small-gain
  theorems for hybrid systems, IEEE Transactions on Automatic Control 59 (2014)
  1395--1410.

\bibitem{KK19book}
I.~Karafyllis, M.~Krstic, Input-to-State Stability for PDEs, London: Springer,
  2019.

\bibitem{Sun-Wu-Liu-Wang-TIE-2014}
X.-M. Sun, D.~Wu, G.-P. Liu, W.~Wang, Input-to-state stability for networked
  predictive control with random delays in both feedback and forward channels,
  IEEE Transactions on Industrial Electronics 61 (2014) 3519--3526.

\bibitem{sontag1995characterizations}
E.~D. Sontag, Y.~Wang, On characterizations of the input-to-state stability
  property, Systems \& Control Letters 24~(5) (1995) 351--359.

\bibitem{PW96}
L.~Praly, Y.~Wang, Stabilization in spite of matched unmodeled dynamics and an
  equivalent definition of input-to-state stability, Mathematics of Control,
  Signals and Systems 9 (1996) 1--33.

\bibitem{JMH99}
Z.~P. Jiang, I.~M.~Y. Mareels, D.~J. Hill, Robust control of uncertain
  nonlinear systems via measurement feedback, IEEE Transactions on Automatic
  Control 44 (1999) 807--812.

\bibitem{Jiang1997TAC}
Z.~P. Jiang, I.~M.~Y. Mareels, A small-gain control method for nonlinear
  cascaded systems with dynamic uncertainties, IEEE Transactions on Automatic
  Control 42~(3) (1997) 292--308.

\bibitem{Chen2015}
Z.~Chen, J.~Huang, Stabilization and regulation of nonlinear systems: {A}
  robust and adaptive approach, Springer, Switzerland, 2015.

\bibitem{Liu-Jiang-Hillbook2014}
T.~Liu, Z.~P. Jiang, D.~J. Hill, Nonlinear Control of Dynamic Networks, CRC
  Press, 2014.

\bibitem{Jiang-Wang-WCICA-2008}
Z.~P. Jiang, Y.~Wang, A generalization of the nonlinear small-gain theorem for
  large-scale complex systems, in: Proceedings of the 7th World Congress on
  Intelligent Control and Automation, 2008, pp. 1188--1193.

\bibitem{Book1982Ryan}
E.~P. Ryan, Optimal Relay and Saturating Control System Synthesis, Vol.~14 of
  IEE Cbontrol Engineering Series, Peter Peregrinus Ltd., London, 1982.

\bibitem{Salehi1982_TAC}
S.~Salehi, E.~Ryan, On optimal nonlinear feedback regulation of linear plants,
  IEEE Transactions on Automatic Control 27~(6) (1982) 1260--1264.

\bibitem{Haimo1986_SIAM}
V.~T. Haimo, Finite time controllers, SIAM Journal on Control and Optimization
  24~(4) (1986) 760--770.

\bibitem{Ryan1991_DC}
E.~P. Ryan, Finite-time stabilization of uncertain nonlinear planar systems,
  Dynamics and Control 1 (1991) 83--94.

\bibitem{Bhat1998_TAC}
S.~P. Bhat, D.~S. Bernstein, Continuous finite-time stabilization of the
  translational and rotational double integrators, IEEE Transactions on
  Automatic Control 43~(5) (1998) 678--682.

\bibitem{Bhat2000_SIAM}
S.~P. Bhat, D.~S. Bernstein, Finite-time stability of continuous autonomous
  systems, SIAM Journal on Control and Optimization 38~(3) (2000) 751--766.

\bibitem{Orlov2005_SIAM}
Y.~Orlov, Finite time stability and robust control synthesis of uncertain
  switched systems, SIAM Journal on Control and Optimization 43~(4) (2005)
  1253--1271.

\bibitem{RenmingYang2012_SIAM}
R.~Yang, Y.~Wang, Finite-time stability and stabilization of a class of
  nonlinear time-delay systems, SIAM Journal on Control and Optimization 50~(5)
  (2012) 3113--3131.

\bibitem{XiaodiLi2019_Auto}
X.~Li, D.~W.~C. Ho, J.~Cao, Finite-time stability and settling-time estimation
  of nonlinear impulsive systems, Automatica 99 (2019) 361--368.

\bibitem{YuchunLi2019_Auto}
Y.~Li, R.~G. Sanfelice, Finite time stability of sets for hybrid dynamical
  systems, Automatica 100 (2019) 200--211.

\bibitem{ShixianLuo2022_TAC}
S.~Luo, F.~Deng, X.~Yu, Unified stability analysis for {I}tô stochastic
  systems: from almost surely asymptotic to finite-time convergence, IEEE
  Transactions on Automatic Control 67~(1) (2022) 406--412.

\bibitem{YiguangHong2006_TAC}
Y.~Hong, Z.~P. Jiang, Finite-time stabilization of nonlinear systems with
  parametric and dynamic uncertainties, IEEE Transactions on Automatic Control
  51~(12) (2006) 1950--1956.

\bibitem{XianfuZhang2012_Auto}
X.~Zhang, G.~Feng, Y.~Sun, Finite-time stabilization by state feedback control
  for a class of time-varying nonlinear systems, Automatica 48~(3) (2012)
  499--504.

\bibitem{ShihongDing2012_Auto}
S.~Ding, S.~Li, W.~X. Zheng, Nonsmooth stabilization of a class of nonlinear
  cascaded systems, Automatica 48~(10) (2012) 2597--2606.

\bibitem{Polyakov2015_Auto}
A.~Polyakov, D.~Efimov, W.~Perruquetti, Finite-time and fixed-time
  stabilization: Implicit {L}yapunov function approach, Automatica 51 (2015)
  332--340.

\bibitem{JianWu2016_Auto}
J.~Wu, W.~Chen, J.~Li, Global finite-time adaptive stabilization for nonlinear
  systems with multiple unknown control directions, Automatica 69 (2016)
  298--307.

\bibitem{ChangchunHua2017_TAC}
C.~Hua, Y.~Li, X.~Guan, Finite/fixed-time stabilization for nonlinear
  interconnected systems with dead-zone input, IEEE Transactions on Automatic
  Control 62~(5) (2017) 2554--2560.

\bibitem{ZongYaoSun2017_Auto}
Z.~Y. Sun, M.~M. Yun, T.~Li, A new approach to fast global finite-time
  stabilization of high-order nonlinear system, Automatica 81 (2017) 455--463.

\bibitem{BinZhou2020_Auto}
B.~Zhou, Finite-time stability analysis and stabilization by bounded linear
  time-varying feedback, Automatica 121 (2020) 109191.

\bibitem{ZhiLiangZhao2021_TAC}
Z.~L. Zhao, Z.~P. Jiang, T.~Liu, T.~Chai, Global finite-time output-feedback
  stabilization of nonlinear systems under relaxed conditions, IEEE
  Transactions on Automatic Control 66~(9) (2021) 4259--4266.

\bibitem{YiguangHong2010_SIAMJCO}
Y.~Hong, Z.~P. Jiang, G.~Feng, Finite-time input-to-state stability and
  applications to finite-time control design, SIAM Journal on Control and
  Optimization 48~(7) (2010) 4395--4418.

\bibitem{LopezRamirez2020_SCL}
F.~Lopez-Ramirez, D.~Efimov, A.~Polyakov, W.~Perruquetti, Finite-time and
  fixed-time input-to-state stability: Explicit and implicit approaches,
  Systems \& Control Letters 144 (2020) 104775.

\bibitem{XinyiHe2022_Auto}
X.~He, X.~Li, S.~Song, Finite-time input-to-state stability of nonlinear
  impulsive systems, Automatica 135 (2022) 109994.

\bibitem{Pavlichkov2018_CDC}
S.~Pavlichkov, A finite-time small-gain theorem for infinite networks and its
  applications, in: Proceedings of the 57th IEEE Conference on Decision and
  Control, 2018, pp. 700--705.

\bibitem{GST12book}
R.~Goebel, R.~G. Sanfelice, A.~R. Teel, Hybrid Dynamical Systems: Modeling,
  Stability, and Robustness, Princeton University Press, 2012.

\bibitem{LJ13eventtrigger}
T.~Liu, Z.~P. Jiang, A small-gain approach to robust event-triggered control of
  nonlinear systems, IEEE Transactions on Automatic Control 60 (2015)
  2072--2085.

\bibitem{liu2020robust}
T.~Liu, P.~Zhang, Z.~P. Jiang, Robust Event-Triggered Control of Nonlinear
  Systems, Springer, 2020.

\bibitem{Liu-Jiang-TAC-2019}
T.~Liu, Z.~P. Jiang, Event-triggered control of nonlinear systems with state
  quantization, IEEE Transactions on Automatic Control 64~(2) (2019) 797--803.

\bibitem{Zhang-Liu-Jiang-TAC-2021a}
P.~Zhang, T.~Liu, Z.~P. Jiang, Event-triggered stabilization of a class of
  nonlinear time-delay systems, IEEE Transactions on Automatic Control 66~(1)
  (2021) 421--428.

\bibitem{Zhang-Liu-Jiang-TAC-2021b}
P.~Zhang, T.~Liu, Z.~P. Jiang, Systematic design of robust event-triggered
  state and output feedback controllers for uncertain nonholonomic systems,
  IEEE Transactions on Automatic Control 66~(1) (2021) 213--228.

\bibitem{Zhang-Liu-Jiang-TAC-2023}
P.~Zhang, T.~Liu, Z.~P. Jiang, Tracking control of unicycle mobile robots with
  event-triggered and self-triggered feedback, IEEE Transactions on Automatic
  Control 68~(4) (2023) 2261--2276.

\bibitem{Tang-Deng-Hong2019Cyber}
Y.~Tang, Z.~Deng, Y.~Hong, Optimal output consensus of high-order multiagent
  systems with embedded technique, IEEE Transactions on Cybernetics 49~(5)
  (2019) 1768--1779.

\bibitem{Liu-Qin-Hong-Jiang22}
T.~Liu, Z.~Qin, Y.~Hong, Z.~P. Jiang, Distributed optimization of nonlinear
  multi-agent systems: A small-gain approach, IEEE Transactions on Automatic
  Control 67~(2) (2022) 676--691.

\bibitem{Nedic-Ozdaglar09}
A.~Nedi{\'c}, A.~Ozdaglar, Distributed subgradient methods for multi-agent
  optimization, IEEE Transactions on Automatic Control 54~(1) (2009) 48--61.

\bibitem{Wang-Elia10}
J.~Wang, N.~Elia, Control approach to distributed optimization, in: Proceedings
  of the 48th Annual Allerton Conference on Communication, Control, and
  Computing, 2010, pp. 557--561.

\bibitem{Nedic-Olshevsky-Rabbat18}
A.~Nedi{\'c}, A.~Olshevsky, M.~G. Rabbat, Network topology and
  communication-computation tradeoffs in decentralized optimization,
  Proceedings of the IEEE 106~(5) (2018) 953--976.

\bibitem{Yang-Yi-Wu-Yuan-Wu-Zeng-Hong-Wang-Lin-Johansson19}
T.~Yang, X.~Yi, J.~Wu, Y.~Yuan, D.~Wu, Z.~Meng, Y.~Hong, H.~Wang, Z.~Lin, K.~H.
  Johansson, A survey of distributed optimization, Annual Reviews in Control 47
  (2019) 278--305.

\bibitem{Jokic-Lazar-Bosch09}
A.~Joki{\'c}, M.~Lazar, P.~P.~J. van~den Bosch, On constrained steady-state
  regulation: Dynamic {KKT} controllers, IEEE Transactions on Automatic Control
  54~(9) (2009) 2250--2254.

\bibitem{Hauswirth-Bolognani-Hug-Dorfler21}
A.~Hauswirth, S.~Bolognani, G.~Hug, F.~D{\"o}rfler, Timescale separation in
  autonomous optimization, IEEE Transactions on Automatic Control 66~(2) (2021)
  611--624.

\bibitem{Bianchin-Cortes-Poveda-DallAnese22TCNS}
G.~Bianchin, J.~Cort{\'e}s, J.~I. Poveda, E.~Dall'Anese, Time-varying
  optimization of {LTI} systems via projected primal-dual gradient flows, IEEE
  Transactions on Control of Network Systems 9~(1) (2022) 474--486.

\bibitem{Qin-Liu-Jiang22Adaptive}
Z.~Qin, T.~Liu, Z.~P. Jiang, Adaptive backstepping for distributed
  optimization, Automatica 141, {A}rt. no. 110304 (2022).

\bibitem{Angeli-Sontag-Wang03}
D.~Angeli, E.~D. Sontag, Y.~Wang, Input-to-state stability with respect to
  inputs and their derivatives, International Journal of Robust and Nonlinear
  Control 13 (2003) 1035--1056.

\bibitem{Vainberg61}
M.~M. Vainberg, On the convergence of the method of steepest descent for
  nonlinear equations, Sibirskii Matematicheskii Zhurnal 2 (1961) 201--220.

\bibitem{Polyak63}
B.~T. Polyak, Gradient methods for the minimisation of functionals, USSR
  Computational Mathematics and Mathematical Physics 3 (1963) 864--878.

\bibitem{Scoy-Freeman-Lynch18}
B.~V. Scoy, R.~A. Freeman, K.~M. Lynch, The fastest known globally convergent
  first-order method for minimizing strongly convex functions, IEEE Control
  Systems Letters 2 (2018) 49--54.

\bibitem{Freeman-Kokotovic96book}
R.~A. Freeman, P.~V. Kokotovi{\'c}, Robust nonlinear control design:
  State-space and {Lyapunov} techniques, Boston: Birkh{\"a}user, 1996.

\bibitem{Jiang-Mareels01}
Z.~P. Jiang, I.~Mareels, Robust nonlinear integral control, IEEE Transactions
  on Automatic Control 46 (2001) 1336--1342.

\bibitem{Liu-Bin-Notarnicola-Parisini-Jiang23CDC}
T.~Liu, M.~Bin, I.~Notarnicola, T.~Parisini, Z.~P. Jiang, Discrete-time
  distributed optimization for linear uncertain multi-agent systems, in: IEEE
  62nd Conference on Decision and Control, 2023, pp. 7439--7444.

\bibitem{Deng-Xu-Yang-Yue-Chai24AC}
C.~Deng, L.~Xu, T.~Yang, D.~Yue, T.~Chai, Distributed cooperative optimization
  for nonlinear heterogeneous mass under intermittent communication, IEEE
  Transactions on Automatic Control 69~(4) (2024) 2737--2744.

\bibitem{Liu-Krstic-Jiang25AC}
T.~Liu, M.~Krsti{\'c}, Z.~P. Jiang, Adaptive dynamic programming-regulated
  extremum seeking for distributed feedback optimization, IEEE Transactions on
  Automatic Control 70~(11) (2025) 7675--7682.

\bibitem{Belgioioso-LiaoMcPherson-deBadyn-Bolognani-Smith-Lygeros-Dorfler25AC}
G.~Belgioioso, D.~Liao-McPherson, M.~H. de~Badyn, S.~Bolognani, R.~S. Smith,
  J.~Lygeros, F.~D{\"o}rfler, Online feedback equilibrium seeking, IEEE
  Transactions on Automatic Control 70~(1) (2025) 203--218.

\bibitem{Tang-Krstic-Poveda26TAC}
M.~Tang, M.~Krsti{\'c}, J.~I. Poveda, Fixed-time input-to-state stability for
  singularly perturbed systems via composite {Lyapunov} functions, IEEE
  Transactions on Automatic Control 71~(4) (2026) 2644--2651.

\bibitem{Qin-Liu26US}
Z.~Qin, L.~Liu, Event-triggered feedback optimization for uncertain nonlinear
  systems: A small-gain approach, Unmanned Systems 14~(03) (2026) 617--627.

\bibitem{Liu-Bin-Notarnicola-Parisini-Jiang26TAC}
T.~Liu, M.~Bin, I.~Notarnicola, T.~Parisini, Z.~P. Jiang, Robust distributed
  optimization for multi-agent systems with general linear models, IEEE
  Transactions on Automatic Control (2026) 1--13.

\bibitem{Liu-Liu-Jiang25JSSC}
T.~Liu, T.~Liu, Z.~P. Jiang, Feedback optimization of nonlinear strict-feedback
  systems, Journal of Systems Science \& Complexity 38 (2025) 717--738.

\bibitem{Liu-Jiang26TAC}
T.~Liu, Z.~P. Jiang, Distributed optimization of nonlinear multiagent systems
  with disturbance rejection, IEEE Transactions on Automatic Control (2026).

\bibitem{Qin-Jiang-Liu-Jiang-Auto22}
Z.~Qin, L.~Jiang, T.~Liu, Z.~P. Jiang, Distributed optimization for uncertain
  {Euler–Lagrange} systems with local and relative measurements, Automatica
  139~(110113) (2022).

\bibitem{Liu-Malikopoulos-Jiang26CSL}
T.~Liu, A.~Malikopoulos, Z.~P. Jiang, Distributed optimization with disturbance
  rejection for uncertain {Euler–Lagrange} systems, IEEE Control Systems
  Letters 10 (2026) 607--612.

\bibitem{Qin-Liu-Liu-Jiang-Chai24}
Z.~Qin, T.~Liu, T.~Liu, Z.~P. Jiang, T.~Chai, Distributed feedback optimization
  of nonlinear uncertain systems subject to inequality constraints, IEEE
  Transactions on Automatic Control 69~(6) (2024) 3989--3996.

\bibitem{Qin-Liu-Jiang-Lam-Feng26AC}
Z.~Qin, L.~Liu, Z.~P. Jiang, J.~Lam, G.~Feng, Distributed resource allocation
  for nonlinear multi-agent systems via feedback optimization, IEEE
  Transactions on Automatic ControlEarly Access (2026).
\newblock \href {https://doi.org/doi: 10.1109/TAC.2026.3724467} {\path{doi:doi:
  10.1109/TAC.2026.3724467}}.

\bibitem{Wu-Liu-Egerstedt-Jiang-TAC-2023}
S.~Wu, T.~Liu, M.~Egerstedt, Z.~P. Jiang, Quadratic programming for continuous
  control of safety-critical multiagent systems under uncertainty, IEEE
  Transactions on Automatic Control 68~(11) (2023) 6664--6679.

\bibitem{Wu-Liu-JSSC-2022}
S.~Wu, T.~Liu, Safety control of a class of fully actuated systems subject to
  uncertain actuation dynamics, Journal of Systems Science and Complexity
  35~(2) (2022) 543--558.

\bibitem{Liu-Wu-Liu-Jiang-US-2025}
T.~Liu, S.~Wu, Z.~Liu, Z.~P. Jiang, Safety-critical control under multiple
  constraints and dynamic uncertainties: A nonlinear small-gain approach,
  Unmanned Systems 13~(5) (2025) 1423--1436.

\bibitem{Liu-Wu-Liu-Jiang-Auto-2025}
Z.~Liu, S.~Wu, T.~Liu, Z.~P. Jiang, Continuous safety-critical control of
  {Euler–Lagrange} systems subject to multiple obstacles and velocity
  constraints, Automatica 180 (2025) 112404.

\bibitem{Wu-Liu-Jiang-TAC-2026}
S.~Wu, T.~Liu, Z.~P. Jiang, Constructive safety-critical control of nonlinear
  cascaded systems with multiple constraints and perturbations, IEEE
  Transactions on Automatic Control (2026).

\bibitem{Wu-Liu-Niu-Jiang-RAL-2022}
S.~Wu, T.~Liu, Q.~Niu, Z.~P. Jiang, Continuous safety control of mobile robots
  in cluttered environments, IEEE Robotics and Automation Letters 7~(3) (2022)
  8012--8019.

\bibitem{Wu-Liu-Zhang-Ding-Jiang-Chai-TAC-2026}
S.~Wu, T.~Liu, W.~Zhang, J.~Ding, Z.~P. Jiang, T.~Chai, Continuous
  safety-critical control of mobile robots with set-valued feedback in
  body-fixed coordinate frame, IEEE Transactions on Automatic Control 71~(2)
  (2026) 1405--1412.

\bibitem{Jiang-Liu-ARC-2018}
Z.~P. Jiang, T.~Liu, Small-gain theory for stability and control of dynamical
  networks: A survey, Annual Reviews in Control 46 (2018) 58--79.

\bibitem{Jiang-Bian-Gao-book2020}
Z.~P. Jiang, T.~Bian, W.~Gao, Learning-Based Control, Now Publishers, 2020.

\end{thebibliography}


\newpage

\vskip6pc         

\bio{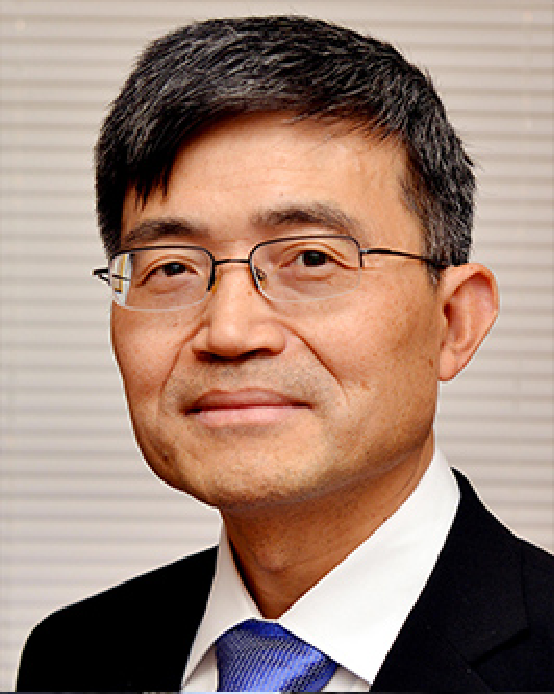}
Zhong-Ping Jiang received the M.Sc. degree in statistics from the University of Paris XI, France, in 1989, and the Ph.D. degree in automatic control and mathematics from the Ecole des Mines de Paris, France, in 1993. Currently, he is an Institute Professor at the Tandon School of Engineering, New York University. His main research interests include stability theory, robust/adaptive/distributed nonlinear control, learning-based control and their applications to information, mechanical, transportation and biological systems.

He has served as Deputy Editor-in-Chief, Senior Editor and Associate Editor for numerous journals. Prof. Jiang is a Fellow of IEEE, IFAC, CAA, AAIA and AAAS and is among the Clarivate Analytics Highly Cited Researchers and World's Top 2\% Highly Cited Scientists by Stanford. He was elected to the Academia Europaea (Academy of Europe) in 2021 and to the European Academy of Sciences and Arts in 2023. In 2022, he received the Excellence in Research Award from NYU Tandon School of Engineering.
\endbio

\vskip3pc         

\bio{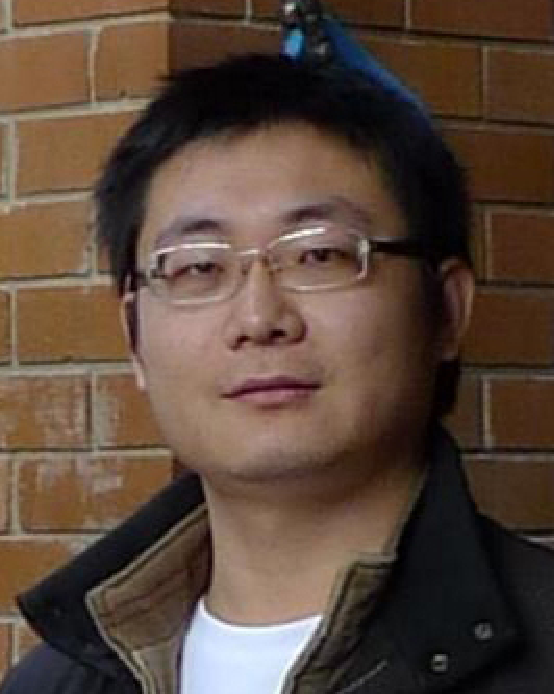}
Tengfei Liu received his Ph.D. from the Australian National University, Canberra, Australia, in 2011. From 2011 to 2013, he was a Postdoctoral Fellow with a faculty fellowship at the Polytechnic Institute of New York University. Since 2014, he has been a faculty member at Northeastern University, China, where he is currently a full professor. His research interests focus on the stability and control of interconnected nonlinear systems. He serves as an Associate Editor for IEEE Transactions on Automatic Control.
\endbio

\end{document}